\documentclass[amssymb,amsmath,nofootinbib,twocolumn,]{revtex4-2}
\usepackage{bm}
\usepackage{multirow}
\usepackage[colorlinks=true,linkcolor=blue,urlcolor=blue,citecolor=blue]{hyperref}
\usepackage[figuresright]{rotating}
\usepackage[T1]{fontenc}

\allowdisplaybreaks

\newcommand{\dint}{-2.5pt}
\newcommand{\dintf}{-1.8pt}
\newcommand{\bra}[1]{\ensuremath{\langle{#1}|\,}}
\newcommand{\braa}[1]{\ensuremath{\langle\rule{\dint}{0pt}\langle{#1}|\,}}
\newcommand{\braafootnote}[1]{\ensuremath{\langle\rule{\dintf}{0pt}\langle{#1}|\,}}
\newcommand{\ket}[1]{\ensuremath{\,|{#1}\rangle}}
\newcommand{\kett}[1]{\ensuremath{|{#1}\rangle\rule{\dint}{0pt}\rangle}}
\newcommand{\kettfootnote}[1]{\ensuremath{|{#1}\rangle\rule{\dintf}{0pt}\rangle}}
\newcommand{\braket}[1]{\ensuremath{\langle{#1}\rangle}}
\newcommand{\braakett}[1]{\ensuremath{\langle\rule{\dint}{0pt}\langle{#1}\rangle\rule{\dint}{0pt}\rangle}}
\newcommand{\braakettfootnote}[1]{\ensuremath{\langle\rule{\dintf}{0pt}\langle{#1}\rangle\rule{\dintf}{0pt}\rangle}}
\newcommand{\matrixe}[3]{\ensuremath{\langle{#1}|\,{#2}\,|{#3}\rangle}}
\newcommand{\rmatrixe}[3]{\ensuremath{\langle{#1}|\!|\,{#2}\,|\!|{#3}\rangle}}

\newcommand{\vecc}[1]{\ensuremath{\vec{#1}}}
\newcommand{\vecd}[2]{\ensuremath{\vec{#1}\,^\dag_{\!{#2}}}}
\newcommand{\cev}[1]{\reflectbox{\ensuremath{\vec{\reflectbox{\ensuremath{#1}}}}}}
\newcommand{\ex}{\ensuremath{\,\mathrm{e}}}
\newcommand{\wt}{\widetilde}

\newcommand{\thH}{\ensuremath{\mathcal{H}}}

\newcommand{\Eta}{\ensuremath{\mathrm{H}}}

\begin{document}

\title{Superoperator Approach to the Theory of Hot Nuclei and Astrophysical Applications: I. Spectral Properties of Hot Nuclei}

\thanks{Published in \textit{Physics of Particles and Nuclei} \textbf{53}, 885--938 (2022)
(\href{https://link.springer.com/article/10.1134/S1063779622050033}{English},
\href{https://www1.jinr.ru/Pepan/v-53-5/01_dzhioev.pdf}{Russian}).\\
\emph{The authors prepared the English translation for this \textsf{arXiv} version. The journal's editorial staff prepared the published English translation, which may therefore differ from the text presented here.}}

\author{Alan A. Dzhioev}%
\email{dzhioev@theor.jinr.ru}
\affiliation{Bogoliubov Laboratory of Theoretical Physics, JINR, 141980, Dubna, Russia}

\author{A. I. Vdovin}%
\email{vdovin@theor.jinr.ru}
\affiliation{Bogoliubov Laboratory of Theoretical Physics, JINR, 141980, Dubna, Russia}

\begin{abstract}
We use the superoperator formalism in Liouville space to study the spectral properties of hot nuclei. With an appropriate definition of the right fermionic superoperators, we extend the equation-of-motion method to finite temperature. We derive the thermal quasiparticle random-phase approximation (TQRPA) equations for a nuclear model with a separable residual particle–hole interaction of the Landau–Migdal type. The resulting spectral densities and strength functions satisfy detailed balance for both charge-exchange and charge-neutral excitations, ensuring thermodynamic consistency.
Within the quasiparticle–phonon nuclear model (QPM), we propose a thermodynamically consistent extension beyond the random-phase approximation that includes coupling between thermal phonons. Finally, we combine the superoperator formalism with the Donnelly–Walecka multipole expansion of the weak nuclear current to derive explicit expressions for cross sections of semileptonic reactions involving hot nuclei.
\end{abstract}

\maketitle

\tableofcontents

\section{Introduction}

The properties of hot nuclei, in which excitation energy is distributed statistically among many degrees of freedom, have been studied experimentally and theoretically for over four decades. Although atomic nuclei contain relatively few nucleons and can often be treated as isolated systems in the laboratory, the concept of nuclear temperature dates to the mid-1930s, when thermodynamic methods were first applied to the statistical description of compound-nucleus formation and decay~\cite{Bethe_RMPh69,Frenkel_PhZsSov9_ru,Landau_JETPh7_ru,Weisskopf_PhysRev52}.\,\footnote{The range of validity of the thermodynamic approach to nuclear properties and methods for defining nuclear temperature have been discussed extensively (see, e.g., Refs.~\cite{Stavinsk_PEPAN3_ru,Suraud_PPNP23,Morrissey_ARNPS44,Kelic_EPJA30}).} Advances in heavy-ion accelerator technology in the early 1980s~\cite{Suraud_PPNP23,Song_PLB130} first made it possible to produce hot nuclei at temperatures $T\lesssim5\,\text{MeV}$.\,\footnote{Recall that $0.862\,\text{MeV}\approx 10^{10}\,\text{K}$ or $1~\text{MeV}\approx 11.6\,T_9$, where $1T_9 \equiv 10^9\,\text{K}$.} Since then, experiments and theory have provided essential information about nuclei and nuclear matter under extreme conditions~\cite{Shlomo_RepPrPh68}.

Giant resonances have been a central topic in studies of hot nuclei. The discovery of the isovector giant dipole resonance (GDR) built on highly excited states ($E\sim100\,\text{MeV}$)~\cite{Newton_PRL46} marked the beginning of systematic studies of collective motion in hot nuclei. Many experimental and theoretical studies have since examined the GDR in hot nuclei (see Refs.~\cite{Bortignon_1998,DiToro_PEPAN31_ru,Shlomo_RepPrPh68,Santonocito_EPJA30,Santonocito_EPhJ56} and references therein). Experiments show that the GDR peak energy and the fraction of the energy-weighted sum rule exhausted by the resonance depend only weakly on the nuclear excitation energy, whereas the GDR width increases with temperature. This broadening indicates a violation of the Brink–Axel hypothesis (BAH)~\cite{Brink_PhD,Axel_PhRev126}, which states that the resonance strength function is independent of the excitation energy of the initial state.

Calculations of strength functions for multipole resonances in hot nuclei generally extend methods developed for cold nuclei to finite temperature. Most use linear response theory or Green’s function techniques and are based on the finite-temperature random-phase approximation (FTRPA)~\cite{Vautherin_NPA422,Niu_PLB681} or refinements that include pairing correlations~\cite{Ring_NPA419,Yuksel_PRC96}, the single-particle continuum~\cite{Sagawa_PLB146}, or both~\cite{Litvinova_YAF66_ru,Khan_NPA2004}. Skyrme and relativistic effective interactions enable self-consistent FTRPA calculations~\cite{Yuksel_PRC96,Niu_PLB681}.

The Matsubara Green’s function formalism~\cite{Abrikosov1962_ru} permits the use of Feynman diagrams and has therefore become the principal tool for extending approaches beyond the random-phase approximation to finite temperature. For hot nuclei, such extensions have been pursued within nuclear field theory~\cite{Bortignon_NPA460} and the theory of finite Fermi systems~\cite{Bunatyan_YAF26_ru,Kamerdzhiev1987_ru}.

Another approach combines the Matsubara Green’s function formalism with the time-blocking approximation~\cite{Kamerdzhiev_PEPAN28_ru}. It was developed in a series of studies~\cite{Litvinova_PRL121,Litvinova_EPJA55,Wibowo_PRC100} aimed at identifying the mechanism responsible for the damping of collective excitations in hot nuclei. In particular, these studies address the coupling between simple (one-particle–one-hole) and complex (e.g., two-particle–two-hole) configurations at $T\ne 0$. In cold nuclei, this coupling fragments the resonance strength and determines the spreading width. Despite this progress, reproducing the GDR width in hot nuclei remains difficult. For example, a comparison of theoretical and measured GDR widths~\cite{Wibowo_PRC100} in $^{120,132}$Sn showed that, in a certain temperature range, an accurate description requires accounting for effects such as nuclear deformation and shape fluctuations as well as configuration coupling.

Thermo field dynamics (TFD)~\cite{Takahashi_CollPhen2}, widely used in condensed matter theory~\cite{Umezawa1985_rus}, provides an alternative statistical description of hot systems. Compared with the Matsubara Green’s function formalism, TFD offers several advantages for practical calculations. TFD treats time and temperature as independent variables, so calculations of time-dependent processes do not require analytic continuation in the complex frequency plane. This simplifies calculations of excitation energies and of the response to external perturbations, including strength functions and spectral densities. TFD also retains tools familiar from zero-temperature calculations, such as canonical transformations, Wick’s theorem, and the notion of a vacuum state. These tools facilitate the systematic construction of many-body approximations. The advantages of TFD stem from its operator structure: introducing a fictitious copy (the “tilde” system) doubles the degrees of freedom.

Despite these advantages, TFD has seen limited use in studies of hot nuclei since its foundations were laid in the mid-1970s. Outside our own work, few studies have applied TFD to nuclear properties at $T\ne 0$ (see Refs. [6–19] in our paper~\cite{Dzhioev_IJMPhE18}). In our view, two factors account for its limited use.

First, the physical meaning of the additional degrees of freedom in the fictitious tilde system is not fully understood. In the original formulation of TFD~\cite{Takahashi_CollPhen2}, the fictitious system served as a mathematical device for expressing the statistical average of an arbitrary operator as an expectation value in the thermal vacuum. Later, it was interpreted as representing hole states that arise when the physical system interacts with a heat bath~\cite{Umezawa1985_rus}. This interpretation does little to explain the rules that relate operators acting in the Hilbert spaces of the physical and tilde systems. In TFD, this correspondence is \emph{postulated} through the tilde-conjugation rules.

The superoperator formalism in Liouville space provides a mathematically rigorous interpretation of the thermal vacuum and the tilde system~\cite{Schmutz_ZPhysB30}. In this formalism, the thermal vacuum is constructed from the density operator of the hot system. The doubling of degrees of freedom follows from the introduction of two sets of superoperators that act on the density operator from the left and from the right, respectively. Although this view of TFD was later developed alongside the $C^*$-algebraic approach~\cite{Ojima_AnPhys137} (see also Ref.~\cite{Landsman_PhysRep145}), superoperator methods have seen little use in studies of hot nuclei.

The second reason is the complexity of the thermal state condition. This condition relates the actions of left and right superoperators on the thermal vacuum and specifies the equilibrium state at a given temperature. For fermionic systems, its form depends in a nontrivial way on the structure of the superoperators, both in the original TFD formulation~\cite{Takahashi_CollPhen2} and in the superoperator formulation of Ref.~\cite{Schmutz_ZPhysB30}. In our view, this complexity has hindered the extension to hot nuclei of methods commonly used to study the ground and excited states of cold nuclei. In particular, a finite-temperature analog of the equation-of-motion method~\cite{Rowe_RevModPhys40,Rowe2010,Suhonen} has not yet been formulated within the superoperator framework. Such a method would allow the response of a hot nucleus to an external perturbation to be calculated in a thermodynamically consistent way, with detailed balance preserved.\,\footnote{For a self-adjoint operator $\mathcal T = \mathcal T^\dag$, detailed balance relates the excitation and deexcitation probabilities (strengths) of a hot system through $S_{\mathcal T}(-E,T) = \ex^{-E/T}S_{\mathcal T}(E,T)$.}

These considerations motivate a generalization of the superoperator method that describes the spectral properties of hot nuclei using techniques analogous to those for cold nuclei while preserving detailed balance. Such a generalization is possible with the definition of fermionic superoperators introduced by one of the authors in earlier studies of electron transport through correlated quantum systems~\cite{Dzhioev_JCP134(2),Dzhioev_JCP134,Dzhioev_JPhCondMatt24,Dzhioev_JPhA47,Dzhioev_JPhA48}.

The extensive experimental data on the GDR have made its temperature dependence the main focus of theoretical studies of hot nuclei. For astrophysical applications, the temperature dependence of other excitation modes, especially charge-exchange and charge-neutral Gamow–Teller (GT) resonances, is also of considerable interest. GT transitions dominate many weak nuclear reactions that play key roles in the late stages of massive-star evolution and in core-collapse supernovae~\cite{Bethe_RevModPhys62,Langanke_RevModPhys75,Janka_PhysRep442}. These reactions include electron and neutrino capture by nuclei, $\beta$ decay, and neutrino scattering. They contribute to the onset of gravitational collapse of the stellar core, the neutronization of matter during collapse, neutrino trapping at high densities, energy transport through neutrino emission, and the synthesis of heavy elements in the final stages of the explosion. These reactions also shape the emerging neutrino spectrum, which provides direct information about the physical conditions and dynamics of the stellar interior and is therefore essential for testing supernova explosion mechanisms. The rates and cross sections of these weak nuclear processes are key inputs to supernova simulations~\cite{MartinezPinedo_NPA777}.

In the final stage of core collapse, weak reactions occur in matter at temperatures ranging from a few hundred keV to several MeV. Hoyle~\cite{Hoyle_MNRAS106} showed that, at the high densities of stellar interiors, matter and $\gamma$-quanta exchange energy rapidly, bringing nuclei into thermodynamic equilibrium with the electromagnetic radiation field. Nuclei can therefore be treated as hot quantum systems in contact with a macroscopic heat bath provided by the radiation field. Their excited states are populated according to the Boltzmann distribution.

Thermal population of nuclear levels can significantly affect weak nuclear reaction rates and the spectrum of emitted neutrinos. In charge-exchange reactions such as electron or neutrino capture, excitation of the parent nucleus can partly or fully offset the energy required to overcome the parent–daughter mass difference. Thermally populated states can thus contribute at incident energies below the threshold for a ground-state target. Exothermic transitions can also occur, transferring nuclear excitation energy to the outgoing lepton. These effects can enhance reaction cross sections and rates. The impact of these thermal effects on the explosive nucleosynthesis of heavy and superheavy nuclei in supernovae is actively discussed~\cite{Cowan_RevModPhys93}. The outcomes of supernova simulations depend strongly on the input weak-reaction data~\cite{Heger_PRL86,Heger_APJ560,Langanke_PRL90,Hix_PRL91,Balasi_PPNP85,Sullivan_APJ816,Titus_JPhG45,Pascal_PRC101,Langanke_RepPrPh84}. Much of this sensitivity reflects the dependence of weak-reaction rates and cross sections on the properties of hot nuclei.

Microscopic calculations of the GT contribution to weak-reaction cross sections and rates for hot nuclei follow two main approaches. The first averages the contributions from thermally populated nuclear states with Boltzmann weights. It requires GT strength functions for both the ground state and excited nuclear states. This approach has been implemented most fully in large-scale shell-model (LSSM) calculations for nuclei in the lower and middle parts of the $pf$ shell (iron-group nuclei)~\cite{Langanke_NPA673,Langanke_ADNDT79,Sampaio_PLB511,Sampaio_PLB529}. These nuclei dominate the composition of the stellar core during the early stages of collapse. For the heavier neutron-rich nuclei that dominate the core composition at densities exceeding $10^{10}\,\text{g/cm}^3$, full state-by-state LSSM calculations are computationally infeasible because of the size of the required configuration spaces. The size of these spaces and the rapid increase in the number of thermally accessible states generally lead LSSM studies to invoke the Brink–Axel hypothesis when estimating the excited-state contributions to the total cross section and rate. The observed temperature dependence of the GDR width~\cite{Santonocito_EPJA30} and changes in its low-energy component, the pygmy resonance~\cite{Angell_PRC86}, show that the Brink–Axel hypothesis can fail. Its application to the GT strength function therefore requires independent justification. Combining the Brink–Axel hypothesis with the “back-resonance” method in LSSM calculations leads to an underestimation of the GT contribution from excited nuclear states. The resulting strength functions also violate detailed balance and the Ikeda sum rule.

The second approach treats the nuclear many-body problem statistically. It first calculates the temperature-dependent Gamow–Teller strength function and then uses it to obtain weak-reaction cross sections and rates. It was first applied within the thermal random-phase approximation (TRPA) in Ref.~\cite{Cooperstein_NPA420} to study thermal unblocking of GT$_+$ transitions in neutron-rich nuclei. Self-consistent implementations of TRPA have since been used to calculate electron-capture rates and cross sections~\cite{Paar_PRC80,Niu_PRC83,Fantina_PRC86,Ravlic_PRC102}. These calculations include only GT transitions in which the nucleus absorbs energy. As a result, their GT strength functions violate detailed balance, and the calculated cross sections retain a reaction threshold even at high temperatures (see, for example, \cite[Fig.\,1]{Fantina_PRC86} or~\cite[Fig.~3]{Niu_PRC83}).

The shell-model Monte Carlo (SMMC) method~\cite{Koonin_PhysRep278} made it possible to apply the statistical approach within the nuclear shell model. SMMC calculations demonstrated that the GT$_+$ strength distribution in iron-group nuclei depends on temperature and thus violates the Brink–Axel hypothesis. The method has limitations associated with Monte Carlo sampling and numerical inversion of the Laplace transform.

Reliable calculations of weak nuclear reaction rates and cross sections in stellar matter remain a challenge. An approach suited to astrophysical applications must preserve detailed balance and avoid relying on the Brink–Axel hypothesis. Stellar matter contains a wide variety of nuclear species at different stages of stellar evolution, and many of their properties are unknown. The approach must therefore be computationally efficient, applicable to nuclei of any mass number, and sufficiently predictive.

This paper is the first in a three-part series that uses the superoperator approach to study the properties of hot nuclei and calculate cross sections and rates of weak reactions involving these nuclei under the extreme conditions of core-collapse supernova matter. Here we develop a thermodynamically consistent framework for studying the spectral properties of hot nuclei within the superoperator formalism. Explicit calculations for both cold and hot nuclei in stellar environments will be presented in the next two papers.

The paper is organized as follows. Section~\ref{super_fomalism} introduces the superoperator formalism in Liouville space, establishes its connection with thermo field dynamics, and discusses the advantages of the adopted definition of fermionic creation and annihilation superoperators. Sections~\ref{sec:Spectr_and_Stregth_functions} and~\ref{sec:eq_motion_method} develop a general procedure for calculating spectral densities and strength functions of hot nuclei within the superoperator formalism using the equation-of-motion method. Section~\ref{Sect_Mod_Ham} specifies the nuclear Hamiltonian, which includes a separable residual interaction of the Landau--Migdal type, and constructs the corresponding thermal Hamiltonian. Sections~\ref{sec:therm_quasip} and~\ref{sect:Tr_str_TQBSC} present single-particle transition probabilities in the independent thermal quasiparticle approximation and discuss qualitatively how the charge-neutral and charge-exchange strength functions vary with temperature. Sections~\ref{Ch.N.Ph} and~\ref{Ch.Ex.Ph} derive the thermal quasiparticle random-phase approximation (TQRPA) equations for charge-neutral and charge-exchange excitations, respectively, in a nuclear model with a separable residual particle--hole interaction of the Landau--Migdal type.
Section~\ref{Chapter_Fragment} outlines a thermodynamically consistent treatment of the quasiparticle--phonon nuclear model Hamiltonian beyond the random-phase approximation, accounting for coupling between thermal phonons. Finally, Section~\ref{sect: cross_section} uses the statistical approach to derive general expressions for the cross sections of semileptonic weak reactions involving hot nuclei. The derivation combines the Donnelly--Walecka multipole expansion of the weak nuclear current with the superoperator method for calculating the spectral densities of the multipole operators. We treat finite momentum transfer and also consider allowed Fermi and Gamow--Teller transitions in the long-wavelength approximation. Appendix~\ref{SuperOper_Details} derives several relations used in Section~\ref{super_fomalism}. Appendices~\ref{secular_Ch.N} and~\ref{secular_Ch.Ex} give the derivation and explicit forms of the TQRPA secular equations used to determine the structure and energies of charge-neutral and charge-exchange one-phonon excitations in hot nuclei.

\section{Spectrum of hot systems}

In quantum mechanics, the spectrum of a cold system (\(T = 0\)) can be studied in two ways. The first is to determine  the wave functions of the ground and excited states  by solving the stationary Schr\"{o}dinger equation:
\begin{equation}
\label{Schr__quantum}
H\ket{i} = E_i\ket{i},\quad i=0,\,1,\,2,\,\ldots.
\end{equation}
The solutions  are eigenstates of the Hamiltonian \(H\), and the corresponding eigenvalues give the full energy spectrum, including the energy of the ground state \(\ket{0}\). The second approach considers only states that an external perturbation operator \({\mathcal T}\) can excite from the ground state. It amounts to calculating the transition strength distribution (strength function)
\begin{equation}
S_{\mathcal T}(E) = \sum_f |\braket{f|\mathcal T|0}|^2\delta(E-E_f+E_0),
\end{equation}
whose singularities give the excitation energies accessible to this operator.

For a hot system, the equilibrium mixed state described by the density matrix \(\rho(T)\) plays the role of the ground state. The density matrix includes contributions from all eigenstates satisfying the Schr\"{o}dinger equation~\eqref{Schr__quantum}. At \(T \neq 0\), the corresponding strength function is
\begin{equation}
\label{strength_function_stat}
S_{\mathcal T}(E,T) = \sum_{i,f} p_i(T)|\braket{f|\mathcal T|i}|^2\delta(E-E_f+E_i).
\end{equation}
This expression averages over thermally populated initial states with Boltzmann weights \(p_i(T) = e^{-E_i/T}/Z(T)\), where \(Z(T) = \sum_i e^{-E_i/T}\) is the partition function. As in the \(T = 0\) case, the positions of the singularities of the strength function~\eqref{strength_function_stat} define the spectrum probed by \({\mathcal T}\). At \(T \neq 0\), this spectrum can include both positive and negative transition energies. In this context, the term ``excited states'' refers to states distinct from the equilibrium state.

In the Green's function method and linear response theory, the strength function~\eqref{strength_function_stat} is related to the imaginary part of the response function \(R_{\mathcal T\mathcal T}(E,T)\) by
\begin{equation}
S_{\mathcal T}(E,T) = -\frac{1}{\pi}\frac{1}{1-e^{-E/T}}\,\mathrm{Im}\, R_{\mathcal T\mathcal T}(E,T).
\end{equation}
Formally, the response function \(R_{\mathcal T\mathcal T}(E,T)\) is obtained by solving the Bethe--Salpeter equation
\begin{equation}
\label{BS_equation}
R = R^0 + R^0 U R,
\end{equation}
where \(R^0\) is the free response function and \(U\) is the vertex part that accounts for interactions. In the simplest approximation, \(U\) retains only a single interaction vertex, and the solution of Eq.~\eqref{BS_equation} corresponds to the finite-temperature random-phase approximation~\cite{Egido_JPhG19}.

Below, we show how the superoperator method can be used to construct a finite-temperature generalization of the Schr\"{o}dinger equation~\eqref{Schr__quantum}. Solving the generalized equation yields the states that describe excitations of the hot system and the energies at which the strength function~\eqref{strength_function_stat} can have singularities. The method thus allows nuclear models originally formulated in terms of nuclear wave functions to be extended to finite temperature.

\section{Superoperator formalism}\label{super_fomalism}

We begin with the basic definitions of the superoperator formalism~\cite{Blum_rus,Schmutz_ZPhysB30,Tarasov_rus,Buot1997}. Let \(\mathfrak{H}\) be the Hilbert space of state vectors for the system. We define the Liouville space \(\mathfrak{L}\) as the space of linear operators on \(\mathfrak{H}\), with the inner product and associated norm
\begin{equation}
\label{ScProd_def}
\braakett{A|B} = \mathrm{Tr}\big\{A^\dag B\big\},\quad |A|=\braakett{A|A}^{1/2}.
\end{equation}

Following Ref.~\cite{Buot1997}, we use the Dirac-style notation \(\kett{A}\) for the vector associated with \(A\) in Liouville space \(\mathfrak{L}\) and \(\braa{A}\) for its dual. This notation distinguishes Liouville-space vectors from state vectors in Hilbert space \(\mathfrak{H}\). The statistical average \(\braakett{A}\) of an observable \(A\) can then be written as an inner product in Liouville space:
\begin{equation}
\label{A_stat_aver1}
\braakett{A} \equiv \mathrm{Tr}\,\big\{A\rho\big\}=\braakett{A^\dag|\rho}=\braakett{\rho|A}.
\end{equation}
The last equality follows from the Hermiticity of the density matrix \(\rho\) and the cyclicity of the trace, \(\mathrm{Tr}\,\{A\rho\} = \mathrm{Tr}\,\{\rho A\}\).

The von Neumann equation for the density matrix (with \(\hbar = 1\)),
\begin{equation}
i\frac{\partial}{\partial t} \rho(t) = [H,\rho(t)],
\end{equation}
takes the following form in Liouville space:
\begin{equation}
\label{fonNeyman_Liouv}
i\frac{\partial}{\partial t}\kett{\rho(t)} = \kett{H\rho(t)} - \kett{\rho(t)H}.
\end{equation}
In what follows, we develop rules for writing this relation as a Schr\"{o}dinger-type equation,
\begin{equation}
\label{Neiman_Schredinger}
i\frac{\partial}{\partial t}\kett{\rho(t)} = \mathcal{L}\,\kett{\rho(t)},
\end{equation}
where \(\mathcal{L}\) is the Liouville superoperator (Liouvillian). It acts on vectors in Liouville space or, equivalently, on operators in Hilbert space. We show how to construct \(\mathcal{L}\) explicitly from the Hamiltonian \(H(a^\dag,a)\), written in terms of creation and annihilation operators.

\subsection{A basis for Liouville space}

Let \(\{\ket{n}\}\) be a complete orthonormal basis of the original Hilbert space \(\mathfrak{H}\):
\begin{equation}
\label{compl}
\sum_n \ket{n}\bra{n} = I,\quad \braket{m|n} = \delta_{nm}.
\end{equation}
Any linear operator on \(\mathfrak{H}\) can then be expanded as
\begin{equation}
\label{A_exp_in_Hilbert}
A = \sum_{mn}A_{mn}\ket{m}\bra{n},\quad A_{mn} = \braket{m|A|n}.
\end{equation}

Each outer product \(\ket{m}\bra{n}\)\,\footnote{If \(\{\ket{n}\}\) is an eigenbasis of the Hamiltonian \(H\), then the operators \(\ket{m}\bra{n}\) are eigenoperators of the Liouville superoperator \(\mathcal{L}(A) \equiv [H,A]\):
\begin{equation}
\mathcal{L}(\ket{m}\bra{n}) = E_{mn}\ket{m}\bra{n},~~~E_{mn}=E_m - E_n.
\end{equation}
The eigenvalues associated with \(\ket{m}\bra{n}\) and its Hermitian conjugate \(\ket{n}\bra{m}\) differ only by a sign.} defines a Liouville-space ket \(\kett{mn} \equiv \kett{\ket{m}\bra{n}}\) and its corresponding bra \(\braa{mn} \equiv \braa{\ket{m}\bra{n}}\). The kets \(\kett{mn}\) form a complete orthonormal basis of \(\mathfrak{L}\):
\begin{multline}
\label{mn_ortho}
\braakett{mn|m'n'}=\mathrm{Tr}\big\{(\ket{m}\bra{n})^\dag \ket{m'}\bra{n'}\big\}\\ =\braket{m|m'}\braket{n'|n}=\delta_{mm'}\delta_{nn'},
\end{multline}
\begin{equation}
\label{mn_complete}
\sum_{mn}\kett{mn}\braa{mn} = \mathbf{I},
\end{equation}
where \(\mathbf{I}\) is the identity superoperator in Liouville space. If \(\mathfrak{H}\) has dimension \(N\), then \(\mathfrak{L}\) has dimension \(N^2\).

The inner products of \(\kett{A}\) with the basis vectors \(\kett{mn}\) are
\begin{align}
\braakett{mn|A} &= \mathrm{Tr}\,\big\{\ket{n}\bra{m}A\big\} = \braket{m|A|n}=A_{mn},\notag\\[-2mm]
\label{mnA}\\[-2mm]
\braakett{A|mn} &= \mathrm{Tr}\,\big\{A^\dag\ket{m}\bra{n}\big\} = \braket{n|A^\dag|m}=A^*_{mn}.\notag
\end{align}
The completeness relation~\eqref{mn_complete} then gives the ket and bra expansions of an operator \(A\) in \(\mathfrak{L}\):
\begin{align}
\kett{A} = \sum_{mn}\kett{mn}\braakett{mn|A} = \sum_{mn} A_{mn}\kett{mn},\notag\\[-2mm]
\label{ket&braA_exp}\\[-2mm]
\braa{A} = \sum_{mn}\braakett{A|mn}\braa{mn} = \sum_{mn} A^*_{mn}\braa{mn}.\notag
\end{align}
These expansions reproduce the inner product defined in Eq.~\eqref{ScProd_def}:
\begin{equation}
\braakett{A|B} = \sum_{mn} A^*_{mn} B_{mn} = \mathrm{Tr}\{A^\dag B\}.
\end{equation}
Equation~\eqref{ket&braA_exp} also implies
\begin{equation}\label{cA}
\kett{cA} = c\kett{A},\quad \braa{cA} = c^*\braa{A},
\end{equation}
where \(c\) is a complex number.

The ket and bra corresponding to the identity operator \(I\) on \(\mathfrak{H}\) follow from Eq.~\eqref{compl}:
\begin{equation}
\kett{I} = \sum_{n} \kett{nn},\quad \braa{I} = \sum_{n} \braa{nn}.
\end{equation}
The trace \({\rm Tr}\,\{\ldots\}\) can then be written as an inner product in Liouville space:
\begin{equation}
\label{TrA_eq_MatEl}
{\rm Tr}\,\big\{A\big\}=\braakett{I|A}=\braakett{A^\dag|I}.
\end{equation}
In particular, the statistical average of an operator \(A\) in Eq.~\eqref{A_stat_aver1} can be written as
\begin{equation}
\label{A_stat_aver2}
\braakett{A} =\braakett{I|A\rho}=\braakett{A^\dag\rho|I},
\end{equation}
or, equivalently,
\begin{equation}
\label{A_stat_aver22}
\braakett{A} =\braakett{I|\rho A}=\braakett{\rho A^\dag|I}.
\end{equation}
The normalization condition for the density matrix then reads
\begin{equation}
{\rm Tr}\,\{\rho\} = \braakett{I|\rho}=\braakett{\rho|I}=1.
\end{equation}

\subsection{Creation and annihilation superoperators}

For a many-body quantum system, we use the occupation-number basis \(\{\ket{n}\}\) of the Hilbert space \(\mathfrak{H}\):
\begin{equation}
\ket{n} = a^\dag_{j_1}\ldots a^\dag_{j_n}\ket{0},\quad a^\dag_j a_j\ket{n} = n_j\ket{n},
\end{equation}
where $n=\sum_j n_j$ is the total particle number for the configuration. The creation and annihilation operators \(a^\dag_j\) and \(a_j\) satisfy the canonical relations
\begin{equation}
\label{commut_relation}
[a_i,a^\dag_j]_\sigma = \delta_{ij},\quad [a_i,a_j]_\sigma =[a^\dag_i,a^\dag_j]_\sigma =0.
\end{equation}
Here, \(\sigma = +1\) for fermions (anticommutators) and \(\sigma = -1\) for bosons (commutators).

In Liouville space, spanned by the basis vectors \(\kett{mn}\), we define left creation and annihilation superoperators that act \emph{from the left} on operators in the original Hilbert space \(\mathfrak{H}\)\,\footnote{Our definition of the left superoperators \(\vecd{a}{}\) and \(\vecc a\) coincides with that of Schmutz~\cite{Schmutz_ZPhysB30}. For right fermionic superoperators, however, we adopt a more convenient definition, as shown below. In Ref.~\cite{Schmutz_ZPhysB30}, left superoperators are denoted by a “hat” \(\,\widehat{\,\,}\,\), whereas right superoperators are denoted by a “tilde” \(\wt{\,\,}\).}:
\begin{equation}
\label{a_non_tilde}
\vecc{a}_j\kett{mn}\equiv\kett{a_j\ket{m}\bra{n}},\quad \vecd{a}{j}\kett{mn}\equiv\kett{a^\dag_j\ket{m}\bra{n}}.
\end{equation}
Since
\begin{align}
\braakett{kl|\vecc{a}_j|mn} = \braket{k|a_j|m}\delta_{ln},\notag\\[-2mm]\\[-2mm]
\braakett{kl|\vecd{a}{j}|mn} = \braket{k|a^\dag_j|m}\delta_{ln},\notag
\end{align}
the action of the superoperators \(\vecd{a}{j}\) and \(\vecc a_j\) on the basis bra \(\braa{mn}\) is
\begin{equation}\label{a_non_tilde2}
\braa{mn}\vec a_j=\braa{a^\dag_j\ket{m}\bra{n}},~~ \braa{mn}\vecd{a}{j}=\braa{a_j\ket{m}\bra{n}}.
\end{equation}
The superoperators \(\vecd{a}{j}\) and \(\vecc a_j\) are Hermitian conjugates of each other, since
\begin{equation}
\braakett{kl|\vecd{a}{j}|mn}=\braakett{mn|\vecc{a}_j|kl}^*.
\end{equation}
They also \emph{inherit} the original canonical relations~\eqref{commut_relation}:
\begin{equation}
[\vecc a_i, \vecd{a}{j}]_\sigma=\delta_{ij},~~ [\vecc a_i,  \vecc a_j]_\sigma=[\vecd{a}{i},\vecd{a}{j}]_\sigma=0.
\end{equation}
Moreover, \(\vecd{a}{j}\vecc a_j\) is the occupation-number superoperator for state \(j\):
\begin{equation}
\vecd{a}{j}\vecc a_j\kett{mn} = m_j\kett{mn},~~~\braa{mn}\vecd{a}{j}\vecc a_j = m_j\braa{mn}.
\end{equation}
Equations~(\ref{a_non_tilde}) and~(\ref{a_non_tilde2}), together with the identity \(a_j = a_j I = I a_j\), imply that\,\footnote{An alternative proof of Eqs.~\eqref{left_a_I} involves taking inner products of both sides with basis vectors; for example,
\begin{multline*}
\braakettfootnote{mn|\vecc a_i|I} = \sum_k  \braakettfootnote{mn| a_i\ket{k}\bra{k}}  \\ = \sum_k \braket{m|a_i|k}\delta_{kn}= \braket{m|a_i|n} = \braakettfootnote{mn|a_i},
\end{multline*}
which implies \(\vecc a_i\kettfootnote{I} = \kettfootnote{a_i}\). The other relations follow analogously.}
\begin{align}
  &\vecc a_j\kett{I} = \kett{a_j},~~ \vecd{a}{j}\kett{I} = \kett{a^\dag_j},\notag\\[-2mm]
\label{left_a_I}\\[-2mm]
 &\braa{I} \vecc a_j = \braa{a^\dag_j},~~ \braa{I}\vecd{a}{j} = \braa{a_j}.\notag
\end{align}
Applying the left superoperators \(\vecd{a}{j}\) and \(\vec{a}_j\) to the identity vector \(\kett{I}\) thus gives the Liouville-space kets for the creation and annihilation operators, respectively.

We now extend these relations to an operator \(A\) on \(\mathfrak{H}\) expressed as a polynomial \(A=A(a^\dag, a)\) in creation and annihilation operators:
\begin{equation}
\label{A_operator}
  A(a^\dag, a)\!=\!\sum_{mn,pq}\! c_{p_1\ldots p_m;q_1\ldots q_n}a^\dag_{p_1}\ldots a^\dag_{p_m} a_{q_1}\ldots a_{q_n}.
\end{equation}
We call \(A(a^\dag,a)\) \textit{fermion-like} (\textit{boson-like}) if each term in the expansion~\eqref{A_operator} contains an odd (even) number of fermionic operators. We assume that the expansion~\eqref{A_operator} does not mix fermion-like and boson-like terms. Repeated application of Eqs.~(\ref{a_non_tilde}) and~(\ref{a_non_tilde2}), together with property~\eqref{cA}, yields
\begin{equation}
\label{hatAmn}
  \vecc A\,\kett{mn} = \kett{A\ket{m}\bra{n}},~~~\braa{mn}\!\vecc A= \braa{A^\dag\ket{m}\bra{n}},
\end{equation}
where the left superoperator \(\vecc A\) is obtained from Eq.~\eqref{A_operator} by replacing \(a^\dag_j\) and \(a_j\) with the left superoperators \(\vecd{a}{j}\) and \(\vecc a_j\), respectively. Thus, \(\vecc A=A(\vecd{a}{}, \vecc a)\).

Using Eq.~\eqref{hatAmn} and the definition of the inner product~\eqref{ScProd_def}, we obtain the matrix elements of \(\vecc A\):
\begin{equation}
\label{kl_leftA_mn}
\braakett{kl|\vecc A\,|mn} = \braket{k|A|m}\delta_{ln}.
\end{equation}
The Hermitian conjugate superoperator \((\vecc A\,)^\dag\) is defined by
\begin{equation}
\braakett{kl|(\vecc A\,)^\dag|mn} = \braakett{mn|\vecc A\,|kl}^*.
\end{equation}
Since \(\braakett{mn|\vecc A\,|kl}^* = \braakett{kl|\,\vecc{\!A^\dag\!}\,|mn}\), we have \((\vecc A\,)^\dag= \vecc{\!A^\dag\!}\).

For the operator~\eqref{A_operator}, the relations~\eqref{hatAmn} give the following representations of its ket and bra vectors in Liouville space:
\begin{equation}\label{left_A_vec}
 \kett{A} =\vecc A\,\kett{I},~~~ \braa{A}=\braa{I}\vecc{\!A^\dag\!}\,.
\end{equation}
Using Eq.~\eqref{TrA_eq_MatEl}, we then obtain
\begin{equation}
\label{Tr_IAI}
\mathrm{Tr}\{A\}=\braakett{I|\vecc A\,|I}.
\end{equation}
A fermion-like operator \(A\) has vanishing diagonal matrix elements in the occupation-number basis, so \(\mathrm{Tr}\{A\}=0\).

For a product of operators \(A\) and \(B\), we have \(\overrightarrow{AB} = \vecc A\vecc B\) and \((\vecc A\vecc B)^\dag = \vecc{\!B^\dag\!}\,\vecc{\!A^\dag}\).\,\footnote{Indeed,
\(
 (\vecc A\vecc B)^\dag = (\overrightarrow{AB})^\dag = \overrightarrow{(AB)^\dag} = \overrightarrow{B^\dag\!A^\dag} =\vecc{\!B^\dag\!}\,\vecc{\!A^\dag\!}.
\)}
It follows that
\begin{align}
 &\kett{AB} =  \vecc A\vecc B\, \kett{I} = \vecc A\,\kett{B},\notag\\[-2mm]
\label{leftAB_prop}\\[-2mm]
 &\braa{AB} =  \braa{I}\vecc{\!B^\dag\!}\,\,\vecc{\!A^\dag\!} = \braa{B}\vecc{\!A^\dag}.\notag
\end{align}
These rules are consistent with both Eq.~\eqref{cA} and the definition of the inner product in Liouville space~\eqref{ScProd_def}:
\begin{align}
\braakett{A|B} =  \braakett{I|\,\vecc{\!A^\dag\!}\, \vecc B|I} =\braakett{I|A^\dag B}= \braakett{B^\dag A| I},
\end{align}
where we have used Eq.~\eqref{Tr_IAI}.
Using the relations~\eqref{leftAB_prop}, we can express the statistical average~\eqref{A_stat_aver2} of an observable \(A\) as a matrix element of the corresponding left superoperator:
\begin{equation}
\label{A_stat_aver3}
\braakett{A}= \braakett{I|\vecc A\,|\rho} = \braakett{\rho|\vecc A\,|I}.
\end{equation}

Using the left superoperators defined by Eqs.~(\ref{a_non_tilde}) and~(\ref{a_non_tilde2}), we can write the ket vector \(\kett{H\rho(t)}\) in the von Neumann equation~\eqref{fonNeyman_Liouv} as \(\vecc H\kett{\rho(t)}\). Here, \(\vecc H = H(\vecd{a}\,, \vecc a)\) is the left superoperator corresponding to the Hamiltonian \(H=H(a^{\dag},a)\). To cast Eq.~\eqref{fonNeyman_Liouv} into the Schr\"{o}dinger form~\eqref{Neiman_Schredinger}, we must also define a superoperator \(\cev{H}\) that acts on the density matrix \emph{from the right}, such that \(\cev{\!\! H}\kett{\rho(t)} = \kett{\rho(t)H}\). We therefore introduce right creation and annihilation superoperators by analogy with the left ones:
\begin{align}
&\cev a_j\kett{mn}\equiv\kett{\ket{m}\bra{n}a^\dag_j},~~ \cev a^\dag_j\kett{mn}\equiv\kett{\ket{m}\bra{n}a_j},\notag\\[-2mm]
\label{right_a}\\[-2mm]
&\braa{mn}\cev a_j\equiv\braa{\ket{m}\bra{n}a_j},~~ \braa{mn}\cev a^\dag_j\equiv\braa{\ket{m}\bra{n}a^\dag_j}.\notag
\end{align}
With this definition, \(\cev a_j\) and \(\cev a^\dag_j\) are Hermitian conjugates of each other and satisfy the canonical relations~\eqref{commut_relation}. They also obey
\begin{align}
\cev a_j\kett{I} = \kett{a^\dag_j},~~ \cev a^\dag_j\kett{I} = \kett{a_j},\notag\\[-2mm]
\\[-2mm]
 \braa{I} \cev a_j = \braa{a_j},~~ \braa{I}\cev a^\dag_j = \braa{a^\dag_j},\notag
\end{align}
and \(\cev a_j^\dag\,\cev a_j\) is the occupation-number superoperator for state \(j\):
\begin{equation}
\label{right_PN_oper}
  \cev a_j^\dag\,\cev a_j\kett{mn} = n_j\kett{mn}, \quad \braa{mn}\cev a_j^\dag\,\cev a_j = n_j\braa{mn}.
\end{equation}
These definitions make the left and right superoperators commute in both fermionic and bosonic systems:
\begin{equation}
   [\,\cev a_i, \vecd{a}{j}]_{-1} = [\vecc a_i, \cev a^\dag_j]_{-1} =[\,\cev a_i,  \vecc a_j]_{-1}=[\,\cev a^\dag_i, \vecd{a}{j}]_{-1}=0.
\end{equation}
Thus, the combined set of left and right creation and annihilation superoperators satisfies the original canonical relations~\eqref{commut_relation} only for bosonic systems. For fermionic systems, the required mixed anticommutation relations between left and right superoperators are not satisfied.

For the full set to satisfy the canonical relations~\eqref{commut_relation}, the right fermionic superoperators must \emph{anticommute} with the left ones. These mixed anticommutation relations are also required for canonical transformations that mix the two sets, such as the thermal Bogoliubov transformation. We therefore adapt the approach of Ref.~\cite{Buot1997} and treat the fermionic and bosonic cases together. We retain the definition of the left superoperators given in Eq.~\eqref{a_non_tilde} and define the right superoperators by
\begin{align}
\cev a_j\kett{mn}\equiv \alpha(m,n)\kett{\ket{m}\bra{n}a^\dag_j},\notag\\[-2mm]\label{tilde_gen1}\\[-2mm]
\cev a^\dag_j\kett{mn}\equiv \beta(m,n)\kett{\ket{m}\bra{n}a_j},\notag
\end{align}
where \(\alpha(m,n)\) and \(\beta(m,n)\) are complex coefficients depending on the total particle numbers \(m=\sum_j m_j\) and \(n=\sum_j n_j\). We impose the following conditions:
\begin{enumerate}
\item The right creation and annihilation superoperators satisfy the canonical relations~\eqref{commut_relation}.

\item The superoperators \(\cev a^\dag_j\) and \(\cev a_j\) are Hermitian conjugates of each other, i.e.,
\(\braakett{m_1n_1|\,\cev a^\dag_j|m_2n_2}=\braakett{m_2n_2|\, \cev a_j|m_1n_1}^*\).

\item Left and right creation and annihilation superoperators commute with each other for bosons and anticommute for fermions.

\item \(\cev a^\dag_i\kett{I}=c\kett{a_i}\), where \(c\) is a complex number.\label{ca_condition}
\end{enumerate}

Appendix~\ref{SuperOper_Details} shows that these conditions uniquely determine the functions \(\alpha(m,n)\) and \(\beta(m,n)\) up to a phase factor:
\begin{align}
\label{alpha&beta_def}
  \beta(m,n) &= c(-\sigma)^{m+n}, \notag \\ \alpha(m,n) &= c^*(-\sigma)^{m+n+1}~~\text{and}~~cc^*=1.
\end{align}
For bosons (\(\sigma = -1\)), the choice \(c=+1\) reproduces definition~\eqref{right_a}.
Schmutz~\cite{Schmutz_ZPhysB30} also chose \(c=+1\) for the right fermionic superoperators. The shortcomings of this choice are discussed below. Following our earlier work~\cite{Dzhioev_JCP134(2),Dzhioev_JCP134,Dzhioev_JPhCondMatt24,Dzhioev_JPhA47,Dzhioev_JPhA48}, we choose \(c=i\) for the right fermionic superoperators. Expressed in our notation, Schmutz's right fermionic superoperators are
\begin{align}
\label{Schmuts_our_def}
\begin{array}{ccc}
(\text{Schmutz’s definition})  & & (\text{our definition}) \\
\cev a     \!\!\!&\!\!\!\leftrightarrow\!\!\! &\!\!\!  i\,\cev a  \\[2mm]
\cev a^\dag \!\!\!&\!\!\! \leftrightarrow\!\!\! &\!\!\! -i\,\cev a^\dag.\\
\end{array}
\end{align}
With this choice of phase, the right fermionic superoperators act on the basis kets in Liouville space as
\begin{align}
\label{a_tilde_ket}
 \cev a_j\kett{mn} = i(-1)^{m+n}\kett{\ket{m}\bra{n}a^\dag_j}, \notag\\
 \cev a^\dag_j\kett{mn} = i(-1)^{m+n}\kett{\ket{m}\bra{n}a_j}.
\end{align}

Using the matrix elements of the right fermionic superoperators
\begin{align}
\braakett{kl|\,\cev a_j|mn} &= i(-1)^{m+n}\delta_{km}\braket{n|a^\dag_j|l} \notag \\
&=-i(-1)^{k+l}\delta_{km}\braket{n|a^\dag_j|l},\notag\\[-2mm]
\\[-2mm]
\braakett{kl|\,\cev a^\dag_j|mn} &=  i(-1)^{m+n}\delta_{km}\braket{n|a_j|l}\notag \\
&=-i(-1)^{k+l}\delta_{km}\braket{n|a_j|l},\notag
\end{align}
we obtain their action on the basis bras:
\begin{align}
\label{a_tilde_bra}
\braa{mn}\cev a_j & = -i(-1)^{m+n}\braa{\ket{m}\bra{n}a_j},\notag\\[-2mm]
\\[-2mm]
\braa{mn}\cev a^\dag_j & = -i(-1)^{m+n}\braa{\ket{m}\bra{n}a^\dag_j}.\notag
\end{align}
The product \(\cev a^\dag_j\, \cev a_j\) also satisfies Eq.~\eqref{right_PN_oper} and is therefore the occupation-number superoperator for state \(j\).

Using the left and right fermionic creation superoperators, we can express the basis vectors in Liouville space as
\begin{equation}
\label{Dmn}
  \kett{mn} = \mathcal{D}_{mn}\kett{00},\quad \braa{mn} = \braa{00} \mathcal{D}_{mn}^\dag,
\end{equation}
where \(\mathcal{D}_{mn}= \sigma_n\vecd{a}{p_1}\ldots\vecd{a}{p_m}\cev a^\dag_{q_1}\ldots\cev a^\dag_{q_n}\) and
\begin{equation}
\label{sigma_n_def}
  \sigma_n=(-i)^{n^2}=\left\{
    \begin{array}{c}
    -i,~~n=2k+1 \\
    +1,~~n=2k.~~~~
  \end{array}\right.
\end{equation}
The ket \(\kett{00}\) is the vacuum for the annihilation superoperators \(\vecc a_j\) and \(\cev a_j\), while the bra \(\braa{00}\) is the vacuum for the creation superoperators \(\vecd{a}{j}\) and \(\cev{a}^\dag_{j}\). Since
\begin{equation}
\kett{nn}= (-i)^n \vecd{a}{j_1}\cev{a}^\dag_{j_1}\ldots\vecd{a}{j_n}\cev{a}^\dag_{j_n}\kett{00},
\end{equation}
the identity vector \(\kett{I}\) can be written as
\begin{equation}
\kett{I}=\exp\Big (-i\sum_j \vecd{a}{j}\cev{a}^\dag_{j}\Big )\kett{00}.
\end{equation}

Repeated application of Eqs.~(\ref{a_tilde_ket}) and~(\ref{a_tilde_bra}), together with property~\eqref{cA}, yields the following relations for a fermion-like operator \(A(a^\dag,a)\) of the form~\eqref{A_operator}:
\begin{align}
\label{rightAmn1}
\cev{\!A}\,\kett{mn} & = i(-1)^{m+n}\kett{\ket{m}\bra{n}A^\dag},\notag\\[-2mm]
\\[-2mm]
\braa{mn}\cev{\!A} & = -i(-1)^{m+n}\braa{\ket{m}\bra{n}A},\notag
\end{align}
where the right superoperator \(\cev{\! A}\) is constructed from \(A(a^\dag,a)\) by replacing \(a^\dag_j\) and \(a_j\) with \(\cev a^\dag_j\) and \(\cev a_j\), respectively, and taking the complex conjugates of all numerical coefficients. Thus, \(\cev{\!A} = A^{(*)}(\cev a^\dag, \cev a)\), where the superscript \(^{(*)}\) denotes complex conjugation of \(c\)-numbers only.
For a boson-like operator, the corresponding relations are
\begin{equation}
\label{rightAmn2}
\cev{\!A}\,\kett{mn} = \kett{\ket{m}\bra{n}A^\dag},~~~\braa{mn}\cev{\!A}= \braa{\ket{m}\bra{n}A}.
\end{equation}

In the fermionic basis, the matrix elements of the right superoperator \(\cev{\!A}\) are given by [cf.~Eq.~\eqref{kl_leftA_mn}]
\begin{equation}
\label{kl_rightA_mn}
\braakett{kl|\,\cev{\!A}\,|mn} = \sigma^*_{k+l}\,\sigma_{m+n} \braket{n|A^\dag|l}\delta_{km}.
\end{equation}
This expression applies to both fermion-like and boson-like operators \(A\). It also follows from relation~\eqref{mn_C_kl}, derived below. As in the case of left superoperators, the identity \(\braakett{mn|\,\cev{\!A}|kl}^* = \braakett{kl|\,\cev{\!A^\dag\!}\,|mn}\) implies that \((\,\cev{\!A})^\dag = \cev{\!A^\dag\!}\).

Using the properties~\eqref{rightAmn1} and the representations~\eqref{left_A_vec}, we obtain
\begin{align}
\label{A_substitut}
\kett{A}=\vecc A\, \kett{I} = \sigma_A\,\, \cev{\! A^\dag} \kett{I},\notag\\[-2mm]\\[-2mm]\braa{A} = \braa{I}\vecc{\!A^\dag\!} = \sigma^*_A \braa{I}\cev{\! A}\,,\notag
\end{align}
where \(\sigma_A=-i\) if \(A(a^\dag,a)\) is fermion-like and \(\sigma_A=+1\) if it is boson-like. Thus, any such vector in Liouville space can be obtained by applying either a left or a right superoperator to the identity vector \(\kett{I}\). Equation~\eqref{A_substitut} also implies
\begin{align}
(\vecc A -  \sigma_A\,\, \cev{\! A^\dag}) \kett{I}=0,\notag\\[-2mm]\\[-2mm]\braa{I}(\vecc{A^\dag\!} - \sigma^*_A\,\, \cev{\! A})=0\notag
\end{align}
and
\begin{equation}
\label{Tr_IAI2}
\mathrm{Tr}\,\{A\}=\braakett{I|\vecc A\,|I} = \braakett{I|\,\cev{\! A^\dag}|I},
\end{equation}
where, in the last equality, we have used the fact that \(\mathrm{Tr}\{A\}=0\) for fermion-like \(A\).

For products of right superoperators, we have \(\quad\cev{\!\! A}\,\cev{\! B} =\overleftarrow{AB}\) and \((\,\,\cev{\!\! A}\,\cev{\! B})^\dag = \cev{\!B^\dag\!}\,\cev{\!A^\dag\!}\). Using Eqs.~\eqref{A_substitut} and~\eqref{leftAB_prop}, we obtain
\begin{align}
\vecc A\,\kett{B}  =\kett{AB} = \sigma_{AB}\,\,\cev{\!B^\dag\!}\,\cev{\!A^\dag\!}\,\kett{I} =
\sigma_{AB}\,\sigma^*_A\,\,\cev{\!B^\dag\!}\,\kett{A},&\notag\\[-2mm]
\label{AB_property}\\[-2mm]
\braa{B}\vecd{A}{}  =\braa{AB} = \sigma^*_{AB}\braa{I}\cev{\!A}\,\cev{\! B} =
\sigma^*_{AB}\,\sigma_A\braa{A}\,\cev{\!B}.&\notag
\end{align}
Note that \(\sigma_{AB}\,\sigma^*_A =i\) if both \(A\) and \(B\) are fermion-like, and \(\sigma_{AB}\,\sigma^*_A=\sigma_B\) if at least one of them is boson-like. Equations~\eqref{leftAB_prop} and~\eqref{AB_property} thus allow us to represent the product \(AB\) by applying either a left or a right superoperator to a vector in Liouville space. Either factor can therefore serve as the “state vector” in this representation.

Relations~\eqref{AB_property} are consistent with the definition of the inner product in Liouville space~\eqref{ScProd_def}:
\begin{multline}
\braakett{A|B} = \sigma^*_A\,\sigma_B \braakett{I|\,\cev{\!A}\, \cev{\! B^\dag}|I} \\
= \sigma^*_A\,\sigma_B\,\sigma_{AB}\braakett{I|B A^\dag}
= \braakett{I|A^\dag B} \\ = \sigma^*_A\,\sigma_B\,\sigma^*_{AB}\braakett{AB^\dag|I}= \braakett{B^\dag A|I}.
\end{multline}
Here we have used the fact that these matrix elements vanish when \(AB\) is fermion-like.

Since the density matrix \(\rho\) is boson-like, the statistical average \(\braakett{A}=\mathrm{Tr}\{A\rho\}\) can be nonzero only for boson-like \(A\). Using Eqs.~\eqref{A_stat_aver22} and~\eqref{AB_property}, we obtain
\begin{equation}
\label{A_stat_aver4}
\braakett{A}= \braakett{I|\cev{A^\dag}|\rho} = \braakett{\rho|\,\cev{\! A^\dag}|I}.
\end{equation}
The statistical average of an operator \(A\) can therefore be expressed as a matrix element of either a left or a right superoperator (cf.~Eq.~\eqref{A_stat_aver3}).

For fermionic superoperators, relations~\eqref{A_substitut} and~\eqref{AB_property} take this form only when the right creation and annihilation superoperators are defined according to Eq.~\eqref{a_tilde_ket}. If the right fermionic superoperators are instead defined as in Schmutz’s work~\cite{Schmutz_ZPhysB30} (i.e., by setting \(c=1\) in Eq.~\eqref{alpha&beta_def}), relations analogous to~\eqref{A_substitut} can be obtained only for operators \(A(a^\dag,a)\) for which the factor \((-1)^{(m-n+1)(m-n)/2}\) is the same for every term in the expansion~\eqref{A_operator}. In that case,
\begin{equation}\label{A_Schmutz}
\vecc A\, \kett{I} = (-1)^{(\eta+1)\eta/2}\,\cev{\! A^\dag}\kett{I},
\end{equation}
where \(\eta = m-n\) (see Eq.~(2.31) in Ref.~\cite{Schmutz_ZPhysB30}). Similarly, with Schmutz’s definition, relations analogous to~\eqref{AB_property} hold only when the factor
\[
(-1)^{(m_B-n_B+1)(m_B-n_B)/2}(-1)^{(m_B+n_B)(m_A+n_A)}
\]
is the same for every pair of terms in the expansions of \(A\) and \(B\). For example, if \(B\) conserves particle number (i.e., \(m_B=n_B\)), then \(\kett{AB} = \cev{\!B^\dag\!}\,\kett{A}\). With our definition~\eqref{a_tilde_ket}, however, the relation \(\kett{AB} = \cev{\!B^\dag\!}\,\kett{A}\) holds for \emph{all} boson-like operators \(B\). Our definition~\eqref{a_tilde_ket} therefore extends the applicability of relations such as~\eqref{A_substitut} and~\eqref{AB_property}. As shown below, it also greatly simplifies the use of the equation-of-motion method to study the spectral properties of hot systems.

Using the product rules above and the fact that the Hamiltonian \(H(a^\dag,a)\) is boson-like and Hermitian, we obtain \(\kett{\rho(t) H} = \cev{\!\! H} \kett{\rho(t)}\). Here, \(\cev{\! H^\dag} = \cev{\!\! H} = H^{(*)}(\,\cev a^\dag, \cev a)\). Thus, the Liouville superoperator \(\mathcal{L}\) in the Schr\"{o}dinger equation~\eqref{Neiman_Schredinger} for \(\kett{\rho(t)}\) takes the explicit form
\begin{equation}
\label{thH_SupOper}
\mathcal{L} = \vecc H -~\cev{\!\! H}.
\end{equation}
This superoperator is Hermitian, \(\mathcal{L}=\mathcal{L}^\dag\).

The Liouvillian \(\mathcal{L}\) generates time translations in Liouville space. To see this, consider an operator \(A\) with Heisenberg-picture representation \(A(t)\). The corresponding left superoperator is
\begin{equation}
\label{Heis_leftA}
  \vecc{A}(t) = \ex^{i\vecc Ht}\, \vecc{A}\ex^{-i\vec Ht} = \ex^{i\mathcal{L} t}\,\vecc{A}\ex^{-i\mathcal{L} t},
\end{equation}
where we have used \([\,\cev{\! H},\vec A] = 0\), since \(H\) is boson-like.
Similarly, the Heisenberg-picture right superoperator is
\begin{equation}
\label{Heis_rightA}
\cev{\! A}(t) = \ex^{i\mathcal{L}t}\,\cev{\! A}\ex^{-i\mathcal{L} t}.
\end{equation}
Thus, any superoperator \(\mathcal{C}\) formed as a linear combination of products of left and right superoperators has the Heisenberg-picture representation
\begin{equation}
\label{Heis_C}
\mathcal{C}(t) =  \ex^{i\mathcal{L} t} \mathcal{C} \ex^{-i\mathcal{L} t},
\end{equation}
which proves the stated property.

Equation~\eqref{A_substitut} implies that \(\kett{I}\) and \(\braa{I}\) are, respectively, right and left eigenvectors of the Liouvillian \(\mathcal{L}\) with zero eigenvalue:
\begin{equation}
  \mathcal{L}\kett{I} =0,~~~\braa{I} \mathcal{L}=0.
\end{equation}
Evolution governed by Eq.~\eqref{Neiman_Schredinger} therefore preserves the normalization of the density matrix:
\begin{equation}
  \frac{\partial}{\partial t}\mathrm{Tr}\,\{\rho(t)\}= \braa{I}\frac{\partial}{\partial t}\kett{\rho(t)} =-i\braakett{I| \mathcal{L}|\rho(t)}=0.
\end{equation}
When the density matrix is represented by a bra vector in Liouville space, the corresponding Schr\"{o}dinger equation takes the form
\begin{equation}\label{Neiman_Schredinger2}
 -i\frac{\partial}{\partial t}\braa{\rho(t)} =\braa{\rho(t)}\mathcal{L},
\end{equation}
where we have used property~\eqref{cA}. Equations~\eqref{Neiman_Schredinger} and~\eqref{Neiman_Schredinger2} show that a stationary (time-independent) density matrix also corresponds to right and left eigenvectors \(\kett{\rho}\) and \(\braa{\rho}\) of \(\mathcal{L}\) with zero eigenvalue:
\begin{equation}
\mathcal{L}\kett{\rho}=0,~~~\braa{\rho}\mathcal{L}=0.
\end{equation}

We have thus shown that, within the superoperator formalism, calculating statistical averages reduces to solving the Schr\"{o}dinger equation~\eqref{Neiman_Schredinger} (or~\eqref{Neiman_Schredinger2}) for a given initial condition\,\footnote{For a time-independent Liouvillian, the formal solution of Eq.~\eqref{Neiman_Schredinger} is
\begin{equation*}
  \kettfootnote{\rho(t)} = \ex^{-i\mathcal{L}(t-t_0)}\kettfootnote{\rho(t_0)}.
\end{equation*}}
and then evaluating matrix elements of left or right superoperators according to Eqs.~\eqref{A_stat_aver3} and~\eqref{A_stat_aver4}, respectively. The passage from the von Neumann equation to the Schr\"{o}dinger equation doubles the set of creation and annihilation operators. In this representation, the mixed state described by the density matrix \(\rho\) is encoded in a single Liouville-space ket \(\kett{\rho}\).

In Refs.~\cite{Dzhioev_JCP134(2),Dzhioev_JCP134,Dzhioev_JPhCondMatt24,Dzhioev_JPhA47,Dzhioev_JPhA48}, the superoperator formalism was applied to study electron transport through correlated quantum systems. These studies showed that the equation for the density matrix can also be cast in Schr\"{o}dinger form when the dynamics of an open quantum system are governed by a Lindblad equation.\,\footnote{In Refs.~\cite{Dzhioev_JCP134(2),Dzhioev_JCP134,Dzhioev_JPhCondMatt24,Dzhioev_JPhA47,Dzhioev_JPhA48}, the superoperator representation of the Lindblad equation for the density matrix of an open quantum system was obtained using relations~\eqref{AB_property} in the form
\begin{equation}
\kettfootnote{A\rho B} = \sigma_B\,\vec A\,\cev{B^\dag}\kettfootnote{\rho}.
\end{equation}
Terms of the form \(A\rho B\) occur in the dissipative part of the Lindblad equation~\cite{Breuer2010_ru}.}
In this case, however, the evolution superoperator is non-Hermitian, \(\mathcal{L}^\dag \ne \mathcal{L}\).

\subsection{Tilde conjugation}

The matrix elements of the right and left fermionic annihilation superoperators defined above are related by\,\footnote{Equation~\eqref{a_tilde_ket} gives
\begin{equation*}
\braakettfootnote{kl|\,\cev a_j\, |mn} = i(-1)^{(m+n)}\braakettfootnote{lk|\vecc a_j|nm}^*.
\end{equation*}
A matrix element can be nonzero only if \(k+l = m+n-1\), in which case
\begin{multline*}
\sigma^*_{k+l}\,\sigma_{m+n} = (+i)^{(k+l)^2}(-i)^{(m+n)^2} \\= (+i)^{(k+l+m+n)(k+l-m-n)} \\
= (+i)^{-2(m+n)+1} = i(-1)^{(m+n)}.
\end{multline*}}
\begin{equation}
\label{mn_a_kl}
\braakett{kl|\,\cev a_j\, |mn} = \sigma^*_{k+l}\,\sigma_{m+n}\braakett{lk|\vecc a_j|nm}^*,
\end{equation}
where \(\sigma_{m+n}\) is defined in Eq.~\eqref{sigma_n_def}. The same relation holds for the corresponding creation superoperators. Equation~\eqref{mn_a_kl} also remains valid when the left and right superoperators are interchanged.

Consider a superoperator \(\mathcal{C}\) expressed as a polynomial in left and right creation and annihilation superoperators:
\begin{equation}
\label{C_sup_def}
\mathcal{C} = \mathcal{C}(\vecd{a}{}, \vecc a, \cev a^\dag, \cev a).
\end{equation}
Combining Eq.~\eqref{mn_a_kl} with the completeness relation~\eqref{mn_complete} for the basis \(\kett{mn}\), we obtain
\begin{align}
\label{mn_C_kl}
\braakett{kl|\,\mathcal{C}\,|mn}  =& \sigma^*_{k+l}\,\sigma_{m+n}\braakett{lk|\,\wt{\mathcal{C}}\,|nm}^* \notag\\ & =
 \sigma^*_{k+l}\,\sigma_{m+n}\braakett{nm|\,\wt{\mathcal{C}^\dag}\,|lk},
\end{align}
where \(\wt{\mathcal{C}} = \mathcal{C}^{(*)}(\cev a^\dag, \cev a,\vecd{a}{}, \vecc a)\) is the \emph{tilde-conjugate} superoperator. Tilde conjugation interchanges left and right superoperators and complex-conjugates only the \(c\)-number coefficients, as indicated by the star. It obeys the following rules\,\footnote{The double tilde-conjugation rule, given by the last relation in Eq.~\eqref{TCR_super}, follows from Eq.~\eqref{mn_C_kl}:
\begin{equation*}
    \braakettfootnote{kl|\,(\wt{\mathcal{C}})\,\,\wt{}\,\,|mn} = \sigma^*_{k+l}\,\,\sigma_{m+n}\braakettfootnote{lk|\,\wt{\mathcal{C}}\,|nm}^*=\braakettfootnote{kl|\,{\mathcal{C}}\,|mn}.
\end{equation*}}:
\begin{align}
(\alpha_1 \mathcal{C}_1 + \alpha_2 \mathcal{C}_2)\,\,\wt{} &=  \alpha^*_1\, \wt{\mathcal{C}}_1 + \alpha^*_2\, \wt{\mathcal{C}}_2,\notag\\
(\mathcal{C}_1 \mathcal{C}_2)\,\,\wt{} &= \wt{\mathcal{C}}_1\wt{\mathcal{C}}_2,\notag\\[-2mm]
\label{TCR_super}\\[-2mm]
(\mathcal{C}^\dag)\,\,\wt{} &= (\wt{\mathcal{C}}\,)^\dag,\notag\\
(\wt{\mathcal{C}})\,\,\wt{} & = \mathcal{C}.\notag
\end{align}
These rules associate each superoperator \(\mathcal{C}\) with a tilde conjugate \(\wt{\mathcal{C}}\) satisfying Eq.~\eqref{mn_C_kl} for any pair of basis vectors \(\kett{mn}\) and \(\kett{kl}\). Since \(\cev{\! A} = (\vecc A\,)\,\wt{}\) and \(\vecc A = (\,\cev{\! A})\,\wt{}\), the Liouvillian~\eqref{thH_SupOper} changes sign under tilde conjugation:
\begin{equation}\label{tcL_eq_minL}
  \wt{\mathcal{L}} = -\mathcal{L}.
\end{equation}
Equation~\eqref{mn_C_kl} also relates the matrix elements of the left superoperator \(\vecc A = A(\vecd{a}{},\vecc a)\) to those of the right superoperator \(\cev{\! A} = A^{(*)}(\cev a^\dag,\cev a)\). In particular, it gives Eq.~\eqref{kl_rightA_mn} for \(\braakett{kl|\,\cev{\! A}|mn}\).

Tilde conjugation is closely related to the Liouville conjugation operator \(\mathbb{C}_L\)~\cite{BenReuven_PhRev141}:
\begin{equation}
 \mathbb{C}_L\kett{mn}=\kett{nm},~~~\mathbb{C}_L = \mathbb{C}^{-1}_L.
\end{equation}
Using the representation \(\kett{mn} = \mathcal{D}_{mn}\kett{00}\), with \(\mathcal{D}_{mn}\) defined in Eq.~\eqref{Dmn}, we obtain the tilde-conjugate basis ket
\begin{equation}\label{tc_ket}
  \kett{\wt{mn}}\equiv \wt{\mathcal{D}}_{mn}\kett{00} = \sigma^*_{m+n}\kett{nm}.
\end{equation}
The corresponding tilde-conjugate bra is
\begin{equation}\label{tc_bra}
  \braa{\wt{mn}}\equiv \braa{00}\wt{\mathcal{D}^\dag}_{mn} = \sigma_{m+n}\braa{nm}.
\end{equation}
For even \(m+n\), tilde conjugation coincides with Liouville conjugation on the basis vectors. For odd \(m+n\), tilde conjugation introduces an additional phase factor of \(+i\) for kets and \(-i\) for bras.

Using Eqs.~\eqref{tc_ket} and~\eqref{tc_bra}, we can write Eq.~\eqref{mn_C_kl} more compactly as
\begin{align}\label{mn_C_kl2}
\braakett{kl|\,\mathcal{C}\,|mn} = \braakett{\wt{kl}|\,\wt{\mathcal{C}}\,|\wt{mn}}^* = \braakett{\wt{mn}|\,\wt{\mathcal{C}^\dag}\,|\wt{kl}}.
\end{align}
These equalities extend to arbitrary vectors. Let \(\kett{O}\) be a vector in Liouville space with the expansion
\begin{equation}
  \kett{O}  = \sum_{mn} O_{mn}\kett{mn},~~~~ O_{mn} = \braakett{mn|O}.
\end{equation}
We define its tilde conjugate \(\kett{\wt O}\) by
\begin{equation}\label{tc_vec_def}
\kett{\wt O}  = \sum_{mn} O^*_{mn}\kett{\wt{mn}} = \sum_{mn} O^*_{nm}\sigma^*_{m+n}\kett{mn},
\end{equation}
so that \(\braakett{mn|\wt O}=O^*_{nm}\sigma^*_{m+n}\). Applying tilde conjugation twice leaves the vector unchanged:
\begin{equation}
\kett{\wt{\wt O}}  = \sum_{mn} O_{nm}\sigma_{m+n}\kett{\wt{mn}} = \kett{O}.
\end{equation}
For two arbitrary vectors, Eq.~\eqref{mn_C_kl2} gives
\begin{align}
\label{O1_C_O2}
  \braakett{O_1|\,\mathcal{C}\,|O_2} = \braakett{\wt O_1|\,\wt{\mathcal{C}}\,|\wt O_2}^* = \braakett{\wt O_2|\,\wt{\mathcal{C}^\dag}\,|\wt O_1}.
\end{align}
Setting \(\mathcal{C}\) equal to the identity superoperator \(\mathbf{I}=\wt{\mathbf{I}}\) [Eq.~\eqref{mn_complete}] in Eq.~\eqref{O1_C_O2}, we obtain
\begin{align}
\label{O1_O2}
\braakett{O_1|O_2} = \braakett{\wt O_1|\wt O_2}^* = \braakett{\wt O_2|\wt O_1}.
\end{align}

A vector \(\kett{\theta}\) is \emph{tilde-invariant}\label{tilde_inv_def} if \(\kett{\theta} = \kett{\wt\theta}\), i.e., if \(\braakett{mn|\theta}=\braakett{mn|\wt\theta}\) for every basis vector \(\kett{mn}\). If \(A\) is a Hermitian boson-like operator, then \(\kett{A}\) is tilde-invariant, since \(\braakett{mn|A} = \braakett{mn|\wt A} = A_{mn}\). The vacuum \(\kett{00}\) is tilde-invariant by definition. The identity vector \(\kett{I}\) and the density-matrix vector \(\kett{\rho}\) are also tilde-invariant.\,\footnote{
When the time evolution preserves tilde invariance of the density matrix, the generator satisfies \(\wt{\mathcal{L}} = -\mathcal{L}\), even when \(\mathcal{L}\ne\mathcal{L}^\dag\)~\cite{Dzhioev_JCP134(2),Dzhioev_JCP134,Dzhioev_JPhCondMatt24,Dzhioev_JPhA47,Dzhioev_JPhA48}.} For tilde-invariant vectors, Eq.~\eqref{O1_C_O2} reduces to
\begin{equation}
\label{ICI}
\braakett{\theta_1|\,\mathcal{C}\,|\theta_2} =  \braakett{\theta_1|\,\wt{\mathcal{C}}\,|\theta_2}^* =
\braakett{\theta_2|\,\wt{\mathcal{C}^\dag}\,|\theta_1}.
\end{equation}

Let \(\kett{O}\equiv\mathcal{O}\kett{\theta}\), where \(\kett{\theta}\) is tilde-invariant and \(\mathcal{O}\) is a superoperator of the form~\eqref{C_sup_def}. We now show that \(\kett{\wt O} = \wt{\mathcal{O}}\kett{\theta}\), where \(\wt{\mathcal{O}}\) is the tilde conjugate of \(\mathcal{O}\). For any basis vector \(\kett{mn}\), we have
\begin{multline}
\label{tilde_O_eq_tilde_state}
\braakett{mn|\wt{\mathcal{O}}|\theta} = \braakett{\wt{mn}|\mathcal{O}|\theta}^* =
\braakett{\wt{mn}|O}^*  \\
  =\sigma^*_{m+n}\braakett{nm|O}^* =\sigma^*_{m+n}O^*_{nm} = \braakett{mn|\wt O},
\end{multline}
which proves the equality. Thus, applying the tilde-conjugate superoperator \(\wt{\mathcal{O}}\) to \(\kett{\theta}\) gives the tilde-conjugate vector \(\kett{\wt O}\).

With the definition of the right fermionic creation and annihilation superoperators in Eq.~\eqref{a_tilde_ket}, the identities~\eqref{ICI} hold for an arbitrary superoperator \(\mathcal{C}\) and its tilde conjugate \(\wt{\mathcal{C}}\) between tilde-invariant vectors. With Schmutz's definition of the right superoperators, these identities need not hold for the same reference vectors. To see this, write \(\mathcal{C}\) as
\begin{equation}
  \mathcal{C} = \sum_i c_i\vecc A_i\,\cev{\! B_i},
\end{equation}
where \(\vecc A_i\) and \(\cev{\! B_i}\) are monomials in left and right creation and annihilation superoperators, respectively. We take \(\kett{\theta} = \kett{I}\) and define \(\eta_{A_i} = m_{A_i}-n_{A_i}\), \(N_{A_i} = m_{A_i}+n_{A_i}\), \(\eta_{B_i} = m_{B_i}-n_{B_i}\), and \(N_{B_i} = m_{B_i}+n_{B_i}\) (cf.~Eq.~\eqref{A_operator}). Equation~\eqref{A_Schmutz} then gives
\begin{multline}
\braakett{I|\vecc A_i\, \cev{\! B_i}|I} = (-1)^{(\eta_{A_i}+1)\eta_{A_i}/2}\\ \times(-1)^{(\eta_{B_i}+1)\eta_{B_i}/2} (-1)^{N_{A_i}N_{B_i}}\braakett{I|\,\cev{\! A_i}\vecc B_i\,|I}^* \\ = (-1)^{N_{A_i}N_{B_i}}\braakett{I|\cev{\! A_i}\vecc B_i|I}^*,
\end{multline}
where the last equality uses the fact that the matrix elements on both sides can be nonzero only when \(\eta_{A_i} = \eta_{B_i}\).\,\footnote{Indeed, if
\begin{equation}
 \braafootnote{I}\vecc A_i\,\cev{\! B_i}\,\kettfootnote{I} =
(-1)^{(\eta_{B_i}+1)\eta_{B_i}/2}\, \mathrm{Tr}\,(A_iB^\dag_i)\ne 0,
\end{equation}
then \(N_{A_i}+N_{B_i}\) is even and \(m_{A_i} + n_{B_i} = n_{A_i} + m_{B_i}\).}
The factor multiplying the matrix element on the right depends on the fermion parities of \(A_i\) and \(B_i\). Hence, with Schmutz's definition of the right superoperators, Eq.~\eqref{ICI} does not hold in general for matrix elements evaluated with the identity vector.\,\footnote{If the right superoperators are defined according to Eq.~\eqref{a_tilde_ket}, then
\begin{equation*}
 \braafootnote{I}\vecc A_i\,\cev{\! B_i}\,\kettfootnote{I} =  \sigma^*_{A_i}\sigma^*_{B_i}(-1)^{N_{A_i}N_{B_i}}\braafootnote{I}\,\cev{\! A_i}\vecc B_i\,\kettfootnote{I}^*.
\end{equation*}
For fermion-like \(A_iB_i\), both matrix elements vanish. Otherwise, \(\sigma^*_{A_i}\sigma^*_{B_i}(-1)^{N_{A_i}N_{B_i}}=1\).}

\subsection{Connection between the superoperator formalism and thermo field dynamics}

We now use the explicit form of the equilibrium density matrix at temperature \( T \):
\begin{equation}
\label{rho_eq}
  \rho(T) = Z(T)^{-1} \mathrm{e}^{-H/T},
\end{equation}
where \( Z(T) = \mathrm{Tr}\,\{\mathrm{e}^{-H/T}\} \) is the partition function. The real powers of the density matrix are given by
\begin{equation}
\label{rho_power}
  \rho(T)^\alpha = Z(T)^{-\alpha}\,\mathrm{e}^{-\alpha H/T}~~~(\alpha\in \mathbb{R}).
\end{equation}
The operator \( \rho(T)^\alpha \) is also boson-like and Hermitian, commutes with the Hamiltonian, and satisfies \( \rho(T)^\alpha\rho(T)^{1-\alpha}=\rho(T) \).

By cyclicity of the trace, Eqs.~(\ref{A_stat_aver3}) and~(\ref{A_stat_aver4}) give the thermal average of an observable \( A \) as a matrix element:
\begin{align}
\label{thrm_vacum_A}
\braakett{A} &= \braakett{\sqrt{\rho(T)}|\,\vecc{A}\,|\sqrt{\rho(T)}} \notag\\
&= \braakett{\sqrt{\rho(T)}|\,\cev{\!A^\dag}\,|\sqrt{\rho(T)}}.
\end{align}
The Liouville-space vector \( \kett{\sqrt{\rho(T)}}=\vecc\rho(T)^{1/2}\kett{I} \) thus represents the equilibrium state at temperature \( T \). In calculations of statistical averages, it plays the role of the zero-temperature ground state. Expressing the equilibrium average \(\braakett{A}\) of an observable \(A\) as an expectation value in this temperature-dependent state underlies thermo field dynamics (TFD)~\cite{Takahashi_CollPhen2,Umezawa1985_rus}.

The equilibrium state vector \( \kett{\sqrt{\rho(T)}} \) has the following properties:

1) In a complete eigenbasis \( \ket{n} \) of the Hamiltonian \( H \), with eigenvalues \( E_n \), the vector \( \kett{\sqrt{\rho(T)}} \) has the expansion
\begin{equation}
\kett{\sqrt{\rho(T)}} = \frac{1}{\sqrt{Z(T)}}\sum_n\,\mathrm{e}^{-{E}_n/2T}\kett{nn}.
\end{equation}

2) The vector \( \kett{\sqrt{\rho(T)}} \) is tilde-invariant. Thus, for any superoperator \( \mathcal{C} = \mathcal{C}(\vecd{a}{}, \vecc a, \cev a^\dag, \cev a) \), Eq.~\eqref{ICI} gives
\begin{align}
\label{rhoCrho}
\braakett{\sqrt{\rho(T)}|\,\mathcal{C}\,|\sqrt{\rho(T)}} &=  \braakett{\sqrt{\rho(T)}|\,\wt{\mathcal{C}}\,|\sqrt{\rho(T)}}^* \notag \\ &= \braakett{\sqrt{\rho(T)}|\,\wt{\mathcal{C}^\dag}\,|\sqrt{\rho(T)}}.
\end{align}
If \( \mathcal{C} \) is a fermion-like superoperator, the matrix elements in Eq.~\eqref{rhoCrho} vanish.

3) Since \( \kett{H\sqrt{\rho(T)}}=\kett{\sqrt{\rho(T)}H} \), Eq.~\eqref{AB_property} implies
\begin{equation}
\mathcal{L}\kett{\sqrt{\rho(T)}} = 0,~~~~\braa{\sqrt{\rho(T)}}\mathcal{L} = 0.
\end{equation}

4) The left superoperator \( \vecc H \) is boson-like and therefore commutes with every right superoperator. Using Eq.~\eqref{AB_property}, we obtain the following identities for an operator \( A \) of definite fermion parity\,\footnote{To prove the first equality, we write
\begin{multline*}
\vecc A\,\kettfootnote{\sqrt{\rho(T)}} = \vecc A\,\,\,\cev{\!\rho}^{1/2}\kettfootnote{I} = \sigma_A\,\,\cev{\!\rho}^{1/2} \cev{\!A^\dag}\,\,\kettfootnote{I} \\ = \sigma_A\,\,\cev{\!\rho}^{1/2} \cev{\!A^\dag}\,\vecc{\rho\,}^{-1/2}\vecc{\rho\,}^{1/2}\kettfootnote{I}
= \sigma_A\,{\rm e}^{\mathcal{L}/2T}\cev{\!A^\dag}\kettfootnote{\sqrt{\rho(T)}}.
\end{multline*}
Here \( \vecc{A} \) commutes with \( \cev{\!\rho}^{1/2} \), and \( \rho^{1/2} \) has inverse \( \rho^{-1/2} \) in equilibrium (see Eq.~\eqref{rho_power}).}:
\begin{align}
\vecc A\,\kett{\sqrt{\rho(T)}} &= \sigma_A \mathrm{e}^{\mathcal{L}/2T}\cev{\! A^\dag}\kett{\sqrt{\rho(T)}},\notag\\[-2mm]
\label{ThSC_super}\\[-2mm]
 \braa{\sqrt{\rho(T)}}\vecc A &= \sigma^*_A \braa{\sqrt{\rho(T)}}\cev{\! A^\dag} \mathrm{e}^{\mathcal{L}/2T}.\notag
\end{align}
In the Heisenberg picture, defined by Eqs.~\eqref{Heis_leftA} and~\eqref{Heis_rightA}, these identities become
\begin{align}
\vecc A(t)\kett{\sqrt{\rho(T)}} &= \sigma_A\,\,\cev{\! A^\dag}(t\!-\!i/2T)\kett{\sqrt{\rho(T)}},\notag\\[-2mm]
\label{ThSC_Heis}\\[-2mm]
\braa{\sqrt{\rho(T)}}\vecc A(t)&=\sigma^*_A \braa{\sqrt{\rho(T)}}\cev{\! A^\dag}(t\!+\!i/2T).\notag
\end{align}

5) The preceding properties imply that the equilibrium correlation function \( \braakett{A(t)B(t')} \) of two Heisenberg operators satisfies the relation\,\footnote{Consider the following chain of equalities:
\begin{multline*}
\braakettfootnote{\sqrt{\rho(T)}|\vecc A(t)\vecc B(t')|\sqrt{\rho(T)}}  \\ = \sigma_{AB} \braakettfootnote{\sqrt{\rho(T)}|\,\cev{\!B^\dag}(t')\,\cev{\! A^\dag}(t)|\sqrt{\rho(T)}}\\
=\sigma_{AB}\,\sigma^*_A\,\sigma_B \braakettfootnote{\sqrt{\rho(T)}|\vecc B(t'-i/2T)\vecc A(t+i/2T)|\sqrt{\rho(T)}}\\
=\sigma_{AB}\,\sigma^*_A\,\sigma_B  \braakettfootnote{\sqrt{\rho(T)}|\vecc B(t') \vecc A(t+i/T)|\sqrt{\rho(T)}}.
\end{multline*}
If \( AB \) is a fermion-like operator, the matrix elements vanish. Otherwise, \( \sigma_{AB}\,\sigma^*_A\,\sigma_B =1 \), which proves relation~\eqref{KMSh_TFD}.}
\begin{multline}
\label{KMSh_TFD}
\braakett{A(t)B(t')}= \braakett{\sqrt{\rho(T)}|\vecc A(t)\vecc B(t')|\sqrt{\rho(T)}} \\
=\braakett{\sqrt{\rho(T)}|\vecc B(t')\vecc A(t+i/T)|\sqrt{\rho(T)}}\\=\braakett{B(t')A(t+i/T)},
\end{multline}
which is known as the Kubo–Martin–Schwinger (KMS) condition~\cite{Kubo_JPSJ12,Martin_PRev115}. The KMS condition uniquely characterizes the equilibrium state described by the density matrix~\eqref{rho_eq} (see, e.g., Ref.\,\cite[Eq.\,(2.2.e)]{Emch1976_rus}). In equilibrium, the correlation function in Eq.~\eqref{KMSh_TFD} depends only on the time difference \( t-t' \), i.e., \( \braakett{A(t)B(t')} =\braakett{A(t-t')B(0)} \). We therefore set \( t'=0 \) in what follows.

The correspondence between the superoperator method and TFD was first noted by Schmutz~\cite{Schmutz_ZPhysB30}. In the original formulation of TFD~\cite{Takahashi_CollPhen2,Umezawa1985_rus}, the thermal expectation value of an operator \( A \) can be represented as a matrix element \( \braket{0(T)|A|0(T)} \). The vector \( \ket{0(T)} \) belongs to the extended Hilbert space \( \mathfrak{H}\otimes \wt{\mathfrak{H}} \), the tensor product of the Hilbert space \( \mathfrak{H} \) of the physical system and the space \( \wt{\mathfrak{H}} \) of an identical fictitious copy. A tilde marks quantities associated with the copy. The two systems have identical spectra: if the physical Hamiltonian \( H \) satisfies \( H\ket{n} = E_n\ket{n} \), then its fictitious counterpart \( \wt H \) satisfies \( \wt H\ket{\wt n} = E_n\ket{\wt n} \). A basis vector in \( \mathfrak{H}\otimes \wt{\mathfrak{H}} \) is the tensor product \( \ket{m}\otimes\ket{\wt n}\equiv \ket{m\wt n} \). Expanding \( \ket{0(T)} \) as
\begin{equation}
  \ket{0(T)} = \frac{1}{\sqrt{Z(T)}}\sum_n\mathrm{e}^{-{E}_n/2T}\ket{n\wt n},
\end{equation}
we obtain
\begin{equation}
\label{stat_av&matr_el}
\braket{0(T)|A|0(T)}\!=\! \frac{1}{Z(T)}\sum_n \mathrm{e}^{-E_n/T}\braket{n|A|n}\! = \!\braakett{A},
\end{equation}
where we have used \( \braket{\wt m|\wt n}=\delta_{mn} \) and the fact that the physical operator \( A \) acts only on \( \mathfrak{H} \). The matching indices in \( \ket{n}\otimes\ket{\wt n} \) ensure that only diagonal matrix elements of \( A \) contribute to \( \braket{0(T)|A|0(T)} \).

In their original work, Takahashi and Umezawa~\cite{Takahashi_CollPhen2} called the vector \( \ket{0(T)} \) the thermal vacuum and the operator \( \mathcal{H} = H-\wt H \) the thermal Hamiltonian. By construction, the thermal vacuum is a zero-energy eigenstate of the thermal Hamiltonian:
\begin{equation}
 \mathcal{H}\ket{0(T)}=0.
\end{equation}
In TFD, tilde conjugation establishes the correspondence between operators in the physical and fictitious Hilbert spaces:
\begin{align}
(AB)\,\wt{} &= \wt A\wt B,\notag \\ (a A + b B)\,\wt{} &= a^*\wt A + b^*\wt B, \\ (\wt A\,)\,\wt{} &= \rho_A A,\notag
\end{align}
where \( a, b \) are \(c\)-numbers, and \(\rho_A=+1\) for boson-like operators and \(\rho_A=-1\) for fermion-like operators. TFD also includes the thermal state condition, which specifies the structure of the thermal vacuum at temperature \( T \) (cf.~Eq.~\eqref{ThSC_super}):
\begin{equation}
\label{ThSC_TFD}
  A\ket{0(T)} = (-1)^{(F+1)F/2}\mathrm{e}^{\thH/2T}\wt{A^\dag}\ket{0(T)},
\end{equation}
where \( F \) is the fermion number operator~\cite[Eq.~(4.2.31)]{Umezawa1985_rus}. The KMS relation for correlation functions follows from this thermal state condition.

In Refs.~\cite{Takahashi_CollPhen2,Umezawa1985_rus}, the introduction of the fictitious tilde system was motivated by considering the physical system coupled to a heat bath. In this picture, the system contains a population of thermally excited quanta, and energy can be absorbed in two ways: by exciting additional quanta or by annihilating holes generated by the heat bath. The latter process is interpreted as the annihilation of a tilde quantum with negative energy. Thus, particles and holes of the tilde system are interpreted as holes and particles of the physical system, respectively.

Schmutz~\cite{Schmutz_ZPhysB30} demonstrated that the doubling of degrees of freedom arises naturally when passing from a description of system dynamics in Hilbert space \( \mathfrak{H} \) to the Liouville space formalism. The correspondence between Schmutz’s superoperator notation and that of TFD is as follows: \( \vecc A \leftrightarrow A \), \( \cev{\! A} \leftrightarrow \wt A \), and \( \kett{mn}\leftrightarrow \ket{m\wt n} \). Recall, however, that Schmutz chose \( c=+1 \) when defining the right fermionic superoperators (see Eq.~\eqref{alpha&beta_def}). With this convention, the vector \( \kett{\sqrt{\rho(T)}} \) satisfies the thermal state condition in the form~\eqref{ThSC_TFD}.

Ojima~\cite{Ojima_AnPhys137} proposed an alternative interpretation of TFD and established its equivalence with the axiomatic \( C^* \)-algebraic approach in quantum field theory. In particular, he showed that tilde conjugation corresponds to modular conjugation \( J \), with \( JAJ=\wt A \). To establish this correspondence, he redefined the fermionic creation and annihilation operators of the fictitious system according to \( \wt a_j\to i\,\wt a_j \) and \( \wt a^\dag_j\to -i\,\wt a^\dag_j \). These substitutions also appear in Eq.~\eqref{Schmuts_our_def}, which expresses Schmutz’s right fermionic superoperators in our notation. As shown in Ref.~\cite{Ojima_AnPhys137}, this choice ensures that the double tilde-conjugation rule \( (\wt A\,)\,\wt{} = A \) holds for both boson-like and fermion-like operators, while the thermal state condition takes the simpler form (cf.~Eq.~\eqref{ThSC_TFD}):
\begin{equation}
\label{ThSC_general}
  A\ket{0(T)} = \sigma_A\mathrm{e}^{\thH/2T}\wt{A^\dag}\ket{0(T)},
\end{equation}
where \( \sigma_A=+1 \) for boson-like operators and \( \sigma_A=-i \) for fermion-like operators. Thus, with Ojima’s definition of fermionic tilde operators, the double tilde-conjugation rule and the thermal state condition take precisely the same forms as those derived here within the superoperator formalism (see Eqs.~\eqref{TCR_super} and~\eqref{ThSC_super}).

Despite the advantages of Ojima’s definition, applications of TFD to hot nuclei remained restricted to the original formulation for a long time (see, e.g., Refs.~\cite{Hatsuda_NPA492,Civitarese_ZPhysA344,Vdovin_PhAN58_ru}). The benefits of using redefined fermionic tilde operators were first demonstrated in our work~\cite{Dzhioev_IJMPhE18}, which showed that they yield the correct asymptotic limit for phonon amplitudes as the residual interaction strength tends to zero. In our subsequent work~\cite{Dzhioev_JCP134(2),Dzhioev_JCP134,Dzhioev_JPhCondMatt24,Dzhioev_JPhA47,Dzhioev_JPhA48}, we rigorously justified this redefinition of fermionic tilde operators (i.e., right superoperators) within the superoperator method and showed it to be highly effective for studying nonequilibrium open quantum systems.

For convenience and because the original TFD paper~\cite{Takahashi_CollPhen2} predates Schmutz’s work~\cite{Schmutz_ZPhysB30}, we adopt TFD notation and terminology from here on. The correspondence between the two notations is
\begin{align}
\label{SOp&TFD}
\begin{array}{ccc}
\vecc A &\leftrightarrow & A, \\
\cev{\! A} & \leftrightarrow & \wt A,  \\
\kett{mn}  & \leftrightarrow & \ket{m\wt n}, \\
\kett{\sqrt{\rho(T)}} & \leftrightarrow & \ket{0(T)}, \\
\mathcal{L} & \leftrightarrow &  \mathcal{H}.
\end{array}
\end{align}
Thus, we will use “physical operator” and “tilde operator” for left and right superoperators, respectively; “thermal vacuum” for the equilibrium state vector; and “thermal Hamiltonian” for the Liouvillian superoperator. All properties of the equilibrium state vector \( \kett{\sqrt{\rho(T)}} \) listed at the beginning of this subsection therefore apply to the thermal vacuum \( \ket{0(T)} \). The tilde-conjugation rules~\eqref{TCR_super} also remain valid.

We regard TFD as a particular realization of the superoperator method. The original formulation introduced an auxiliary Hilbert space for the fictitious system to obtain Eq.~\eqref{stat_av&matr_el}, without using superoperators. Schmutz established the connection between TFD and the superoperator formalism, showing that the original TFD formulation corresponds to the choice \( c=+1 \) in the definition of right fermionic superoperators~\eqref{alpha&beta_def}. We justified the choice of phase factor \( c=i \) in our earlier work~\cite{Dzhioev_JCP134(2),Dzhioev_JCP134,Dzhioev_JPhCondMatt24,Dzhioev_JPhA47,Dzhioev_JPhA48}. This change of phase yields identities (e.g., Eqs.~\eqref{AB_property} and~\eqref{ICI}) that do not generally hold in the original TFD convention. These identities simplify the thermal state condition (cf.~Eqs.~\eqref{ThSC_TFD} and~\eqref{ThSC_general}) and allow us to use the equation-of-motion method to study the spectral properties of hot systems.

\section{Calculation of spectral densities and strength functions}\label{sec:Spectr_and_Stregth_functions}

We use the formalism developed above to calculate the spectral properties of hot nuclei, taking the weights \( p_i(T) \) in Eq.~\eqref{strength_function_stat} from the grand canonical ensemble.
For highly excited compound nuclei, a saddle-point evaluation of the integrals defining statistical averages justifies replacing the microcanonical ensemble with the grand canonical ensemble~\cite[App.~2B]{Bohr1971_ru} (see also Refs.~\cite{Egido_JPhG19,Ignatyuk1983_ru,Levit1988}).
For nuclei in stellar environments, the presence of both a thermal reservoir (a photon gas) and a particle reservoir (a surrounding nucleon gas) provides an additional justification for using the grand canonical ensemble.

Let \( H \) be the nuclear Hamiltonian, with eigenvalues \( \mathcal{E}_i = \mathcal{E}_i(Z,N) \) in the sector with proton number \( Z \) and neutron number \( N \). The total energy of the nucleus, including the rest masses of the free nucleons, is \( E_i = \mathcal{E}_i + M_p Z + M_n N \). We define the transition energy from an initial state \( i \) to a final state \( f \) as \( \Delta E_{if} = E_f - E_i \).
For charge-neutral transitions, in which the proton and neutron numbers remain unchanged, this energy is simply
\begin{equation}
\Delta E_{if} = \mathcal{E}_f - \mathcal{E}_i.
\end{equation}
For charge-exchange transitions (\( n \to p \) or \( p \to n \)), the proton and neutron numbers each change by one unit, so
\begin{equation}
\Delta E_{if} = \mathcal{E}_f - \mathcal{E}_i \pm \Delta M_{np},
\end{equation}
where \( \Delta M_{np} = M_n - M_p = 1.29~\mathrm{MeV} \) is the neutron–proton mass difference. The upper sign corresponds to a \( p \to n \) transition, and the lower sign to an \( n \to p \) transition.
The energy of a transition from a thermally excited nuclear state may be either positive or negative. We refer to transitions with positive energy as \( \uparrow \)-transitions (upward transitions) and those with negative energy as \( \downarrow \)-transitions (downward transitions).

Consider an ensemble of nuclei in equilibrium with an energy and particle reservoir at temperature \( T \). The joint probability of finding a nucleus \((A,Z)\) in state \( i \) is given by the grand canonical distribution
\begin{equation}
p(\mathcal{E}_i, Z,N) = Z^{-1}(T)\exp\left\{-\frac{\mathcal{E}_i - \mu_n N - \mu_p Z}{T}\right\},
\end{equation}
where \( Z(T) \) is the grand partition function and \( \mu_n \) and \( \mu_p \) are the neutron and proton chemical potentials, respectively. The chemical potentials exclude nucleon rest masses, consistent with the energies used in this distribution.

For arbitrary operators \( A \) and \( B \), we define the spectral density of the corresponding correlation function as
\begin{align}
\label{Spectral_F_def}
S_{AB}(E,T) = \sum_{Z,N}\sum_{i,f} p(\mathcal E_i,Z,N)\matrixe{f}{B}{i}\times \notag\\\times\matrixe{f}{A}{i}^*\delta(E - \Delta E_{if}).
\end{align}
For charge-neutral operators, the matrix elements are evaluated between states with the same proton and neutron numbers. For charge-exchange operators,\,\footnote{\label{Isospin_def} We adopt the convention that the proton has isospin projection \( -1/2 \) and the neutron \( +1/2 \). Thus, \( n \to p \) charge-exchange operators contain the isospin-lowering operator \( t_- \) (\( t_- \ket{n} = \ket{p} \)), while \( p \to n \) operators contain the isospin-raising operator \( t_+ \) (\( t_+ \ket{p} = \ket{n} \)). If \( A \) is an \( n \to p \) operator, then \( A^\dag \) is a \( p \to n \) operator, and vice versa.} the proton and neutron numbers each differ by one unit between the initial and final states.

When \( A = B \), Eq.~\eqref{Spectral_F_def} reduces to the definition of the strength function:
\begin{equation}
\label{Strength_F_def}
S_{A}(E,T)\! =\! \sum_{Z,N}\sum_{i,f} p(\mathcal{E}_i, Z,N)\, B_{if}(A)\,\delta(E\! -\! \Delta E_{if}),
\end{equation}
where \( B_{if}(A) = \big|\matrixe{f}{A}{i}\big|^2 \) is the transition probability (strength) for \( i \to f \).

At finite temperature (\( T \ne 0 \)), \( \downarrow \)-transitions from thermally excited states can produce singularities at negative energies (\( E < 0 \)) in both the spectral density and the strength function. Transitions between closely spaced excited nuclear states can also produce low-energy singularities.

Using the Fourier representation of the delta function, \( \delta(\varepsilon) = (1/2\pi) \int \mathrm{e}^{i\varepsilon t}\,dt \), we can express the spectral density defined by Eq.~\eqref{Spectral_F_def} in terms of a correlation function. For charge-neutral operators, we obtain
\begin{align}
\label{Strength_F_neut_av}
S_{AB}(E,T)=\int\frac{dt}{2\pi}\,\mathrm{e}^{iEt}\,\langle\!\langle A^\dag(t)B(0)\rangle\!\rangle.
\end{align}
For charge-exchange operators, the corresponding relation in the grand canonical ensemble is
\begin{align}
\label{Strength_F_char_av}
S_{AB}(E,T) &=\int\frac{dt}{2\pi}\,\mathrm{e}^{i(E\mp\Delta_{np})t}\,\langle\!\langle A^\dag(t)B(0)\rangle\!\rangle,
\end{align}
where the upper sign corresponds to \( p \to n \) transitions and the lower sign to \( n \to p \) transitions. The energy shift \( \Delta_{np} = \Delta\mu_{np} + \Delta M_{np} \), with \( \Delta\mu_{np} = \mu_n - \mu_p \), accounts for the chemical-potential and rest-mass contributions associated with the changes in proton and neutron numbers. Here we define the Heisenberg operators by evolving them with the grand canonical Hamiltonian:
\begin{equation}
A(t) = \mathrm{e}^{i(H-\mu_n N - \mu_p Z)t}A\,\mathrm{e}^{-i(H-\mu_n N - \mu_p Z)t},
\end{equation}
where \( N \) and \( Z \) are the neutron and proton number operators, respectively.

The KMS condition~\eqref{KMSh_TFD} for correlation functions implies that the spectral densities satisfy
\begin{equation}
\label{SpF_ch.n_DB}
 S_{B^\dag A^\dag}(-E,T) = \mathrm{e}^{-E/T}S_{AB}(E,T)
\end{equation}
for charge-neutral operators and
\begin{equation}
\label{SpF_ch.ex_DB}
S_{B^\dag A^\dag}(-E,T)  = \mathrm{e}^{-(E\mp\Delta_{np})/T} S_{AB}(E,T)
\end{equation}
for charge-exchange operators. As before, the upper sign corresponds to \( p \to n \) transitions in \( S_{AB}(E,T) \), and the lower sign to \( n \to p \) transitions. The spectral density \( S_{B^\dag A^\dag}(E,T) \) describes the corresponding reverse transitions, \( n \to p \) and \( p \to n \), respectively (see footnote~\ref{Isospin_def}).

Equations~\eqref{SpF_ch.n_DB} and~\eqref{SpF_ch.ex_DB} express the principle of detailed balance for spectral densities. Equation~\eqref{SpF_ch.ex_DB}, which connects the spectral densities of \( n \to p \) and \( p \to n \) charge-exchange operators, holds in this form only in the grand canonical ensemble. Equation~\eqref{SpF_ch.n_DB} is also valid in the canonical ensemble.

Equation~\eqref{thrm_vacum_A} allows us to write the spectral densities in Eqs.~(\ref{Strength_F_neut_av}) and~(\ref{Strength_F_char_av}) as Fourier transforms of expectation values in the thermal vacuum:
\begin{equation}
\label{Strength_F_neut_th_vac}
S_{AB}(E,T) = \int\frac{dt}{2\pi}\,\mathrm{e}^{iEt}\,\matrixe{0(T)}{A^\dag(t)B(0)}{0(T)}
\end{equation}
for charge-neutral operators and
\begin{equation}
\label{Strength_F_char_th_vac}
S_{AB}(E,T) = \int\frac{dt}{2\pi}\,\mathrm{e}^{i(E\mp\Delta_{np})t}\,\matrixe{0(T)}{A^\dag(t)B(0)}{0(T)}
\end{equation}
for charge-exchange operators. Recall that, in the original superoperator notation, \( A \) and \( B \) correspond to left superoperators, and the thermal vacuum is a vector in Liouville space (see Eq.~\eqref{SOp&TFD}).

To obtain the energy representations of the spectral densities~\eqref{Strength_F_neut_th_vac} and~\eqref{Strength_F_char_th_vac}, we use the fact that the thermal Hamiltonian \( \mathcal{H} \) generates time translations in the extended Hilbert space (Liouville space), as in Eq.~\eqref{Heis_C}.\,\footnote{In the grand canonical formulation used here, the thermal Hamiltonian includes chemical-potential terms:
\begin{equation}
\mathcal{H} = (H-\mu_p Z-\mu_n N) - (\wt H-\mu_p\wt Z-\mu_n\wt N).
\end{equation}}
Since \( \mathcal{H} = \mathcal{H}^\dag \), all its eigenvalues are real. Moreover, every eigenstate of the thermal Hamiltonian with positive energy,
\begin{equation}
\label{nTilde_state}
  \mathcal{H}\ket{\mathcal{O}_k} = \mathcal{E}_k\ket{\mathcal{O}_k},
\end{equation}
has a tilde-conjugate partner with negative energy,
\begin{equation}
\label{Tilde_state}
  \mathcal{H}\ket{\wt{\mathcal{O}}_k} = -\mathcal{E}_k\ket{\wt{\mathcal{O}}_k}.
\end{equation}
Indeed, using \( \wt{\mathcal{H}} = -\mathcal{H} \) (see Eq.~\eqref{tcL_eq_minL}) together with Eqs.~\eqref{O1_C_O2} and~\eqref{O1_O2}, we obtain, for any basis vector \( \ket{m\wt n} \),
\begin{align}
  \braket{m\wt n|\mathcal{H}|\wt{\mathcal{O}}_k}&= \braket{\wt{m\wt n}|\wt{\mathcal{H}}|{\mathcal{O}}_k}^*=-\braket{\wt{m\wt n}|\mathcal{H}|{\mathcal{O}}_k}^*\notag\\
&=-\mathcal{E}_k\braket{\wt{m\wt n}|{\mathcal{O}}_k}^*=-\mathcal{E}_k\braket{m\wt n|\wt{\mathcal{O}}_k},
\end{align}
which proves Eq.~\eqref{Tilde_state}. In what follows, we refer to eigenstates of the thermal Hamiltonian with positive and negative energies as nontilde and tilde states, respectively.

The completeness of the eigenstates of the thermal Hamiltonian allows us to express the spectral density for charge-neutral operators as
\begin{multline}
\label{S_AB_ChN_TFD}
S_{AB}(E,T) = \sum_{k}\Bigl\{\matrixe{\mathcal{O}_k}{B}{0(T)}\matrixe{\mathcal{O}_k}{A}{0(T)}^* \\
\times\delta(E\!-\!\mathcal{E}_k)
\!+\!\matrixe{\mathcal{\wt O}_k}{\!B\!}{0(T)}\matrixe{\mathcal{\wt O}_k}{\!A\!}{0(T)}^*\delta(E\!+\!\mathcal{E}_k)\Bigl\}.
\end{multline}
The analogous expansion for charge-exchange operators is
\begin{multline}
\label{S_AB_ChEx_TFD}
S_{AB}(E,T) =  \sum_{k}\Bigl\{\matrixe{\mathcal{O}_k}{B}{0(T)}\matrixe{\mathcal{O}_k}{A}{0(T)}^*\\\times\delta(E-\mathcal{E}_k\mp\Delta_{np})
+\matrixe{\mathcal{\wt O}_k}{B}{0(T)}\matrixe{\mathcal{\wt O}_k}{A}{0(T)}^*\\\times\delta(E+\mathcal{E}_k\mp\Delta_{np})\Bigl\},
\end{multline}
where, as before, the upper sign corresponds to \( p \to n \) transitions and the lower sign to \( n \to p \) transitions. The singularities of the charge-exchange spectral densities are shifted relative to the eigenvalues of the thermal Hamiltonian by \( +\Delta_{np} \) for \( p \to n \) transitions and \( -\Delta_{np} \) for \( n \to p \) transitions.

Equations~(\ref{S_AB_ChN_TFD}) and~(\ref{S_AB_ChEx_TFD}) have a form analogous to their zero-temperature counterparts. Each contains a single sum over the eigenstates of the thermal Hamiltonian, with the thermal vacuum playing the role of the ground state. The eigenvalues, with the shifts specified above for charge exchange, determine the positions of the spectral singularities. The weights depend on the transition amplitudes from the thermal vacuum to the corresponding eigenstates. At finite temperature, transitions to both positive- and negative-energy eigenstates can contribute to the spectral densities, whereas at \( T=0 \) the contributions from negative-energy eigenstates vanish. The transition amplitudes depend on temperature. Approximate calculations can introduce an additional temperature dependence into the eigenvalues.

Taking matrix elements of Eq.~\eqref{ThSC_general} between the thermal vacuum and eigenstates of the thermal Hamiltonian and using \( \matrixe{\mathcal{O}_k}{\wt{A^\dag}}{0(T)} = \matrixe{\wt{\mathcal{O}}_k}{A^\dag}{0(T)}^* \) (see Eq.~\eqref{O1_C_O2}), we obtain the thermal state condition in matrix-element form:
\begin{equation}
\label{ThSC_MatEl}
\matrixe{\wt{\mathcal{O}}_k}{A}{0(T)} = \sigma_A\,\mathrm{e}^{-\mathcal{E}_k/2T}\,\matrixe{\mathcal{O}_k}{A^\dag}{0(T)}^*,
\end{equation}
from which the detailed balance relations for the spectral densities in the energy representations~(\ref{S_AB_ChN_TFD}) and~(\ref{S_AB_ChEx_TFD}) follow directly. As expected, at \( T=0 \), transition amplitudes to tilde states vanish. Consequently, the charge-neutral spectral densities of cold nuclei vanish for \( E < 0 \). Similarly, at \( T=0 \), the spectral density of \( p \to n \) operators vanishes for \( E < \Delta_{np} \), and that of \( n \to p \) operators vanishes for \( E < -\Delta_{np} \). Thus, \( +\Delta_{np} \) and \( -\Delta_{np} \) are effective lower bounds (effective thresholds) on the transition energies for ground-state \( p \to n \) and \( n \to p \) charge-exchange reactions, respectively.

Using Eqs.~(\ref{S_AB_ChN_TFD}) and~(\ref{S_AB_ChEx_TFD}), we write the strength functions defined by Eq.~\eqref{Strength_F_def} in the energy representation as
\begin{equation}
\label{S_A_ChN}
S_{A}(E,T)\!=\! \sum_{k} \left\{ B_k(A)\,\delta(E\!-\!\mathcal{E}_k)\! +\! \wt B_k(A)\,\delta(E\!+\!\mathcal{E}_k) \right\}
\end{equation}
for charge-neutral operators and
\begin{align}
\label{S_A_ChEx}
  S_{A}(E,T) =& \sum_{k}\Big\{ B_k(A) \delta(E-\mathcal{E}_k\mp\Delta_{np}) \notag \\ &+\wt B_k(A)\delta(E+\mathcal{E}_k\mp\Delta_{np})\Big\}
\end{align}
for charge-exchange operators. Here,
\begin{align}
 B_k(A) &=\big|\matrixe{\mathcal O_k}{A}{0(T)}\big|^2,\notag\\[-2mm]
\\[-2mm]
 \wt B_k(A) &=\big|\matrixe{\wt{\mathcal O}_k}{A}{0(T)}\big|^2\notag
\end{align}
are the strengths (probabilities) of transitions from the thermal vacuum to nontilde and tilde eigenstates of the thermal Hamiltonian, respectively. We refer to the positions of the singularities, \( E_k \) and \( \wt E_k \), as transition energies.

For charge-neutral processes, the transition energies coincide with the corresponding eigenvalues of the thermal Hamiltonian:
\begin{equation}
\label{Trans_neutr}
E_k = \mathcal{E}_k,~~~\wt E_k = - \mathcal{E}_k.
\end{equation}
Thus, nuclear excitation corresponds to an \( \uparrow \)-transition to a nontilde state, and deexcitation to a \( \downarrow \)-transition to a tilde state. According to Eq.~\eqref{ThSC_MatEl}, the excitation and deexcitation probabilities satisfy the detailed balance relation
\begin{equation}
\label{DetBalance_for_B_neutr}
\wt B_k(A) = \mathrm{e}^{-E_k/T} B_k(A^\dag).
\end{equation}

For charge-exchange processes, the transition energies differ from the corresponding eigenvalues of the thermal Hamiltonian by the effective threshold \( \pm\Delta_{np} \):
\begin{equation}
\label{Trans_char}
E^{(\pm)}_k = \mathcal{E}_k\pm\Delta_{np},~~~\wt E^{(\pm)}_k = -\mathcal{E}_k\pm\Delta_{np},
\end{equation}
where the \( + \) and \( - \) signs correspond to \( p \to n \) and \( n \to p \) transitions, respectively. Thus, some nontilde states may correspond to negative transition energies, and some tilde states to positive transition energies. Furthermore, each \( p \to n \) transition has a corresponding reverse \( n \to p \) transition to the tilde-conjugate state. These transitions have opposite energies (\( \wt E^{(\pm)}_k = -E^{(\mp)}_k \)), and their strengths are related by
\begin{equation}
\label{DetBalance_for_B_char}
\wt B_k(A) = \mathrm{e}^{-(E^{(\pm)}_k\mp\Delta_{np})/T} B_k(A^\dag).
\end{equation}
The detailed balance relation~\eqref{DetBalance_for_B_char} links strengths in opposite charge-exchange directions and holds in this form only in the grand canonical ensemble. In the canonical ensemble, the corresponding relation is more complicated and involves the ratio of the partition functions of the parent and daughter nuclei~\cite[Eq.~(8)]{Misch_APJ844}.\,\footnote{The detailed balance relation derived in Ref.~\cite{Misch_APJ844} reduces to Eq.~\eqref{DetBalance_for_B_char} if the ratio of partition functions is set to unity and the nuclear mass difference is identified with the effective threshold.}

Within the superoperator formalism, calculating spectral densities and strength functions for a hot nucleus reduces to diagonalizing the thermal Hamiltonian. As at \( T=0 \), this problem can be solved only approximately for most interacting systems. A key advantage of the formalism is that standard zero-temperature many-body methods, such as the independent quasiparticle approximation and the random-phase approximation (RPA), can be adapted to this task. However, as shown in the next section, the resulting approximate solutions must also satisfy the thermal state condition~\eqref{ThSC_MatEl}.

Finally, we note two standard relations for spectral densities that follow directly from the expansions~\eqref{S_AB_ChN_TFD} and~\eqref{S_AB_ChEx_TFD} and the commutation relation \( [A,\wt H]=0 \):
\begin{equation}
  S_{[H,A]B}(E,T)  = E\, S_{AB}(E,T)
\end{equation}
for charge-neutral operators and
\begin{equation}
  S_{[K,A]B}(E,T)  = (E\mp\Delta_{np})\, S_{AB}(E,T)
\end{equation}
for charge-exchange operators, where $K=H-\mu_n N - \mu_p Z$ is the grand canonical Hamiltonian. In the second relation, the upper sign corresponds to \( p \to n \) transitions and the lower sign to \( n \to p \) transitions. These identities relate a spectral density involving \( A \) to one involving its commutator with the nuclear or grand canonical Hamiltonian. They underlie hierarchies of equations for two-time thermal Green’s functions~\cite{Kvasnikov_vol4_rus}.

\section{The equation-of-motion method at finite temperature}\label{sec:eq_motion_method}

We use the equation-of-motion method~\cite{Rowe_RevModPhys40,Rowe2010,Suhonen} to show how the thermal state condition enters the diagonalization of the thermal Hamiltonian.
Let \( \ket{\mathcal{O}_k} \) denote the positive-energy eigenstates of the thermal Hamiltonian in the extended Hilbert space (Liouville space):
\[
\mathcal{H}\ket{\mathcal{O}_k}= \mathcal{E}_k\ket{\mathcal{O}_k}.
\]
We define the corresponding creation and annihilation operators \( \mathcal{O}^\dag_k \) and \( \mathcal{O}_k \), which are superoperators in Liouville space, by the conditions
\[
\ket{\mathcal{O}_k} = \mathcal{O}^\dag_k\ket{0(T)},
\]
and
\[
\mathcal{O}_k\ket{0(T)} = 0 \quad \text{for all } k,
\]
where \( \ket{0(T)} \) is the thermal vacuum and satisfies \( \mathcal{H}\ket{0(T)} = 0 \). Because the positive-energy eigenstates are orthogonal to the thermal vacuum, one may choose \( \mathcal{O}^\dag_k = \ket{\mathcal{O}_k}\bra{0(T)} \) and \( \mathcal{O}_k = \ket{0(T)}\bra{\mathcal{O}_k} \).
Since
\[
[\mathcal{H}, \mathcal{O}^\dag_k]\ket{0(T)} = \mathcal{E}_k \mathcal{O}^\dag_k \ket{0(T)},
\]
we project this relation onto an arbitrary bra \( \bra{0(T)}\delta O \) and use the vacuum conditions to write both matrix elements in commutator form. This gives the equation of motion for \( \mathcal{O}^\dag_k \):
\begin{equation}
\label{EqMotion}
\braket{0(T)|[\delta O,\! [\mathcal{H},\mathcal{O}^\dag_k ]]|0(T)\!}\!=\! \mathcal{E}_k \braket{0(T)|[\delta O, \mathcal{O}^\dag_k]|0(T)}.
\end{equation}

As shown earlier (see pp.~\pageref{tilde_O_eq_tilde_state} and~\pageref{Tilde_state}), the tilde-conjugate states satisfy \( \mathcal{H}\ket{\wt{\mathcal{O}}_k}= -\mathcal{E}_k\ket{\wt{\mathcal{O}}_k} \), where \( \ket{\wt{\mathcal{O}}_k}=\wt{\mathcal{O}}^\dag_k\ket{0(T)} \) and \( \wt{\mathcal{O}}_k\ket{0(T)} = 0 \). The tilde thus labels the negative-energy member of each pair (see Eq.~\eqref{Tilde_state}). Replacing the arbitrary test operator \( \delta O \) in Eq.~\eqref{EqMotion} with its tilde conjugate \( \delta\wt{O} \), taking the complex conjugate of both sides, and applying Eq.~\eqref{O1_C_O2}, we obtain the equation of motion for \( \wt{\mathcal{O}}^\dag_k \):
\begin{equation}
\label{EqMotion_tilde}
\braket{0(T)|[\delta O,\! [\mathcal{H},\wt{\mathcal{O}}^\dag_k ]]|0(T)}\! =\! -\mathcal{E}_k \braket{0(T)|[\delta O,\! \wt{\mathcal{O}}^\dag_k]|0(T)}.
\end{equation}

So far, the derivation follows the standard equation-of-motion treatment of a cold nucleus~\cite{Rowe_RevModPhys40,Rowe2010,Suhonen}. For the thermal Hamiltonian, however, Eq.~\eqref{EqMotion} alone does not fix the form of the excitation operator. Replacing \( \delta O \) in Eq.~\eqref{EqMotion} with \( \delta\wt{O}^\dag \) and applying the last equality in Eq.~\eqref{O1_C_O2}, we obtain
\begin{equation}
\braket{0(T)|[\delta O,\! [\mathcal{H},\wt{\mathcal{O}}_k ]]|0(T)}\! =\!
\mathcal{E}_k \braket{0(T)|[\delta O,\! \wt{\mathcal{O}}_k]|0(T)}.
\end{equation}
Thus, for a given \( \mathcal{E}_k \), any linear combination \( \mathcal{Q}^\dag_k = x \mathcal{O}^\dag_k + y\wt{\mathcal{O}}_k \) also satisfies the equation of motion. For \( y\ne0 \), the corresponding annihilation operator \( \mathcal{Q}_k \) does not annihilate the thermal vacuum \( \ket{0(T)} \). We therefore select solutions whose associated vacuum satisfies the thermal state condition at the prescribed temperature.

Applying Eq.~\eqref{ThSC_MatEl} to the adjoint of \( A \), taking the complex conjugate, and using the vacuum conditions gives
\begin{equation}
\label{ThSC_MatEl2}
\mathrm{e}^{-\mathcal{E}_k/2T}\braket{0(T)|[\mathcal{O}_k, A]_\pm|0(T)} = \sigma_A\braket{0(T)|[A,\wt{\mathcal{O}}^\dag_k]_\pm|0(T)}
\end{equation}
for any physical operator \( A \) of definite fermion parity. The anticommutator \( [\ldots]_+ \) is used when both \( \mathcal{O}_k \) and \( A \) are fermion-like; otherwise, the commutator \( [\ldots]_- \) is used.

With a complete operator basis, the equation of motion~\eqref{EqMotion} and the thermal state condition~\eqref{ThSC_MatEl2} can, in principle, be used to determine the exact eigenstates of the thermal Hamiltonian. In practice, we seek approximate solutions by expanding \( \mathcal{O}^\dag_k \) in a restricted set of basis operators \( \delta O \). Solving Eq.~\eqref{EqMotion} still requires the vacuum of the operators \( \mathcal{O}_k \), which can be determined self-consistently by iteration. The double commutator on the left-hand side of Eq.~\eqref{EqMotion} reduces the sensitivity of the solution to the precise form of \( \ket{0(T)} \). We can therefore evaluate the matrix elements in an approximate thermal vacuum \( \ket{\psi_0(T)} \).\,\footnote{This approximation is analogous to the derivation of the quasiparticle random-phase approximation (QRPA) equations, in which the Hartree–Fock–Bogoliubov vacuum is used in place of the true phonon vacuum~\cite{Suhonen}.} The reference vacuum \( \ket{\psi_0(T)} \) must be tilde-invariant.

To ensure the orthogonality of the approximate eigenstates of the thermal Hamiltonian, we replace the double commutator in Eq.~\eqref{EqMotion} with its symmetrized form~\cite{Rowe_RevModPhys40,Rowe2010,Suhonen}.  The equation of motion then becomes
\begin{multline}\label{EqMotion_sym}
\braket{\psi_0(T)|[\delta O,\mathcal{H},\mathcal{O}^\dag_k]_\pm|\psi_0(T)} \\ = \mathcal{E}_k \braket{\psi_0(T)|[\delta O, \mathcal{O}^\dag_k]_\pm|\psi_0(T)},
\end{multline}
where the symmetrized double commutator is defined as
\begin{equation}
  [A,B,C]_\pm=\frac12\Big\{\big[A,[B,C]\big]_\pm + \big[[A,B],C\big]_\pm\Big\}.
\end{equation}
In Eq.~\eqref{EqMotion_sym}, the \(+\) sign is used for fermion-like \( \mathcal{O}^\dag_k \) and the \(-\) sign for boson-like \( \mathcal{O}^\dag_k \), corresponding to anticommutators and commutators, respectively.

When the equation of motion is solved approximately, the thermal state condition~\eqref{ThSC_MatEl2} may hold only for a restricted class of operators \( A \). If it holds for a set of operators \( \{A_n\} \) of the same fermion parity, it also holds for any linear combination of those operators. To ensure that the spectral densities of one-body probes of a hot nucleus satisfy the detailed balance relations~\eqref{SpF_ch.n_DB} and~\eqref{SpF_ch.ex_DB}, we require Eq.~\eqref{ThSC_MatEl2} to hold for the following operators linear or quadratic in the fermion operators: \( a^\dag \), \( a \), \( a^\dag_1 a^\dag_2 \), \( a^\dag_1 a_2 \), and \( a_1 a_2 \). Even when Eq.~\eqref{EqMotion_sym} is evaluated in an approximate reference vacuum, the thermal state condition~\eqref{ThSC_MatEl2} is imposed on the vacuum annihilated by the operators \( \mathcal{O}_k \).

Enforcing the thermal state condition~\eqref{ThSC_MatEl2} at each stage of diagonalization is a defining feature of the present approach. It ensures thermodynamic consistency by requiring the spectral densities and strength functions of one-body operators to obey the detailed balance relations~\eqref{SpF_ch.n_DB} and~\eqref{SpF_ch.ex_DB}.

\section{Model nuclear Hamiltonian}\label{Sect_Mod_Ham}

We use the formalism developed above to calculate spectral densities and strength functions for hot nuclei. The model nuclear Hamiltonian consists of a mean-field term \( H_{\rm mf} \) for protons and neutrons, a pairing interaction \( H_{\rm pair} \), and a residual nucleon–nucleon interaction \( H_{\rm res} \):
\begin{equation}
\label{H_model}
H = H_{\rm mf} + H_{\rm pair} + H_{\rm res}.
\end{equation}

We assume a spherically symmetric mean-field potential throughout. The single-particle levels are then \((2j+1)\)-fold degenerate, and the corresponding states are labeled by \( nljm \), where \( m \) is the projection of the total single-particle angular momentum \( j \). For brevity, we suppress the indices \( nl \) and write \( j \equiv nlj \). The nucleon creation and annihilation operators are denoted by \( a^\dag_{jm} \) and \( a_{jm} \), respectively. The one-body part of the Hamiltonian is
\begin{equation}
 H_{\rm mf} =  \sum_{\tau=p,\,n} {\sum_{jm}}^\tau(E_{jm}-\mu_\tau)a^\dag_{jm}a_{jm},
\end{equation}
where \( {\sum}^\tau \) denotes a sum over proton (\( \tau=p \)) or neutron (\( \tau=n \)) single-particle states. Unless otherwise specified, a sum over \( j \) includes a sum over the species index \( \tau \).

In this section, \( H \) denotes the grand canonical Hamiltonian \( K \) introduced above, with the chemical potential terms included in the mean-field contribution. We choose \( \mu_\tau \) to reproduce the prescribed average proton and neutron numbers. We obtain the single-particle energies \( E_{jm} \) from a phenomenological potential, such as the Woods–Saxon potential, or from Hartree–Fock calculations with an effective nucleon–nucleon interaction. Although these energies depend on temperature, Hartree–Fock calculations with Skyrme interactions indicate that the mean field remains stable for \( T \lesssim 5~\text{MeV} \)~\cite{Brack_PLB52,Bonche_NPA427} (see also Ref.~\cite[p.\,166]{Bortignon_1998}). The stellar temperatures relevant to the reactions considered here fall within this range. We therefore use the zero-temperature single-particle energies and wave functions throughout.

The monopole pairing interaction acts only between like nucleons:
\begin{align}
\label{H_BCS}
 H_{\rm pair} = -\frac14\sum_{\tau=n,\,p}
 G_\tau{\sum_{\substack{j_1m_1\\j_2m_2}}}^{\tau} a^\dag_{j_1m_1}a^\dag_{\overline{\jmath_1 m_1}}a_{\overline{\jmath_2 m_2}}a_{j_2m_2},
  \end{align}
where the overbar indicates time reversal: \( a_{\overline{\jmath m}} = (-1)^{j-m}a_{j-m} \). We choose the pairing strengths \( G_{n,p} \) to reproduce the measured odd–even mass staggering.

We consider two forms of the central particle–hole residual interaction \( H_{\rm res} \):
1) the schematic separable interaction of the quasiparticle–phonon nuclear model (QPM)~\cite{Soloviev1989_ru};
2) a Landau–Migdal interaction~\cite{Migdal1983_ru} with parameters expressed in terms of the Skyrme interaction parameters~\cite{Giai_PLB379}.
The expansion of Refs.~\cite{Giai_PRC57,Sever_PRC66} approximates the Landau–Migdal interaction by a finite sum of \( N \) separable terms.

We outline the expansion and introduce the notation used below. Following Refs.~\cite{Giai_PLB379,Giai_PRC57}, we write the Landau–Migdal interaction in coordinate space as
\begin{align}
\label{LM_appr}
H_{\rm res}({\bf r}_1,{\bf r}_2) &= N^{-1}_0\bigl[F_0(r_1)+ G_0(r_1){\boldsymbol\sigma}_1{\boldsymbol\sigma}_2 \notag\\&+
(F'_0(r_1)+G'_0(r_1){\boldsymbol\sigma}_1{\boldsymbol\sigma}_2){\boldsymbol\tau}_1{\boldsymbol\tau}_2\bigr]\delta({\bf r}_{12}).
\end{align}
Here \( N_0=2k_F m^*/\pi^2\hbar^2 \), with \( k_F \) the Fermi momentum and \( m^* \) the nucleon effective mass. The Landau–Migdal residual interaction is commonly used to describe charge-neutral and charge-exchange nuclear excitations in the theory of finite Fermi systems~\cite{Migdal1983_ru,Urin_PEPAN11_ru,Gaponov_PEPAN12_ru,Pyatov_PEPAN14_ru}. To express the matrix elements of the interaction~\eqref{LM_appr} as a sum of \( N \) separable terms, we approximate the radial integrals using the \( N \)-point Gaussian quadrature formula~\cite[Eq. (25.4.30)]{Abramowitz1972}:
\begin{equation}
\label{Gauss_N}
 \int^R_0 f(r)dr\approx \frac{R}{2}\sum_{k=1}^N w_k f(r_k).
 \end{equation}
The quadrature points \( r_k \) and weights \( w_k \) depend on the order \( N \) of the quadrature. In all numerical calculations, we use \( N=40 \). The radial integral extends to \( r=\infty \), but we truncate it at \( R=3R_{\rm nucl} \). With these choices of \( R \) and \( N \), the numerical integration errors in the matrix elements of the residual interaction are negligible. As shown in Ref.~\cite{Giai_PRC57}, the separable form of the residual interaction~\eqref{LM_appr} reduces the QRPA equations to a secular equation of dimension \( \sim N \). This reduction facilitates microscopic calculations in large configuration spaces.

After the expansion, the residual interaction~\eqref{LM_appr} takes the following second-quantized form, with multipole and spin-multipole components:
\begin{equation}
\label{H_res_ph}
H_{\rm res} = H^m_{\rm ph} + H^s_{\rm ph}.
\end{equation}
Each component is expressed as a sum of \( N \) separable terms:
\begin{equation}
\label{H_res_ph_M}
H^m_{\rm ph} = -\frac12\sum_{k=1}^N \left [\chi^{(m;k)}_0 + {\boldsymbol\tau}_1{\boldsymbol\tau}_2 \chi^{(m;k)}_1\right ]
\sum_{JM}\mathcal{M}^{(k)\dag}_{JM}\mathcal{M}^{(k)}_{JM},~~~~~~~
\end{equation}
\begin{align}
\label{H_res_ph_S}
H^s_{\rm ph} = -\frac12&\sum_{k=1}^N\left [\chi^{(s;k)}_0\! + \!{\boldsymbol\tau}_1{\boldsymbol\tau}_2\chi^{(s;k)}_1\right ]
\sum_{JM}\sum_{L=J,J\pm1}\!\!\!\!\mathcal{S}^{(k)\dag}_{LJM}\mathcal{S}^{(k)}_{LJM}.
\end{align}
We define the multipole and spin-multipole operators as
\begin{align}
\mathcal{M}^{(k)\dag}_{JM} &= -\hat J^{-1}{\sum_{j_1j_2}} f^{(J;k)}_{j_1 j_2}[a^\dag_{j_1}a_{\overline\jmath_2}]_{JM}=
\mathcal{M}^{(k)}_{\overline{JM}},\notag\\[-2mm]
\label{LanMig_M&SM_def}\\[-2mm]
\mathcal{S}^{(k)\dag}_{LJM} &= -\hat J^{-1}{\sum_{j_1j_2}} f^{(LJ;k)}_{j_1 j_2}[a^\dag_{j_1}a_{\overline\jmath_2}]_{JM} =
-\mathcal{S}^{(k)}_{L\overline{JM}},\notag
\end{align}
where the reduced matrix elements \( f^{(J;k)}_{j_1 j_2} \) and \( f^{(LJ;k)}_{j_1 j_2} \) are given by\,\footnote{
We use the convention of Ref.~\cite[Eq.\,1A-60]{Bohr1971_ru} for the reduced matrix element \( t^{(J)}_{j_1j_2}=\langle j_1\|T_J\|j_2\rangle \):
\begin{equation}\label{redused_ME_def}
\braket{j_1m_1|T_{JM}|j_2m_2} = \hat j_1^{-1}\braket{j_2m_2JM|j_1m_1}t^{(J)}_{j_1j_2}.
\end{equation}
The \( M \) component of a one-body tensor operator \( T_J \) is then
\begin{align}
\label{T_JM_red}
T_{JM} &= \sum_{\genfrac{}{}{0pt}{1}{j_1m_1}{j_2m_2}}\braket{j_1m_1|T_{JM}|j_2m_2}a^\dag_{j_1m_1}a_{j_2m_2} \notag \\ &=
- \hat J^{-1}\sum_{j_1j_2} t^{(J)}_{j_1j_2}[a^\dag_{j_1} a_{\overline{\jmath}_2}]_{JM},
\end{align}
where \( \hat J = \sqrt{2J+1} \) and square brackets denote angular momentum coupling:
\begin{equation}
[a^\dag_{j_1} a^\dag_{j_2}]_{JM} = \sum_{m_1m_2}  \braket{j_1m_1j_2m_2|JM}a^\dag_{j_1m_1} a^\dag_{j_2m_2}.
\end{equation}
In Eqs.~\eqref{T_JM_red} and~\eqref{LanMig_M&SM_def}, the coupled product \( [a^\dag_{j_1} a_{\overline\jmath_2}]_{JM} \) is defined as
\begin{equation}
[a^\dag_{j_1} a_{\overline\jmath_2}]_{JM} = \sum_{m_1m_2}\braket{j_1m_1j_2m_2|JM}a^\dag_{j_1m_1} a_{\overline{\jmath_2m_2}}.
\end{equation}
We also use the notation \( A_{\overline{JM}}=(-1)^{J-M}A_{J-M} \).}:
\begin{align}
f^{(J;k)}_{j_1 j_2} &= i^J u_{j_1}(r_k) u_{j_2}(r_k)\langle j_1\|Y_J\|j_2\rangle,\notag\\[-2mm]
\\[-2mm]
f^{(LJ;k)}_{j_1 j_2} &= i^L u_{j_1}(r_k) u_{j_2}(r_k)\langle j_1\|[Y_L{\boldsymbol\sigma}]_J\|j_2\rangle,\notag
\end{align}
which satisfy \( f^{(J;k)}_{j_1j_2}=(-1)^{j_1-j_2+J}f^{(J;k)}_{j_2j_1} \) and \( f^{(LJ;k)}_{j_1j_2}=(-1)^{j_1+j_2+J}f^{(LJ;k)}_{j_2j_1} \). Here \( u_j(r_k) \) is the reduced radial wave function evaluated at the quadrature point \( r_k \), and \( \phi_j(r)=u_j(r)/r \) is the radial wave function. The isoscalar (\( \chi^{(m;k)}_0,\,\chi^{(s;k)}_0 \)) and isovector (\( \chi^{(m;k)}_1,\,\chi^{(s;k)}_1 \)) strengths of the multipole and spin-multipole interactions are determined by the Landau–Migdal parameters in Eq.~\eqref{LM_appr}. For example, \( \chi^{(m;k)}_0 = - F_0(r_k)Rw_k/(2 N_0 r^2_k) \). The strengths \( \chi^{(s;k)}_0,\,\chi^{(m;k)}_1 \), and \( \chi^{(s;k)}_1 \) follow by replacing \( F_0 \) with \( G_0 \), \( F'_0 \), and \( G'_0 \), respectively.

For \( N=1 \), the residual interactions in Eqs.~(\ref{H_res_ph_M}) and~(\ref{H_res_ph_S}) have the same separable structure as the multipole and spin-multipole interactions of the QPM, which take the form
\begin{align}
H_{\rm ph}^m &= -\frac12\sum_{J}\bigl[\chi^{(J)}_0 +{\boldsymbol\tau}_1{\boldsymbol\tau}_2 \chi^{(J)}_{1}\bigr]\sum_M \mathcal{M}^\dag_{JM}\mathcal{M}_{JM},\notag\\[-2mm]
\label{H_int_QPM}\\[-1mm]
H_{\rm ph}^s &= -\frac12\sum_{J}\sum_{L=J,J\pm1}\!\! \bigl[\chi^{(LJ)}_0\!\! +\! {\boldsymbol\tau}_1{\boldsymbol\tau}_2 \chi^{(LJ)}_1\bigr] \sum_M \mathcal{S}^\dag_{LJM}\mathcal{S}_{LJM},\notag
\end{align}
with the multipole and spin-multipole operators defined as in Eq.~\eqref{LanMig_M&SM_def} and the reduced matrix elements given by
\begin{align}
f^{(J)}_{j_1j_2} &= \langle j_1\|i^J R(r) Y_J\|j_2\rangle\,  \notag\\[-2mm]
\label{f_RME_QPM}\\[-2mm]
f^{(LJ)}_{j_1j_2} & = \langle j_1\|i^L R(r)[Y_L{\boldsymbol\sigma}]_J\|j_2\rangle,\notag
\end{align}
where \( R(r) \) is the radial form factor of the separable QPM interaction.

We use the equations derived below to determine the structure and energies of thermal phonons with either residual interaction. In Eqs.~(\ref{H_res_ph_M}) and~(\ref{H_res_ph_S}), the interaction strengths are fixed by the Landau–Migdal parameters, which are determined by the Skyrme interaction parameters~\cite{Giai_PLB379}. The QPM provides no unique prescription for the radial form factor \( R(r) \) or the interaction strengths. One traditional choice is \( R(r)=r^\lambda \), where \( \lambda \) is the rank of the spherical harmonic \( Y_{\lambda\mu} \) in the multipole and spin-multipole operators of Eq.~\eqref{H_int_QPM}. Another is \( R(r)= dV(r)/d r \), where \( V(r) \) is the central part of the mean-field potential. The multipole (\( \chi^{(J)}_{0,1} \)) and spin-multipole (\( \chi^{(LJ)}_{0,1} \)) strengths depend on \( R(r) \) and are typically adjusted using experimental data and qualitative estimates~\cite{Vdovin_PEPAN14}.

The residual interaction in Eqs.~(\ref{H_res_ph_M}) and~(\ref{H_res_ph_S}) contains the scalar product of the Pauli isospin matrices \( {\boldsymbol\tau}_{1} \) and \( {\boldsymbol\tau}_{2} \) acting on the nucleon isospin states. We decompose this product as
\begin{equation}
  {\boldsymbol\tau}_1{\boldsymbol\tau}_2= \tau_0^{(1)}\tau_0^{(2)} +2 (t_{+}^{(1)}t_{-}^{(2)}  +  t_{-}^{(1)}t_{+}^{(2)}),
\end{equation}
where \( \tau_0\ket{n}=+\ket{n} \), \( \tau_0\ket{p}=-\ket{p} \), \( t_-\ket{n}=\ket{p} \), and \( t_+\ket{p}=\ket{n} \). The residual interaction then separates into a charge-neutral part
\begin{multline}
\label{H_ch.n}
 H_\mathrm{ch.n} =  -\frac12\sum_{JM}\sum_{\substack{\tau=n,p\\ \rho =\pm 1}}\sum_k \chi^{(m;k)}_{\rho}  \mathcal{M}^{(k)\dag}_{JM}(\tau)\mathcal{M}^{(k)}_{JM}(\rho\tau) \\
-\frac12\sum_{JM}\sum_{L=J,J\pm1}\sum_{\substack{\tau=n,p\\ \rho =\pm 1}}\sum_k \chi^{(s;k)}_{\rho} \mathcal{S}^{(k)\dag}_{LJM}(\tau)\mathcal{S}^{(k)}_{LJM}(\rho\tau)
\end{multline}
and a charge-exchange part
\begin{multline}
\label{H_ch.ex}
 H_\mathrm{ch.ex} = -2\sum_{JM}\sum_k  \chi_1^{(m;k)}\mathcal{M}^{(k)\dag}_{JM}\mathcal{M}^{(k)}_{JM} \\
 -2\sum_{JM}\sum_{L=J,J\pm1}\sum_k \chi_1^{(s;k)}\mathcal{S}^{(k)\dag}_{LJM}\mathcal{S}^{(k)}_{LJM}.
\end{multline}
In the charge-neutral part, Eq.~\eqref{H_ch.n}, the strengths are \( \chi^{(m;k)}_\rho =\chi^{(m;k)}_0+\rho\chi^{(m;k)}_1 \) and \( \chi^{(s;k)}_\rho =\chi^{(s;k)}_0+\rho\chi^{(s;k)}_1 \), with \( \rho=\pm1 \). Each multipole or spin-multipole operator sums over single-particle states of one species, either neutrons (\( \tau = n \)) or protons (\( \tau=p \)). The notation \( \tau \leftrightarrow -\tau \) interchanges the two species. In the charge-exchange part, Eq.~\eqref{H_ch.ex}, the operators \( \mathcal{M}^\dag \) and \( \mathcal{S}^\dag \) instead sum over pairs of proton and neutron single-particle states, \( \sum_{j_1 j_2} \equiv \sum_{j_p j_n} \) in Eq.~\eqref{LanMig_M&SM_def}.

As shown above, the calculation of spectral densities and strength functions for hot nuclei reduces to diagonalizing the thermal Hamiltonian
\begin{equation}
\label{thH_nucl_gen}
\mathcal{H} =   H - \wt H = \mathcal H_{\rm mf} + \mathcal H_{\rm pair} + \mathcal H_{\rm res},
\end{equation}
where \( \wt H \) is obtained from the model Hamiltonian~\eqref{H_model} by replacing the creation and annihilation operators \( a^\dag_{jm} \) and \( a_{jm} \) with their tilde counterparts \( \wt a^\dag_{jm} \) and \( \wt a_{jm} \) and taking the complex conjugate of each numerical coefficient. Thus, if \( H\equiv H(a^\dag, a) \), then \( \wt H\equiv H^{(*)} (\wt a^\dag, \wt a) \). Because the thermal Hamiltonian \( \mathcal{H} \) inherits the operator structure of \( H \), we can adapt methods used to study excited states of cold nuclei. These include the Bardeen–Cooper–Schrieffer (BCS) approximation for pairing correlations, the random-phase approximation (RPA) for residual interactions, and boson expansions\,\footnote{We applied the boson expansion method to diagonalize the thermal Hamiltonian of the Lipkin model in Refs.~\cite{Dzhioev_PRC69,Dzhioev_PhAN66}.}.

The additional requirement is that the thermal vacuum satisfy the thermal state condition~\eqref{ThSC_MatEl2}. This condition specifies the thermal vacuum at a given temperature and ensures thermodynamic consistency by enforcing detailed balance for spectral densities and strength functions. In early applications of TFD to hot nuclei, thermal quasiparticle occupations were obtained by minimizing the free energy of noninteracting quasiparticles~\cite{Civitarese_ZPhysA344,Vdovin_PhAN58_ru}. The resulting vacuum satisfied the thermal state condition at the BCS level. Once correlations from the residual interaction were included in the phonon vacuum, the condition no longer held. Consequently, detailed balance failed for both the spectral densities [Eqs.~\eqref{SpF_ch.n_DB} and~\eqref{SpF_ch.ex_DB}] and the strength functions [Eqs.~\eqref{DetBalance_for_B_neutr} and~\eqref{DetBalance_for_B_char}]. As shown below, the superoperator method allows us to extend BCS, QRPA, and related techniques while enforcing the thermal state condition at each stage of diagonalizing the thermal Hamiltonian.

For spherical nuclei, the spectral densities of spherical tensor operators are conveniently expressed in terms of reduced matrix elements:
\begin{multline}
\label{S_AB_spher}
S_{A_JB_J}(E,T) = \sum_{Z,N}\sum_{i,f} p(\mathcal E_i,Z,N) \\ \times
 \frac{\langle J_f\|B_J\|J_i\rangle\langle J_f\|A_J\|J_i\rangle^*}{2J_i+1}\,\delta(E - \Delta E_{if}),
\end{multline}
and the corresponding strength function is
\begin{equation}
\label{S_A_spher}
S_{A_J}(E,T) = \sum_{Z,N}\sum_{i,f} p(\mathcal E_i,Z,N) B_{if}(A_J)\,\delta(E - \Delta E_{if}),
\end{equation}
where \( B_{if}(A_J) = \big|\langle J_f\|A_J\|J_i\rangle\big|^2/(2J_i+1) \) is the reduced transition strength. Because the thermal Hamiltonian is rotationally invariant, its eigenstates \( \ket{JMk} \) are degenerate in the angular momentum projection $M$. To carry out the sum over \( M \) in the spectral densities~(\ref{S_AB_ChN_TFD}) and~(\ref{S_AB_ChEx_TFD}) and the strength functions~(\ref{S_A_ChN}) and~(\ref{S_A_ChEx}), we introduce the reduced matrix elements
\begin{align}
\langle\mathcal{O}_{Jk}\|A_J\|0(T)\rangle &\equiv \hat J\,\matrixe{\mathcal{O}_{JMk}}{A_{JM}}{0(T)},\notag\\[-2mm]
\label{redused_ME_def_Temp}\\[-2mm]
\langle\wt{\mathcal{O}}_{Jk}\|A_J\|0(T)\rangle &\equiv \hat J\,\matrixe{\wt{\mathcal{O}}_{JMk}}{A_{JM}}{0(T)},\notag
\end{align}
where \( \hat J=\sqrt{2J+1} \). These definitions agree with Eq.~\eqref{redused_ME_def} for a thermal vacuum with zero angular momentum. The reduced transition strengths from the thermal vacuum to the states \( \ket{Jk} \) are
\begin{align}
B_{Jk}(A_J) &= \bigl|\langle\mathcal{O}_{Jk}\|A_J\|0(T)\rangle\bigr|^2,\notag\\[-2mm]
\label{reduced_Prop_def_Temp}\\[-2mm]
 \wt B_{Jk}(A_J) &= \bigl|\langle\wt{\mathcal{O}}_{Jk}\|A_J\|0(T)\rangle\bigr|^2.\notag
 \end{align}
The relations derived in Section\,\ref{sec:Spectr_and_Stregth_functions}, including the detailed balance relations~(\ref{DetBalance_for_B_neutr}) and~(\ref{DetBalance_for_B_char}), also apply to these reduced transition strengths.

\section{Thermal quasiparticles}\label{sec:therm_quasip}

As at zero temperature, we begin the diagonalization of the thermal Hamiltonian~\eqref{thH_nucl_gen} by treating pairing correlations. The thermal quasiparticle creation operators $\beta^\dag,\,\wt\beta^\dag$ and annihilation operators $\beta,\,\wt\beta$ bring the mean-field and pairing terms to the approximate diagonal form
\begin{align}
\label{thermal_H_BCS}
  \mathcal H_\mathrm{BCS}=& \mathcal H_\mathrm{mf} + \mathcal H_\mathrm{pair} \notag\\ & \approx \sum_{\tau}{\sum_{jm}}^\tau\varepsilon_j(T)(\beta^\dag_{jm}\beta_{jm} - \wt \beta^\dag_{jm}\wt\beta_{jm}).
\end{align}
In Eq.~\eqref{thermal_H_BCS}, we retain the quadratic part of $\mathcal H_{\rm BCS}$ and omit the monopole interactions between thermal quasiparticles. The thermal quasiparticle vacuum $\ket{\varphi_0(T)}$ satisfies the thermal state condition~\eqref{ThSC_MatEl2} and serves as the thermal vacuum in the BCS approximation. The plus and minus signs in $\pm\varepsilon_j(T)$ refer to the nontilde and tilde quasiparticles, respectively.

Two unitary transformations relate the nucleon operators $a^\dag, a, \wt a^\dag$, and $\wt a$ in the thermal Hamiltonian to the thermal quasiparticle operators. The first is the standard Bogoliubov $(u,v)$ transformation ($u^2_j+v^2_j=1$):
\begin{align}
a^\dag_{jm} & = u_j\alpha^\dag_{jm} +  v_j\alpha_{\overline{\jmath m}},\notag\\[-2mm]
\label{BCS_tr}\\[-2mm]
a_{jm} & = u_j\alpha_{jm} +  v_j\alpha^\dag_{\overline{\jmath m}}.\notag
\end{align}
The analogous transformation in the tilde sector defines the quasiparticle operators $\wt\alpha^\dag_{jm}$ and $\wt\alpha_{jm}$. The thermal Bogoliubov $(x,y)$ transformation then mixes the nontilde and tilde quasiparticle operators:
\begin{align}
\alpha^\dag_{jm}&=x_j\beta^\dag_{jm}+i y_j\wt\beta_{jm},\notag\\[-2mm]
\label{Thermal_tr}\\[-2mm]
\wt\alpha^\dag_{jm}&=x_j\widetilde\beta^\dag_{jm}-i  y_j\beta_{jm}.\notag
\end{align}
The normalization condition
\begin{equation}
\label{xy_norm}
  x^2_j + y^2_j =1
\end{equation}
ensures that the thermal quasiparticle operators obey the canonical anticommutation relations. Here we use a complex thermal transformation, whereas earlier applications of thermo field dynamics to hot nuclei used real transformations (see, e.g., Refs.~\cite{Civitarese_ZPhysA344,Hatsuda_NPA492,Kosov_MPLA9}). Its complex form follows from our definition of the tilde (right) creation superoperators~\eqref{a_tilde_ket}, which gives the phase $\sigma_A = -i$ in the thermal state condition~\eqref{ThSC_super} for fermion-like operators. We first used the complex thermal transformation~\eqref{Thermal_tr} in Ref.~\cite{Dzhioev_IJMPhE18}.

Since the fermionic quadratic form~\eqref{thermal_H_BCS} is invariant under the transformation
\begin{equation}
  \beta^\dag\to x\beta^\dag + i y\wt\beta,~~~~x^2+y^2=1,
\end{equation}
diagonalizing $\mathcal H_{\rm BCS}$ alone leaves the coefficients of the thermal transformation undetermined. The thermal state condition~\eqref{ThSC_MatEl2} supplies an additional relation between them. Choosing the Bogoliubov quasiparticle creation operator $\alpha^\dag_{jm}$ as $A$ gives

\begin{align}
\label{condition_for_y}
{\rm e}^{-\varepsilon_j/2T}&\braket{\varphi_0(T)|[\beta_{jm},\alpha^\dag_{jm}]_+|\varphi_0(T)}\notag\\ &=
-i\braket{\varphi_0(T)|[\alpha^\dag_{jm},\wt{\beta}_{jm}^\dag]_+|\varphi_0(T)},
\end{align}
which gives
 \begin{equation}\label{TSC_xy}
y_j = \exp\Bigl(-\frac{\varepsilon_j}{2T}\Bigr)x_j.
\end{equation}
Applying the thermal state condition to the corresponding tilde mode with the annihilation operator $\alpha_{jm}$ gives the same relation. With the nonnegative root convention, this relation and the normalization condition~\eqref{xy_norm} fix the coefficients of the thermal transformation~\eqref{Thermal_tr} in terms of the thermal quasiparticle energies:
\begin{equation}
\label{y_expression}
y_j = \bigl[1+\mathrm{e}^{\varepsilon_j/T}\bigr]^{-1/2},~~~ x_j = (1-y^2_j)^{1/2}.
\end{equation}

The thermal quasiparticle vacuum has the form~\cite[Eq.\,3.29]{Ojima_AnPhys137}
\begin{multline}
\label{TBCS_vacuum}
\ket{\varphi_0(T)} \\
=\exp \Big[-i\sum_\tau{\sum_{jm}}^\tau\vartheta_j(T)(\alpha^\dag_{jm}\wt\alpha^\dag_{jm} + \wt\alpha_{jm}\alpha_{jm})\Big]\ket{0 0},
\end{multline}
where $\cos\vartheta_j(T) = x_j$ and $\ket{0 0}$ is the vacuum annihilated by the Bogoliubov quasiparticle operators $\alpha_{jm}$ and $\wt\alpha_{jm}$. The vector $\ket{\varphi_0(T)}$ is tilde-invariant in the sense defined after Eq.~\eqref{O1_O2}.

We determine the thermal quasiparticle energies and the coefficients of the $(u,v)$ transformation~\eqref{BCS_tr} from the equation of motion~\eqref{EqMotion_sym}, using the thermal quasiparticle vacuum $\ket{\varphi_0(T)}$ as the reference state. We first write the quadratic part of the BCS thermal Hamiltonian as
\begin{multline}
\label{thermal_H_BCS:2}
\mathcal H_\mathrm{BCS} \approx \sum_\tau {\sum_{jm}}^\tau \varepsilon_j (\beta^\dag_{jm}\beta_{jm} - \mathrm{t.c.})\\[-1.5mm]
+\sum_\tau{\sum_{jm}}^\tau\bigl\{2 (E'_j -\mu_\tau)u_jv_j - (u^2_j-v^2_j)\Delta_\tau\bigr\}\\[-1.5mm]
\times\Bigl\{\frac12(1-2y^2_j) (\beta^\dag_{jm}\beta^\dag_{\overline{\jmath m}} + \beta_{\overline{\jmath m}}\beta_{jm} -
\mathrm{t.c.}) \\+  2ix_jy_j(\beta^\dag_{jm}\wt\beta_{\overline{\jmath m}} + \wt \beta^\dag_{jm}\beta_{\overline{\jmath m}})\Bigr\},
\end{multline}
where “t.\,c.” denotes the tilde conjugates of the indicated terms. The coefficients of the transformations~\eqref{BCS_tr} and~\eqref{Thermal_tr} determine the thermal quasiparticle energy and the pairing gap $\Delta_\tau$:
\begin{align}
\label{gap}
& \varepsilon_j = (E'_j -\mu_\tau)(u^2_j - v^2_j) + 2u_jv_j \Delta_\tau,\notag\\[-2mm]
\\[-2mm]
& \Delta_\tau = \frac{G_\tau}{2}{\sum_j}^\tau(2j+1) u_j v_j(1-2y^2_j),\notag
\end{align}
where $E'_j  = E_j - G_\tau(u^2_jy^2_j + v^2_j x^2_j)$ is the renormalized single-particle energy. Using the normalization condition $u^2_j+v^2_j=1$ and choosing $\delta\mathcal O=a^\dag_{jm},\,a_{jm}$ in Eq.~\eqref{EqMotion_sym}, we obtain the $(u,v)$ coefficients:
\begin{align}
\label{uv}
u_j = \frac{1}{\sqrt2}\Bigl(1 +\frac{E'_j-\mu_\tau}{ \varepsilon_j}\Bigr)^{1/2}, \notag \\[-2mm] \\[-2mm]
v_j = \frac{1}{\sqrt2}\Bigl(1 - \frac{E'_j-\mu_\tau}{ \varepsilon_j}\Bigr)^{1/2}.\notag
\end{align}
Substituting these coefficients into the thermal Hamiltonian~\eqref{thermal_H_BCS:2} gives the diagonal form~\eqref{thermal_H_BCS}.

With these coefficients, Eq.~\eqref{gap} gives the thermal quasiparticle energy
\begin{equation}\label{eps_expression}
\varepsilon_j = \sqrt{(E'_j-\mu_\tau)^2+\Delta^2_\tau}
\end{equation}
and the equation for a nonzero pairing gap $\Delta_\tau$:
\begin{equation}\label{gap_eq}
\frac{G_\tau}{4}{\sum_{j}}^\tau\frac{(2j+1)(1-2y^2_j)}{\sqrt{(E'_j-\mu_\tau)^2+\Delta^2_\tau} } =1.
\end{equation}
We determine the chemical potential $\mu_\tau$ by imposing the constraint on the average particle number:
\begin{multline}
\label{lambda_eq}
N_\tau = {\sum_{jm}}^\tau\matrixe{\varphi_0(T)}{a^\dag_{jm}a_{jm}}{\varphi_0(T)} \\ ={\sum_j}^\tau(2j+1)(v^2_jx^2_j+u^2_jy^2_j)\\
= \frac12{\sum_j}^\tau(2j+1)\Biggl\{1-\frac{(E'_j-\mu_\tau)(1-2y^2_j)}{\sqrt{(E'_j-\mu_\tau)^2+\Delta^2_\tau} }\Biggr\}.
\end{multline}
Equations~(\ref{y_expression}),~(\ref{eps_expression}),~(\ref{gap_eq}), and~(\ref{lambda_eq}) are the standard finite-temperature BCS equations~\cite{Goodman_NPA352,Civitarese_NPA404}. In thermo field dynamics, a similar diagonalization of $\mathcal H_{\rm BCS}$ yields these equations~\cite{Civitarese_ZPhysA344,Vdovin_PhAN58_ru}. In Refs.~\cite{Civitarese_ZPhysA344,Vdovin_PhAN58_ru}, minimizing the free energy fixed the coefficients of the thermal $(x,y)$ transformation. Here, those coefficients follow directly from the thermal state condition. We first proposed using the thermal state condition to diagonalize $\mathcal H_{\rm BCS}$ in the thermal quasiparticle basis in Ref.~\cite{Dzhioev_PhPN41}. We refer to this procedure as the thermal quasiparticle BCS (TQBCS) approach.

On the paired branch, Eqs.~(\ref{y_expression}),~(\ref{gap_eq}), and~(\ref{lambda_eq}) determine the temperature dependence of the pairing gap $\Delta_\tau(T)$ and the chemical potential $\mu_\tau(T)$. The BCS equations predict that the pairing gap vanishes ($\Delta_\tau=0$) above a critical temperature $T_{\rm cr}$, with $T_{\rm cr}\approx 0{.}5\Delta_\tau(T=0)$~\cite[Fig.~1 ]{Goodman_NPA352}. This transition from the superfluid to the normal state arises when the thermal Hamiltonian is approximated by a Hamiltonian of noninteracting quasiparticles in the grand canonical treatment. For highly excited compound nuclei, the grand canonical description is usually a starting point for more consistent calculations. Calculations with particle-number projection instead give a smooth crossover in nuclei: pairing correlations weaken but persist above $T_{\rm cr}$~\cite{Esebbag_NPA552,Gambacurta_PRC88}. Describing nuclear excitations within such approaches remains challenging. An approximate particle-number projection method within the TFD formalism was proposed in Ref.~\cite{Kosov_ZfPhA355} to simplify these calculations.

For hot nuclei in stellar environments, the presence of a nucleon reservoir justifies the grand canonical description. The sharp transition reflects the approximate treatment of pairing correlations. As noted in Ref.~\cite[p.~68]{Ignatyuk1983_ru}, the finite-temperature BCS approximations make many-quasiparticle configurations without pairing correlations the most probable above the critical temperature. In macroscopic superconductors, the most probable configuration provides a good approximation to thermal averages. In a finite nucleus, configurations with pairing correlations contribute appreciably to thermal averages and smooth out the transition (see Fig.~28 and the accompanying discussion in Ref.~\cite{Ignatyuk1983_ru}). The average pairing gap above the critical temperature is nevertheless small ($\Delta<0.1$ MeV) in the estimates of Ref.~\cite{Ignatyuk1983_ru}, so the remaining pairing correlations have little effect on the properties of the hot nucleus.

The diagonal quadratic Hamiltonian $\mathcal H_{\rm BCS}$ in Eq.~\eqref{thermal_H_BCS} describes noninteracting thermal quasiparticles with temperature-dependent energies $\pm\varepsilon_j(T)$. Their vacuum $\ket{\varphi_0(T)}$ represents the equilibrium state of the hot nucleus in the TQBCS approximation. To calculate the thermal average of an observable, such as the energy or an occupation number, we express its operator in the thermal quasiparticle basis and take its vacuum expectation value. For the average occupation of the Bogoliubov quasiparticle state $jm$, we obtain\,\footnote{In the absence of pairing correlations, particles and holes are treated as quasiparticles.}
\begin{equation}
\label{occup_TBCS}
\braket{\varphi_0(T)|\alpha^\dag_{jm}\alpha_{jm}|\varphi_0(T)} = y^2_j =\bigl[1+ {\rm e}^{\varepsilon_j/T}\bigr]^{-1},
\end{equation}
so the squared coefficients $y^2_j$ of the thermal transformation~\eqref{Thermal_tr} are the Fermi–Dirac occupation numbers for Bogoliubov quasiparticles. The average nucleon occupation number in state $jm$ is
\begin{equation}
\label{occ_n_jm}
n_j= \braket{\varphi_0(T)|a^\dag_{jm}a_{jm}|\varphi_0(T)} = u^2_jy^2_j + v^2_jx^2_j.
\end{equation}
Both pairing correlations and thermal effects contribute to this smearing of the proton or neutron Fermi surface.

In the TQBCS approximation, an external perturbation drives the hot nucleus out of equilibrium by exciting thermal quasiparticles on the thermal vacuum. The one-quasiparticle states are\,\footnote{In the second definition, the components of $\wt\beta^\dag_{\overline{\jmath m}}$ transform as a spherical tensor of rank $j$ under spatial rotations. This follows by expressing the nucleon creation operator in terms of the thermal quasiparticle operators: $a^\dag_{jm}= x_j(u_j\beta^\dag_{jm}+v_j\beta_{\overline{\jmath m}})-iy_j(v_j\wt\beta^\dag_{\overline{\jmath m}}-u_j\wt\beta_{jm})$.}
\begin{equation}
\ket{\beta_{jm}}\equiv\beta^\dag_{jm}\ket{\varphi_0(T)},~~\ket{\wt\beta_{jm}}\equiv\wt\beta^\dag_{\overline{\jmath m}}\ket{\varphi_0(T)}.
\end{equation}
The matrix elements for adding and removing a Bogoliubov quasiparticle satisfy
\begin{equation}
\bigl|\braket{\beta_{jm}|\alpha^\dag_{jm}|\varphi_0(T)}\bigr|^2 = x^2_j,~~\bigl|\braket{\wt\beta_{jm}|\alpha_{\overline{\jmath m}}|\varphi_0(T)}\bigr|^2 = y^2_j.
\end{equation}
Adding a Bogoliubov quasiparticle to the thermal vacuum excites a positive-energy thermal quasiparticle with probability $x^2_j$, while removing one excites a negative-energy thermal quasiparticle with probability $y^2_j$. For modes of nonzero energy, $y^2_j=0$ at zero temperature, so the removal process has zero strength.

We next consider eigenstates of the thermal Hamiltonian ${\mathcal H}_{\rm BCS}$ with two thermal quasiparticles coupled to total angular momentum $J$ and projection $M$. As shown in the next section, a one-body multipole perturbation can excite these states. For fixed single-particle labels $j_1$ and $j_2$, the four configurations and their energies relative to the thermal vacuum are
\begin{subequations}
\label{Two_qp_states}
\begin{align}
&\ket{\beta_{j_1}\beta_{j_2};JM}\equiv [\beta^\dag_{j_1}\beta^\dag_{j_2}]_{JM}\ket{\varphi_0(T)}, \notag \\ &~~~~~~~\omega = \varepsilon_{j_1} + \varepsilon_{j_2} \equiv \varepsilon^{(+)}_{j_1j_2},\tag{\theequation $\text{a}$}\label{Two_qp_states:1}\\[1mm]
&\ket{\wt\beta_{j_1}\wt\beta_{j_2};JM}\equiv [\wt\beta^\dag_{\overline{\jmath_1}}\wt\beta^\dag_{\overline{\jmath_2}}]_{JM}\ket{\varphi_0(T)},\notag \\ &~~~~~~~ \omega = - \varepsilon^{(+)}_{j_1j_2},\tag{\theequation $\text{b}$}\label{Two_qp_states:2}\\[1mm]
&\ket{\beta_{j_1}\wt\beta_{j_2};JM}\equiv [\beta^\dag_{j_1}\wt\beta^\dag_{\overline{\jmath_2}}]_{JM}\ket{\varphi_0(T)},\notag \\ &~~~~~~~ \omega = \varepsilon_{j_1} - \varepsilon_{j_2} \equiv \varepsilon^{(-)}_{j_1j_2},\tag{\theequation $\text{c}$}\label{Two_qp_states:3}\\[1mm]
&\ket{\wt\beta_{j_1}\beta_{j_2};JM}\equiv [\wt\beta^\dag_{\overline{\jmath_1}}\beta^\dag_{j_2}]_{JM}\ket{\varphi_0(T)},\notag \\ &~~~~~~~~ \omega = - \varepsilon^{(-)}_{j_1j_2}.\tag{\theequation $\text{d}$}\label{Two_qp_states:4}
\end{align}
\end{subequations}
In charge-neutral configurations, the single-particle states $j_1$ and $j_2$ have the same isospin projection ($\tau_{j_1}=\tau_{j_2}$). In charge-exchange configurations, their isospin projections are opposite ($\tau_{j_1}=-\tau_{j_2}$). In the presence of pairing correlations, charge-exchange states can have components associated with excitations in both $(A,Z-1)$ and $(A,Z+1)$ nuclei.

Tilde conjugation reverses the energy of each state in~\eqref{Two_qp_states}. Creating two nontilde thermal quasiparticles corresponds to adding two Bogoliubov quasiparticles to the thermal vacuum. Creating two tilde thermal quasiparticles corresponds to annihilating two thermally excited Bogoliubov quasiparticles. Creating one quasiparticle of each type corresponds to scattering a Bogoliubov quasiparticle from one state to another. If a charge-exchange state is dominated by the component associated with nucleus $(A,Z-1)$, its tilde conjugate is predominantly associated with nucleus $(A,Z+1)$.

The action of $\thH_{\rm BCS}$ on a state with two thermal quasiparticles follows from its commutators with the coupled creation operators:
\begin{align}
\big[\thH_{\rm BCS}, [\beta^\dag_{j_1}\beta^\dag_{j_2}]_{JM}\big]
& = \varepsilon^{(+)}_{j_1j_2}[\beta^\dag_{j_1}\beta^\dag_{j_2}]_{JM},\\[2mm]
\big[\thH_{\rm BCS}, [\beta^\dag_{j_1}\wt\beta^\dag_{\overline{\jmath}_2}]_{JM}\big]
& = \varepsilon^{(-)}_{j_1j_2}[\beta^\dag_{j_1}\wt\beta^\dag_{\overline{\jmath}_2}]_{JM},
\end{align}
with analogous relations for the tilde and Hermitian conjugates of these products. Within the subspace spanned by the two-thermal-quasiparticle states~\eqref{Two_qp_states}, the quadratic approximation to the Hamiltonian has the diagonal representation
\begin{multline}
\label{H_TQBCS_Two_TQP}
\thH_{\rm BCS} \approx  \frac12\sum_{JM}\sum_\tau{\sum_{j_1j_2}}^\tau\Big\{ \varepsilon^{(+)}_{j_1j_2}
[\beta^\dag_{j_1}\beta^\dag_{j_2}]_{JM}  [\beta^\dag_{j_1}\beta^\dag_{j_2}]^\dag_{JM}  \\
+ \varepsilon^{(-)}_{j_1j_2} [\beta^\dag_{j_1}\wt\beta^\dag_{\overline{\jmath}_2}]_{JM}
[\beta^\dag_{j_1}\wt\beta^\dag_{\overline{\jmath}_2}]^\dag_{JM}\Big\} \\
+\sum_{JM}\sum_{j_pj_n}\Big\{\varepsilon^{(+)}_{j_pj_n}[\beta^\dag_{j_p}\beta^\dag_{j_n}]_{JM}
[\beta^\dag_{j_p}\beta^\dag_{j_n}]^\dag_{JM}  \\
+ \varepsilon^{(-)}_{j_pj_n}
[\beta^\dag_{j_p}\wt\beta^\dag_{\overline{\jmath}_n}]_{JM} [\beta^\dag_{j_p}\wt\beta^\dag_{\overline{\jmath}_n}]^\dag_{JM}\Big\} -
(\text{t.c.}).
\end{multline}
Here (t.c.) denotes the tilde conjugate of all preceding terms on the right-hand side.

\section{Reduced probabilities and strength functions for single-particle transitions in the independent thermal quasiparticle approximation}\label{sect:Tr_str_TQBSC}

To derive the reduced probabilities (strengths) of transitions from the thermal vacuum to the two-thermal-quasiparticle states~\eqref{Two_qp_states}, we consider a one-body tensor operator $\mathcal{T}_{JM}$ of the form
\begin{align}
\label{T_JM_def}
   \mathcal{T}_{JM} = \sum_{\substack{j_1m_1\\j_2m_2}}\braket{j_1m_1|\mathcal{T}_{JM}|j_2m_2}a^\dag_{j_1m_1}a_{j_2m_2}\notag \\ = -\hat J^{-1}\sum_{j_1j_2} t^{(J)}_{j_1j_2}[a^\dag_{j_1} a_{\overline{\jmath_2}}]_{JM},
\end{align}
where $t^{(J)}_{j_1j_2}$ is the reduced matrix element defined by Eq.~\eqref{redused_ME_def}.
For a charge-neutral operator, the sum runs over states with the same isospin index ($\tau_{j_1}=\tau_{j_2}$); for a charge-exchange operator, it runs over states with opposite isospin indices ($\tau_{j_1}=-\tau_{j_2}$). Using the transformations~\eqref{BCS_tr} and~\eqref{Thermal_tr}, we express $\mathcal{T}_{JM}$ in terms of thermal quasiparticle operators:
\begin{align}
\label{T_AB_def}
\mathcal{T}_{JM} =& \hat J^{-1}\sum_{j_1j_2}t_{j_1j_2}^{(J)}\Bigl\{A_{JM}(j_1j_2) + A^*_{\overline{JM}}(j_1j_2)+ \notag \\ &+ B_{JM}(j_1j_2)
   +B^*_{JM}(j_1j_2)\Bigr\}.
\end{align}
The four terms in braces are linear combinations of bilinear thermal quasiparticle operators:
\begin{widetext}
\begin{align}\label{AB_def}
A_{JM}(j_1j_2) =& u_{j_1}v_{j_2}x_{j_1}x_{j_2}[\beta^\dag_{j_1}\beta^\dag_{j_2}]_{JM}  +
v_{j_1}u_{j_2}y_{j_1}y_{j_2}[\wt\beta^\dag_{\overline{\jmath_1}}\wt\beta^\dag_{\overline{\jmath_2}}]_{JM}\notag \\ &+
iu_{j_1}u_{j_2}x_{j_1}y_{j_2}[\beta^\dag_{j_1}\wt\beta^\dag_{\overline{\jmath_2}}]_{JM}-
iv_{j_1}v_{j_2}y_{j_1}x_{j_2}[\wt\beta^\dag_{\overline{\jmath_1}}\beta^\dag_{j_2}]_{JM}, \notag \\
  \rule{0cm}{0.7cm}
 A^*_{\overline{JM}}(j_1j_2) =& v_{j_1}u_{j_2}x_{j_1}x_{j_2}[\beta^\dag_{j_1}\beta^\dag_{j_2}]^\dag_{\overline{JM}} +
 u_{j_1}v_{j_2}y_{j_1}y_{j_2}[\wt\beta^\dag_{\overline{\jmath_1}}\wt\beta^\dag_{\overline{\jmath_2}}]^\dag_{\overline{JM}} \notag \\ &+
 iv_{j_1}v_{j_2}x_{j_1}y_{j_2}[\beta^\dag_{j_1}\wt\beta^\dag_{\overline{\jmath_2}}]^\dag_{\overline{JM}}-
  iu_{j_1}u_{j_2}y_{j_1}x_{j_2}[\wt\beta^\dag_{\overline{\jmath_1}}\beta^\dag_{j_2}]^\dag_{\overline{JM}}\,, \notag\\[-1mm] \\[-1mm]
B_{JM}(j_1j_2) = & -u_{j_1}u_{j_2}x_{j_1}x_{j_2}[\beta^\dag_{j_1}\beta_{\overline{\jmath_2}}]_{JM}+
v_{j_1}v_{j_2}y_{j_1}y_{j_2}[\wt\beta^\dag_{\overline{\jmath_1}}\wt\beta_{j_2}]_{JM}\notag \\ & +
iu_{j_1}v_{j_2}x_{j_1}y_{j_2}[\beta^\dag_{j_1}\wt\beta_{j_2}]_{JM} +
iv_{j_1}u_{j_2}y_{j_1}x_{j_2}[\wt\beta^\dag_{\overline{\jmath_1}}\beta_{\overline{\jmath_2}}]_{JM}, \notag \\
 \rule{0cm}{0.7cm}
 B^*_{JM}(j_1j_2) = & v_{j_1}v_{j_2}x_{j_1}x_{j_2}[\beta_{\overline{\jmath_1}}\beta^\dag_{j_2}]_{JM} -
  u_{j_2}u_{j_1}y_{j_1}y_{j_2}[\wt\beta_{j_1}\wt\beta^\dag_{\overline{\jmath_2}}]_{JM} \notag \\ &+
  i v_{j_1}u_{j_2}x_{j_1}y_{j_2}[\beta_{\overline{\jmath_1}}\wt\beta^\dag_{\overline{\jmath_2}}]_{JM} +
  i u_{j_1}v_{j_2}y_{j_1}x_{j_2}[\wt\beta_{j_1}\beta^\dag_{j_2}]_{JM}.\notag
\end{align}
\end{widetext}
The superscript $*$ in $A^*$ and $B^*$ labels the combinations defined above and does not denote complex or Hermitian conjugation at fixed $j_1,j_2$; Hermitian conjugation is denoted by $\dag$.

The operators $A_{JM}$ and $A^*_{\overline{JM}}$ connect states whose thermal quasiparticle numbers differ by two, whereas $B_{JM}$ and $B^*_{JM}$ conserve the thermal quasiparticle number. The thermal vacuum, which represents the equilibrium state in TQBCS, contains no thermal quasiparticles. A transition induced by $\mathcal{T}_{JM}$ from the vacuum to a distinct state therefore populates a two-thermal-quasiparticle state~\eqref{Two_qp_states}. The reduced transition probability (strength) is given by the squared modulus of the corresponding reduced matrix element, as in Eq.~\eqref{reduced_Prop_def_Temp}. For example, the strength of a charge-neutral transition to the state $\ket{\beta_{j_1}\beta_{j_2};J}$ is
\begin{multline}
    B_{j_1j_2}(\mathcal{T}_J)\equiv \bigl|\braket{\beta_{j_1}\beta_{j_2};J\|\mathcal{T}_J\|0(T)}\bigr|^2 \\ =
    \big|t^{(J)}_{j_1j_2}u_{j_1}v_{j_2} + \bar t^{(J)}_{j_2j_1}v_{j_1}u_{j_2}\big|^2 x^2_{j_1} x^2_{j_2},
\end{multline}
where $\bar t^{(J)}_{j_2j_1} = (-1)^{j_1-j_2+J}t^{(J)}_{j_2j_1}$.

We now show that the reduced probabilities of transitions to tilde-conjugate two-thermal-quasiparticle states satisfy detailed balance. To this end, we express products of Fermi–Dirac occupation factors in terms of the Bose–Einstein distribution function $Y^2(\omega)$:
\begin{align}
\label{FD_and_BE}
&y^2_{j_1} y^2_{j_2} = (1-y^2_{j_1} - y^2_{j_2}) Y^2(\varepsilon^{(+)}_{j_1j_2}),\\[2mm]
&y^2_{j_1} x^2_{j_2} = (y^2_{j_2} - y^2_{j_1}) Y^2(\varepsilon^{(-)}_{j_1j_2}),
\end{align}
where $Y(\omega) = \bigl[\exp\bigl(\omega /T\bigr)-1\bigr]^{-1/2}$ and we assume $\varepsilon_{j_1} > \varepsilon_{j_2}$. Using these identities, we obtain the following reduced probabilities for charge-neutral transitions to the states~\eqref{Two_qp_states}:
\begin{widetext}
\begin{subequations}
\label{Tr_str_neut}
\begin{align*}
  B_{j_1j_2}(\mathcal{T}_J) =& \big|t^{(J)}_{j_1j_2}u_{j_1}v_{j_2} + \bar t^{(J)}_{j_2j_1}v_{j_1}u_{j_2}\big|^2  (1-y^2_{j_1} - y^2_{j_2}) X^2(\varepsilon^{(+)}_{j_1j_2}),\tag{\theequation $\text{a}$}\label{Tr_str_neut:1}\\[1mm]
B_{\wt j_1 \wt j_2}(\mathcal{T}_J) = & \big|t^{(J)}_{j_1j_2}v_{j_1}u_{j_2} + \bar t^{(J)}_{j_2j_1}u_{j_1}v_{j_2}\big|^2  (1-y^2_{j_1} - y^2_{j_2}) Y^2(\varepsilon^{(+)}_{j_1j_2}),\tag{\theequation $\text{b}$}\label{Tr_str_neut:2}\\[1mm]
B_{j_1\wt j_2}(\mathcal{T}_J) = & \big|t^{(J)}_{j_1j_2}u_{j_1}u_{j_2} - \bar t^{(J)}_{j_2j_1}v_{j_1}v_{j_2}\big|^2  (y^2_{j_2} - y^2_{j_1}) X^2(\varepsilon^{(-)}_{j_1j_2}),\tag{\theequation $\text{c}$}  \label{Tr_str_neut:3}\\[1mm]
B_{\wt j_1 j_2}(\mathcal{T}_J) = & \big|t^{(J)}_{j_1j_2}v_{j_1}v_{j_2} - \bar t^{(J)}_{j_2j_1}u_{j_1}u_{j_2}\big|^2  (y^2_{j_2} - y^2_{j_1}) Y^2(\varepsilon^{(-)}_{j_1j_2}),\tag{\theequation $\text{d}$} \label{Tr_str_neut:4}
\end{align*}
\end{subequations}
\end{widetext}
where $X^2(\omega) = 1+Y^2(\omega)$. The strengths of transitions to tilde-conjugate states with opposite energies are therefore related by
\begin{align}
B_{\wt j_1 \wt j_2}(\mathcal{T}^\dag_J) =
\exp\,\Bigl(-\frac{\varepsilon^{(+)}_{j_1j_2}}{T}\Bigr) B_{j_1 j_2}(\mathcal{T}_J),\notag\\[-2mm]
\label{DBP_neut_detailed}\\[-2mm]
B_{\wt j_1 j_2} (\mathcal{T}^\dag_J) =
\exp\,\Bigl(-\frac{\varepsilon^{(-)}_{j_1j_2}}{T}\Bigr)  B_{j_1\wt j_2}(\mathcal{T}_J),\notag
\end{align}
confirming detailed balance for charge-neutral transitions. As expected, at $T=0$, transition strengths to states containing tilde thermal quasiparticles vanish.

We now consider charge-exchange transitions from the thermal vacuum to the two-thermal-quasiparticle states~\eqref{Two_qp_states}. Taking $j_1=j_p$ and $j_2=j_n$, we obtain the following reduced transition probabilities for the $n\to p$ operator $\mathcal{T}^{(-)}_J$:
\begin{widetext}
\begin{subequations}
\label{Tr_str_exch_n_to_p}
\begin{align*}
B_{j_pj_n}(\mathcal{T}^{(-)}_J) &= \big|t^{(J)}_{j_pj_n} u_{j_p}v_{j_n}\big|^2 (1-y^2_{j_p} - y^2_{j_n})X^2(\varepsilon^{(+)}_{j_pj_n}),\tag{\theequation $\text{a}$}\label{Tr_str_exch_n_to_p:1}\\[1mm]
B_{\wt j_p\wt j_n}(\mathcal{T}^{(-)}_J) &= \big|t^{(J)}_{j_pj_n} v_{j_p}u_{j_n}\big|^2 (1-y^2_{j_p} - y^2_{j_n}) Y^2(\varepsilon^{(+)}_{j_pj_n}),\tag{\theequation $\text{b}$}\label{Tr_str_exch_n_to_p:2}\\[1mm]
B_{j_p\wt j_n}(\mathcal{T}^{(-)}_J) &= \bigl|t^{(J)}_{j_pj_n} u_{j_p}u_{j_n}\bigl|^2
\left\{\!\!\!
\begin{array}{ll}
(y^2_{j_n}-y^2_{j_p})X^2(\varepsilon^{(-)}_{j_pj_n}),&~\varepsilon_{j_p}\!>\!\varepsilon_{j_n},\\
(y^2_{j_p}-y^2_{j_n})Y^2(\varepsilon^{(-)}_{j_nj_p}),&~\varepsilon_{j_p}\!<\!\varepsilon_{j_n},
\rule{0pt}{15pt}\end{array}\right.\tag{\theequation $\text{c}$}\label{Tr_str_exch_n_to_p:3}\\[1mm]
 B_{\wt j_p j_n}(\mathcal{T}^{(-)}_J) &= \bigl| t^{(J)}_{j_pj_n} v_{j_p}v_{j_n}\bigl|^2
\left\{\!\!\!
\begin{array}{ll}
(y^2_{j_n}-y^2_{j_p})Y^2(\varepsilon^{(-)}_{j_pj_n}),&~\varepsilon_{j_p}\!>\!\varepsilon_{j_n},\\
(y^2_{j_p}-y^2_{j_n})X^2(\varepsilon^{(-)}_{j_nj_p}),&~\varepsilon_{j_p}\!<\!\varepsilon_{j_n}.
\rule{0pt}{15pt}\end{array}\right.\tag{\theequation $\text{d}$}\label{Tr_str_exch_n_to_p:4}
\end{align*}
\end{subequations}
The corresponding reduced transition probabilities for the reverse $p\to n$ operator $\mathcal{T}^{(+)}_J$ are
\begin{subequations}
\label{Tr_str_exch_p_to_n}
\begin{align*}
B_{j_pj_n}(\mathcal{T}^{(+)}_J) &= \big|\bar t^{(J)}_{j_nj_p} u_{j_n}v_{j_p}\big|^2 (1-y^2_{j_p} - y^2_{j_n})X^2(\varepsilon^{(+)}_{j_pj_n}),\tag{\theequation $\text{a}$}\label{Tr_str_exch_p_to_n:1}\\[1mm]
B_{\wt j_p\wt j_n}(\mathcal{T}^{(+)}_J) &= \big|\bar t^{(J)}_{j_nj_p} v_{j_n}u_{j_p}\big|^2 (1-y^2_{j_p} - y^2_{j_n}) Y^2(\varepsilon^{(+)}_{j_pj_n}),\tag{\theequation $\text{b}$}\label{Tr_str_exch_p_to_n:2}\\[1mm]
B_{j_p\wt j_n}(\mathcal{T}^{(+)}_J) &= \bigl|\bar t^{(J)}_{j_nj_p} v_{j_n}v_{j_p}\bigl|^2
\left\{\!\!\!
\begin{array}{ll}
(y^2_{j_n}-y^2_{j_p})X^2(\varepsilon^{(-)}_{j_pj_n}),&~\varepsilon_{j_p}\!>\!\varepsilon_{j_n},\\
(y^2_{j_p}-y^2_{j_n})Y^2(\varepsilon^{(-)}_{j_nj_p}),&~\varepsilon_{j_p}\!<\!\varepsilon_{j_n},
\rule{0pt}{15pt}\end{array}\right.\tag{\theequation $\text{c}$}\label{Tr_str_exch_p_to_n:3}\\
B_{\wt  j_p j_n}(\mathcal{T}^{(+)}_J) &= \bigl|\bar t^{(J)}_{j_nj_p} u_{j_p}u_{j_n}\bigl|^2
\left\{\!\!\!
\begin{array}{ll}
(y^2_{j_n}-y^2_{j_p})Y^2(\varepsilon^{(-)}_{j_pj_n}),&~\varepsilon_{j_p}\!>\!\varepsilon_{j_n},\\
(y^2_{j_p}-y^2_{j_n})X^2(\varepsilon^{(-)}_{j_nj_p}),&~\varepsilon_{j_p}\!<\!\varepsilon_{j_n},
\rule{0pt}{15pt}\end{array}\right.\tag{\theequation $\text{d}$}\label{Tr_str_exch_p_to_n:4}
\end{align*}
\end{subequations}
\end{widetext}
where $\bar t^{(J)}_{j_nj_p} = (-1)^{j_p-j_n+J}t^{(J)}_{j_nj_p}$. If $\mathcal{T}^{(-)}_J=\big[\mathcal{T}^{(+)}_J\big]^\dag$, the reduced transition probabilities in Eqs.~\eqref{Tr_str_exch_n_to_p} and~\eqref{Tr_str_exch_p_to_n} satisfy the detailed balance relations
\begin{align}
B_{\wt j_1\wt j_2}(\mathcal{T}^{(\pm)}_J) =
\exp\,\Bigl(-\frac{\varepsilon^{(+)}_{j_1j_2}}{T}\Bigr) B_{j_1 j_2}(\mathcal{T}^{(\mp)}_J),\notag\\[-2mm]
\label{DBP_char_detailed}\\[-2mm]
B_{\wt j_1 j_2} (\mathcal{T}^{(\pm)}_J) =
\exp\,\Bigl(-\frac{\varepsilon^{(-)}_{j_1j_2}}{T}\Bigr)  B_{j_1\wt j_2}(\mathcal{T}^{(\mp)}_J).\notag
\end{align}

For a single-particle transition between levels $j_1$ and $j_2$ with a nonzero reduced matrix element ($t^{(J)}_{j_1j_2}\ne 0$), all four types of two-thermal-quasiparticle states~\eqref{Two_qp_states} can carry nonzero strength at $T\ne 0$ in the presence of pairing correlations. In the absence of pairing correlations (e.g., at $T>T_{\rm cr}$), only two of the four types of states can carry nonzero transition strength. For particle–hole configurations, the corresponding strengths are $B_{j_1 j_2}$ and $B_{\wt j_1\wt j_2}$; for hole–hole or particle–particle configurations, they are $B_{j_1\wt j_2}$ and $B_{\wt j_1 j_2}$.\,\footnote{In what follows, we refer to single-particle states below the Fermi surface as hole states and to those above it as particle states.} For charge exchange without pairing, one strength belongs to each direction. Thus, if a transition from the thermal vacuum to a given state is induced by the $\tau\to -\tau$ operator, the transition to its tilde-conjugate counterpart is possible only via the $-\tau\to\tau$ operator.

The transition strengths to two-thermal-quasiparticle states in Eqs.~\eqref{Tr_str_neut}, \eqref{Tr_str_exch_n_to_p}, and \eqref{Tr_str_exch_p_to_n} can be interpreted in terms of phonon addition and removal. In this interpretation, $Y^2(\omega)$ is the mean thermal occupation of a phonon mode of energy $\omega$. The probability of removing a phonon is proportional to $Y^2(\omega)$, whereas that of adding one is proportional to $1+Y^2(\omega)$.\,\footnote{\label{B_Pauli} For bosonic creation and annihilation operators, $b^\dag\ket{n}=\sqrt{n+1}\ket{n+1}$ and $b\ket{n}=\sqrt{n}\ket{n-1}$.} Thus, the response of the fermionic system to a one-body operator involves bosonic occupation factors. These factors relate the strengths of transitions to positive- and negative-energy eigenstates of the thermal Hamiltonian, which correspond to phonon addition and removal, respectively. In this sense, a hot fermionic system exhibits properties of a hot phonon system, with the Bose–Einstein and Fermi–Dirac distributions evaluated at the same temperature.

Let $S_{-}$ and $S_{+}$ denote the total strengths calculated in TQBCS for $n\to p$ and $p\to n$ transitions, respectively. For the Gamow–Teller operators $\text{GT}_\pm = \sum\limits_i {\bm\sigma}^i t_{\pm}^i$ and the Fermi operators $\text{F}_\pm = \sum\limits_i t_{\pm}^i$, these strengths satisfy the model-independent Ikeda sum rule~\cite{Ikeda_PhLett3} and its Fermi counterpart:
\begin{equation}
\label{Ikeda_SR}
S_{-} - S_{+} = \left\{
\begin{array}{ll}
3(N-Z) &~\text{for}~~\text{GT}_\pm,\\
N-Z &~\text{for}~~\text{F}_\pm.
\end{array}\right.
\end{equation}
For the Gamow–Teller operators, summing the strengths to all four types of two-thermal-quasiparticle states gives
\begin{multline}
\label{Ikeda_SR_tqp}
 S_{-} - S_{+} =\!\sum_{j_pj_n} \big[B_{j_pj_n}(\mathrm{GT_-}) {+} B_{\wt j_p\wt j_n}(\mathrm{GT_-}) \\
{+} B_{\wt j_pj_n}(\mathrm{GT_-}) {+} B_{j_p\wt j_n}(\mathrm{GT_-})\big]~ \\
- \sum_{j_pj_n} \big[B_{j_pj_n}(\mathrm{GT_+}) + B_{\wt j_p\wt j_n}(\mathrm{GT_+}) \\
+ B_{\wt j_pj_n}(\mathrm{GT_+}) + B_{j_p\wt j_n}(\mathrm{GT_+})\big]  =\\
=\sum_{j_pj_n} |t_{j_pj_n}|^2\big[(1-y^2_{j_p}-y^2_{j_n})(u^2_{j_p}v^2_{j_n}-v^2_{j_p}u^2_{j_n})~ +\\
+ (y^2_{j_n}-y^2_{j_p})(u^2_{j_p}u^2_{j_n}- v^2_{j_p}v^2_{j_n})\big]=\\
= \sum_{j_pj_n} |t_{j_pj_n}|^2 \big[(u^2_{j_n}y^2_{j_n}+v^2_{j_n}x^2_{j_n})-(u^2_{j_p}y^2_{j_p}+v^2_{j_p}x^2_{j_p})\big] \\ = 3(N-Z).
\end{multline}
The last equality uses the closure relation for a complete single-particle basis
\begin{equation}
\sum_{j_{p(n)}} \big |\rmatrixe{j_p}{{\bm\sigma} t_-}{j_n}\big|^2 = 3(2j_{n(p)}+1),
\end{equation}
together with the constraints on the average neutron and proton numbers in TQBCS (see Eq.~\eqref{lambda_eq}). The derivation for the Fermi operators is analogous and uses the closure relation
\begin{equation}
\sum_{j_{p(n)}} \big|\rmatrixe{j_p}{t_-}{j_n}\big|^2 = 2j_{n(p)}+1.
\end{equation}
\begin{figure*}[tbh!]
 \begin{centering}
\includegraphics[width=0.8\textwidth]{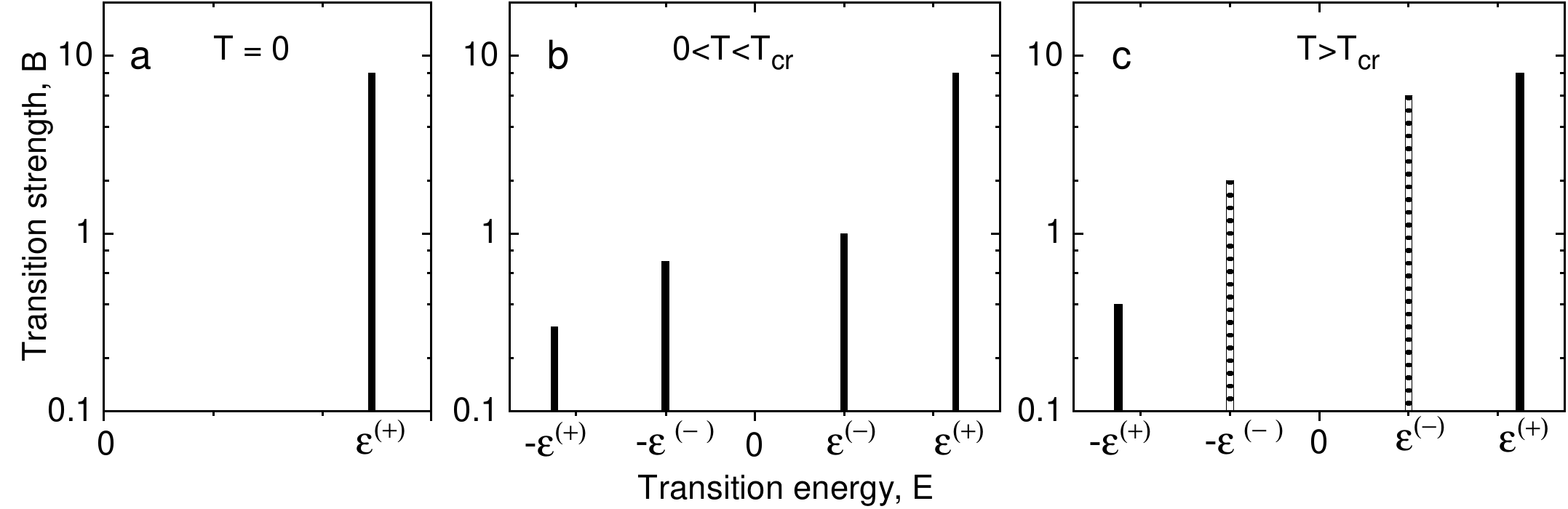}
\caption{Temperature dependence of the strength function for charge-neutral transitions to two-thermal-quasiparticle states~\eqref{Two_qp_states} with fixed $j_1$ and $j_2$. The system exhibits pairing correlations at $T=0$. The strength $B$ and transition energy $E$ are shown in arbitrary units. In panel ({\it c}), solid peaks denote transitions between a particle state and a hole state, and shaded peaks denote transitions between two hole states or between two particle states. The energy labels use the notation $\varepsilon^{(\pm)} =\varepsilon_{j_1}\pm\varepsilon_{j_2}$. See the text for details.\label{StrDistrNeut_Sketch}}
 \end{centering}
\end{figure*}

In the independent thermal quasiparticle approximation, the energies of the two-thermal-quasiparticle states~\eqref{Two_qp_states} and the corresponding reduced transition probabilities determine the strength function $S_{\mathcal{T}_J}(E,T)$ of the operator $\mathcal{T}_J$. For a charge-neutral operator, the transition energy equals the energy of the corresponding state (see Eq.~\eqref{Trans_neutr}). For a charge-exchange operator, the transition energy is shifted relative to the state energy by the effective threshold $\pm\Delta_{np}$ (see Eq.~\eqref{Trans_char}).

Figure~\ref{StrDistrNeut_Sketch} shows schematic charge-neutral strength distributions at three temperatures for the two-thermal-quasiparticle states~\eqref{Two_qp_states} with fixed $j_1$ and $j_2$. The system has pairing correlations in its ground state ($T=0$).

At $T=0$, the strength function~\eqref{S_A_ChN} has a single peak at $E=\varepsilon^{(+)}_{j_1j_2}$, corresponding to an $\uparrow$-transition [Fig.~\ref{StrDistrNeut_Sketch}(a)]. Its weight is the reduced probability (strength) given by Eq.~\eqref{Tr_str_neut:1} for creating two Bogoliubov quasiparticles with energies $\varepsilon_{j_1}$ and $\varepsilon_{j_2}$. Pairing correlations can unblock single-particle transitions between two hole states ($hh$ transitions) or between two particle states ($pp$ transitions) even at $T=0$.

As the temperature increases, transitions involving thermally excited quasiparticles become possible. For $0<T<T_{\rm cr}$, the strength function has four peaks whose positions are symmetric about zero energy [Fig.~\ref{StrDistrNeut_Sketch}(b)]. The peak at $E=-\varepsilon^{(+)}_{j_1j_2}$ corresponds to the annihilation of two thermally excited Bogoliubov quasiparticles, with the strength given by Eq.~\eqref{Tr_str_neut:2}. The low-energy peaks at $E=\pm\varepsilon^{(-)}_{j_1j_2}$ arise from scattering a thermally excited quasiparticle from one state to the other, with strengths given by Eqs.~\eqref{Tr_str_neut:3} and~\eqref{Tr_str_neut:4}. Each positive-energy $\uparrow$-transition has a reverse $\downarrow$-transition to the tilde-conjugate state at the opposite energy. Their strengths satisfy the detailed balance relations~\eqref{DBP_neut_detailed}.

Pairing correlations weaken as the temperature rises further, and only two of the four peaks remain for $T>T_{\rm cr}$ [Fig.~\ref{StrDistrNeut_Sketch}(c)]. For a particle–hole transition, the remaining peaks lie at $\pm\varepsilon^{(+)}_{j_1j_2}$; for transitions between two hole states or between two particle states, they lie at $\pm\varepsilon^{(-)}_{j_1j_2}$. Thus, for a system with ground-state pairing, the $pp$ and $hh$ strength evolves from a single peak at $\varepsilon^{(+)}_{j_1j_2}$ at $T=0$ to low-energy scattering peaks at $\pm\varepsilon^{(-)}_{j_1j_2}$ above $T_{\rm cr}$. If the ground state lacks pairing correlations, thermal effects alone unblock $pp$ and $hh$ transitions.

The charge-exchange strength functions show a similar temperature dependence. For a fixed pair of single-particle levels, the strength is distributed over the largest number of peaks for $0<T<T_{\rm cr}$. Heating also makes lower-energy $pp$ and $hh$ transitions possible, an effect that is crucial for calculating electron-capture rates in hot neutron-rich nuclei.

\begin{figure*}[tbh]
 \begin{centering}
\includegraphics[width=0.8\textwidth]{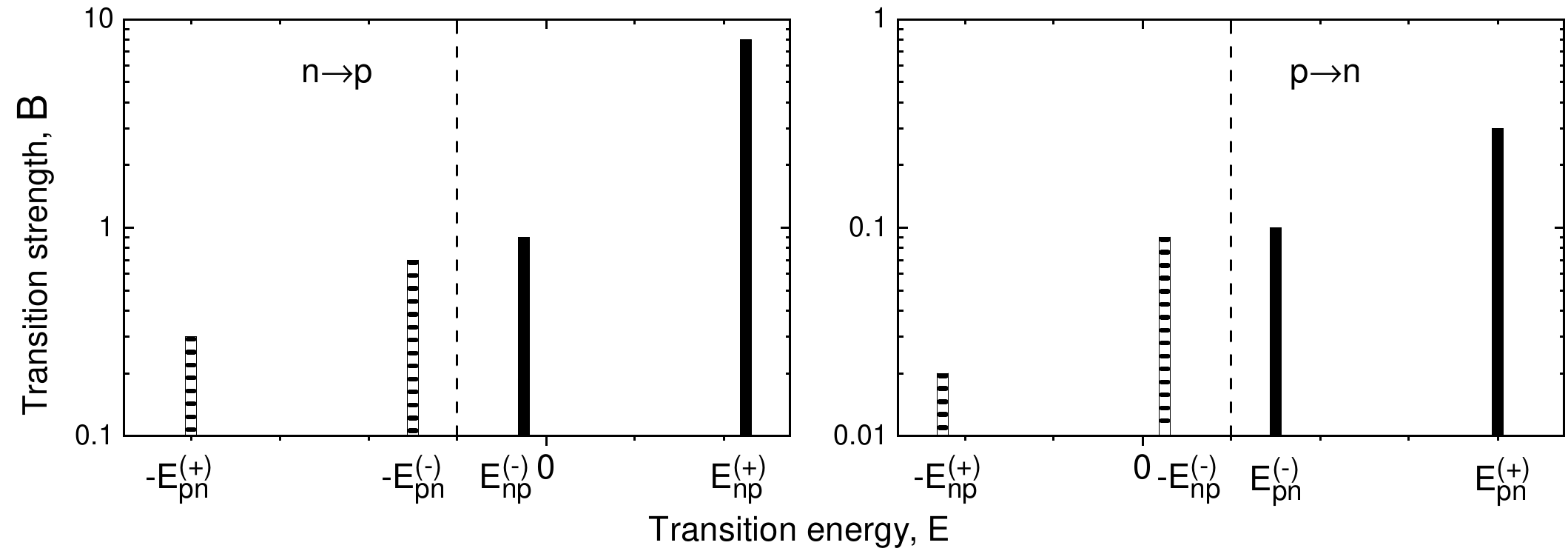}
\caption{Strength function for charge-exchange transitions to two-thermal-quasiparticle states~\eqref{Two_qp_states} in the range $0<T<T_{\rm cr}$, with fixed $j_p$ and $j_n$. The quasiparticle energies satisfy $\varepsilon_{j_p}>\varepsilon_{j_n}$. The strength $B$ and transition energy $E$ are shown in arbitrary units. Solid peaks denote transitions to states with positive thermal Hamiltonian eigenvalues $\varepsilon^{(+)}_{j_pj_n}$ and $\varepsilon^{(-)}_{j_pj_n}$, and shaded peaks denote transitions to their tilde-conjugate partners with negative eigenvalues. Dashed lines mark the effective thresholds $\Delta_{np}=\Delta\mu_{np} + \Delta M_{np}>0$ for $p\to n$ transitions and $-\Delta_{np}$ for $n\to p$ transitions. For the solid peaks, the transition energies are labeled $E^{(\pm)}_{pn} = \varepsilon^{(\pm)}_{j_pj_n} + \Delta_{np}$ and $E^{(\pm)}_{np} = \varepsilon^{(\pm)}_{j_pj_n} - \Delta_{np}$.\label{StrDistrExch_Sketch}}
  \end{centering}
\end{figure*}

The charge-neutral and charge-exchange strength functions differ in two respects. First, a charge-exchange transition energy is shifted by the effective threshold $\pm\Delta_{np}$ relative to the energy of the corresponding two-thermal-quasiparticle state (see Eq.~\eqref{Trans_char}).\,\footnote{Because of the effective threshold $\Delta_{np}$, transitions to nontilde states need not be $\uparrow$-transitions, and transitions to tilde states need not be $\downarrow$-transitions (see Eq.~\ref{Trans_char}).} In neutron-rich nuclei with $\mu_n > \mu_p$, this shift moves the $p\to n$ strength to higher energies and the $n\to p$ strength to lower energies. Figure~\ref{StrDistrExch_Sketch} shows both strength distributions schematically for a neutron-rich nucleus at $0<T<T_{\rm cr}$. Within each charge-exchange channel, the peak positions are asymmetric about zero energy. For Hermitian-conjugate charge-exchange operators, however, a peak at energy $E$ in the $p\to n$ strength function has a counterpart at $-E$ in the $n\to p$ strength function. The two transitions populate tilde-conjugate states.

Second, for $T>T_{\rm cr}$, a given pair of levels contributes one peak in each charge-exchange direction, compared with two peaks in the charge-neutral case (see the discussion following Eqs.~\eqref{DBP_char_detailed}).

The temperature dependence of the strength function in the TQBCS approximation has three main features:
\begin{enumerate}
\item Transitions involving thermally excited quasiparticles fragment the single-particle transition strength. For a fixed pair of levels, the strength is distributed over the largest number of peaks for $0<T<T_{\rm cr}$.
\item At $T\ne 0$, low-energy transitions and $\downarrow$-transitions (transitions with negative energy) become possible. These channels can contribute to reactions at incident energies below the threshold for a ground-state target.
\item Both thermal smearing of the Fermi surface and pairing correlations can unblock $pp$ and $hh$ transitions. Quasiparticle energy differences set the energies of the thermally unblocked transitions, whereas quasiparticle energy sums set those of the transitions unblocked by pairing. For charge-exchange transitions, the energies also include the shift $\pm\Delta_{np}$.
\end{enumerate}

\section{Charge-neutral phonons in hot nuclei\label{Ch.N.Ph}}

In the TQBCS approximation, the Hamiltonian~\eqref{H_TQBCS_Two_TQP} describes the elementary excitations as two-thermal-quasiparticle states~\eqref{Two_qp_states}. The next step in diagonalizing the thermal Hamiltonian is to include the coupling between these states generated by the residual particle–hole interaction. We first treat the charge-neutral sector.

Expressed in thermal quasiparticle operators, the multipole and spin-multipole operators~\eqref{LanMig_M&SM_def} of the residual interaction $H_{\rm {ch.n}}$~\eqref{H_ch.n} have the same structure as the single-particle transition operator~\eqref{T_AB_def}. The exchange symmetries of their reduced matrix elements,
$f^{(J;k)}_{j_1j_2} = (-1)^{j_1-j_2+J} f^{(J;k)}_{j_2j_1}$ and
$f^{(LJ;k)}_{j_1j_2} = (-1)^{j_1+j_2+J} f^{(LJ;k)}_{j_2j_1}$,
give the following compact form of Eqs.~\eqref{LanMig_M&SM_def}:
\begin{align}\label{M&SM_ch_neut}
\mathcal{M}^{(k)\dag}_{JM}(\tau) = & \hat J^{-1}{\sum_{j_1j_2}}^\tau
f_{j_1j_2}^{(J;k)}\Bigl\{A^{(+)\dag}_{JM}(j_1j_2)
  \notag\\&+ A^{(+)}_{\overline{JM}}(j_1j_2)  +B^{(+)}_{JM}(j_1j_2)\Bigr\},\notag\\[-2mm] \\[-2mm]
\mathcal{S}^{(k)\dag}_{LJM}(\tau) =  &\hat J^{-1}{\sum_{j_1j_2}}^\tau
f_{j_1j_2}^{(LJ;k)}\Bigl\{A^{(-)\dag}_{JM}(j_1j_2)
\notag\\ &- A^{(-)}_{\overline{JM}}(j_1j_2) +B^{(-)}_{JM}(j_1j_2)\Bigr\},\notag
\end{align}
where
\begin{align}
\label{AB_ch_neut}
A^{(\pm)\dag}_{JM}&(j_1j_2) =  \frac12 u^{(\pm)}_{j_1j_2}\Bigl(x_{j_1}x_{j_2} [\beta^\dag_{j_1}\beta^\dag_{j_2}]_{JM}\notag \\ &
\pm y_{j_1}y_{j_2} [\wt\beta^\dag_{\overline{\jmath_1}}\wt\beta^\dag_{\overline{\jmath_2}}]_{JM}\Bigr)
+iv^{(\mp)}_{j_1j_2}x_{j_1}y_{j_2}[\beta^\dag_{j_1}\wt\beta^\dag_{\overline{\jmath_2}}]_{JM},\notag\\
A^{(\pm)}_{\overline{JM}}&(j_1j_2)  =  (-1)^{J-M}\Bigl[A^{(\pm)\dag}_{J-M}(j_1j_2)\Bigr]^\dag,\notag\\[-2mm] \\[-2mm]
B^{(\pm)}_{JM}&(j_1j_2)  = -v^{(\mp)}_{j_1j_2}\bigr(x_{j_1}x_{j_2}[\beta^\dag_{j_1}\beta_{\overline{\jmath_2}}]_{JM} \notag\\ &
\pm y_{j_1}y_{j_2}[\wt\beta^\dag_{\overline{\jmath_1}}\wt\beta_{j_2}]_{JM}\bigr)+iu^{(\pm)}_{j_1j_2}\bigr(x_{j_1}y_{j_2}[\beta^\dag_{j_1}\wt\beta_{j_2}]_{JM} \notag\\ &
\pm y_{j_1}x_{j_2}[\wt\beta^\dag_{\overline{\jmath_1}}\beta_{\overline{\jmath_2}}]_{JM}\bigr)\notag
\end{align}
and the combinations of Bogoliubov transformation coefficients are
$u^{(\pm)}_{j_1j_2}=u_{j_1}v_{j_2}\pm v_{j_1}u_{j_2}$,
$v^{(\pm)}_{j_1j_2}=u_{j_1}u_{j_2}\pm v_{j_1}v_{j_2}$.
The thermal contribution $\thH_\textrm{ch.n}$ obtained from Eq.~\eqref{H_ch.n} therefore contains products of thermal quasiparticle pair operators, such as
$[\beta^\dag_{j_1}\beta^\dag_{j_2}]_{JM} [\beta^\dag_{j_3}\beta^\dag_{j_4}]_{JM}$,
$[\beta^\dag_{j_1}\beta^\dag_{j_2}]_{JM} [\wt\beta^\dag_{\overline{\jmath}_3}\wt\beta^\dag_{\overline{\jmath}_4}]^\dag_{JM}$,
$[\beta^\dag_{j_1}\beta^\dag_{j_2}]_{JM} [\beta^\dag_{j_3}\wt\beta^\dag_{\overline{\jmath }_4}]^\dag_{JM}$.
These terms enter the quasiboson Hamiltonian for the coupled two-thermal-quasiparticle modes.

We treat this coupling in a finite-temperature extension of the quasiparticle random-phase approximation (QRPA)~\cite{Ring&Schuck,Suhonen}, which approximately diagonalizes the thermal Hamiltonian
\begin{equation}
\mathcal{H}= \thH_{\rm BCS} + \thH_\textrm{ch.n}
\end{equation}
using the thermal phonon creation operators
\begin{multline}
\label{phonon_ch_neutral}
Q^\dag_{J M i}=\frac12\sum_\tau{\sum_{j_1j_2}}^\tau \Bigl (\psi^{Ji}_{j_1j_2}[\beta^\dag_{j_1}\beta^\dag_{j_2}]_{JM} \\
+\widetilde\psi^{J i}_{j_1j_2}[\widetilde\beta^\dag_{\overline{\jmath_1}}\widetilde\beta^\dag_{\overline{\jmath_2}}]_{JM}
+2i \eta^{J i}_{j_1j_2}[\beta^\dag_{j_1}\widetilde\beta^\dag_{\overline{\jmath_2}}]_{JM} \\
- \phi^{J i}_{j_1j_2}[\beta^\dag_{j_1}\beta^\dag_{j_2}]^\dag_{\overline{JM}}
- \widetilde\phi^{J i}_{j_1j_2}[\widetilde\beta^\dag_{\overline{\jmath_1}}\widetilde\beta^\dag_{\overline{\jmath_2}}]^\dag_{\overline{JM}} \\ +2i \xi^{J i}_{j_1j_2}[\beta^\dag_{j_1}\widetilde\beta^\dag_{\overline{\jmath_2}}]^\dag_{\overline{JM}}\Bigr).
\end{multline}
Hermitian and tilde conjugation of Eq.~\eqref{phonon_ch_neutral} give the remaining phonon operators $\wt Q^\dag_{J M i}$, $Q_{J M i}$, and $\wt Q_{J M i}$. The multipole and spin-multipole ($L=J$) components of the residual interaction contribute to phonons of normal parity ($\pi = (-1)^J$). Phonons of anomalous parity ($\pi = (-1)^{J+1}$) arise from the spin-multipole interaction with $L=J\pm1$.

We refer to this approach, in which the phonons of Eq.~\eqref{phonon_ch_neutral} are built from thermal quasiparticles, as the thermal quasiparticle random-phase approximation (TQRPA). The phonon vacuum $\ket{\psi_0(T)}$ serves as the thermal vacuum in TQRPA when it satisfies the thermal state condition~\eqref{ThSC_MatEl2}.

As in the QRPA for cold nuclei, we determine the phonon amplitudes $\psi, \phi$, etc., and the phonon energies in the quasiboson approximation. The creation and annihilation operators for pairs of thermal quasiparticles then satisfy the following approximate bosonic commutation relations\,\footnote{As at $T=0$, the quasiboson approximation assumes that the number of thermal quasiparticles in the phonon vacuum is small. This is the main assumption of TQRPA.}:
\begin{align}
&\big[[\beta^\dag_{j_1}\beta^\dag_{j_2}]^\dag_{JM}~,[\beta^\dag_{j_3}\beta^\dag_{j_4}]_{J'M'}\big]\approx
\delta_{JJ'}\delta_{MM'} \notag \\
&\times\bigl(\delta_{j_1\!j_3}\delta_{j_2\!j_4}+ (-1)^{j_1-j_2+J}\delta_{j_1\!j_4}\delta_{j_2\!j_3}\bigr),\notag\\
\label{QBA}\\[-2mm]
&\big[[\beta^\dag_{j_1}\widetilde\beta^\dag_{j_2}]^\dag_{JM}~, [\beta^\dag_{j_3}\widetilde\beta^\dag_{j_4}]_{J'M'}\big]\approx
\delta_{JJ'}\delta_{MM'} \delta_{j_1j_3}\delta_{j_2j_4},\notag
\end{align}
The relations for pairs of tilde quasiparticles follow by tilde conjugation, and the remaining independent commutators vanish in this approximation. Under these commutation rules, $\thH_{\rm BCS}$~\eqref{H_TQBCS_Two_TQP} and the part of $\thH_\textrm{ch.n}$ that couples two-thermal-quasiparticle states combine into a Hermitian quadratic form in the boson creation and annihilation operators. The resulting Hamiltonian can be brought to the diagonal form
\begin{equation}
\label{H_TQRPA_neut}
\mathcal{H}\approx \sum_{JMi} \omega_{Ji} (Q^\dag_{JMi} Q_{JMi} - \wt Q^\dag_{JMi} \wt Q_{JMi})
\end{equation}
by the linear transformation in Eq.~\eqref{phonon_ch_neutral}. For the transformation to be canonical, the phonon operators must satisfy bosonic commutation relations. For real amplitudes, the condition $[Q_{JMi},Q^\dag_{JMi'}]=\delta_{ii'}$ gives
\begin{multline}
\label{ort_1}
\frac12\sum_\tau{\sum_{j_1 j_2}}^\tau\Bigl\{
\bigl( \psi^{J i}_{j_1j_2}\psi^{J i'}_{j_1j_2} - \phi^{J i}_{j_1j_2}\phi^{J i'}_{j_1j_2} \bigr) \\
+\bigl( \widetilde\psi^{J i}_{j_1j_2}\widetilde\psi^{J i'}_{j_1j_2} -
\widetilde\phi^{J i}_{j_1j_2}\widetilde\phi^{J i'}_{j_1j_2}    \bigr)~
+\bigl( \eta^{J i}_{j_1j_2}\eta^{J i'}_{j_1j_2} - \xi^{J i}_{j_1j_2} \xi^{J i'}_{j_1j_2}\bigr) \\
+\bigl( \widetilde\eta^{J i}_{j_1j_2}\widetilde\eta^{J i'}_{j_1j_2}  - \widetilde\xi^{J i}_{j_1j_2}\widetilde\xi^{J i'}_{j_1j_2}\bigr)\Bigr\}= \delta_{ii'},
\end{multline}
where $\widetilde\eta^{J i}_{j_1j_2} = (-1)^{j_1-j_2+J}\eta^{J i}_{j_2j_1}$ and $\widetilde\xi^{J i}_{j_1j_2} = (-1)^{j_1-j_2+J}\xi^{J i}_{j_2j_1}$.\,\footnote{The other amplitudes acquire a phase factor $(-1)^{j_1-j_2+J}$ under interchange of $j_1$ and $j_2$: for example, $\psi^{J i}_{j_2j_1} =  (-1)^{j_1-j_2+J}\psi^{J i}_{j_1j_2}$.}
The remaining commutators, such as $[Q_{JMi},\wt Q^\dag_{JMi'}]=0$, give the additional constraints in Eqs.~(\ref{ort_2})–(\ref{ort_4}).
Together, these constraints give orthonormal one-phonon states:
\begin{align}
  \braket{Q_{JMi}|Q_{J'M'i'}}&=\delta_{JJ'}\delta_{MM'}\delta_{ii'},\notag\\[-2mm] \\[-2mm]\braket{Q_{JMi}|\wt Q_{J'M'i'}}&=0.\notag
\end{align}
They also give the inverse of the transformation in Eq.~\eqref{phonon_ch_neutral}:
\begin{align}
[\beta^\dag_{j_1}\beta^\dag_{j_2}]_{JM}&
=\sum_i \Bigl(\psi^{J i}_{j_1j_2} Q^\dag_{JMi} + \phi^{J i}_{j_1j_2} Q_{\overline{JM}i} \notag\\ & +
\wt\psi^{J i}_{j_1j_2}\wt Q^\dag_{\overline{JM}i} +\wt \phi^{J i}_{j_1j_2}\wt Q_{JMi}\Bigr)\,\,,\notag\\
[\wt\beta^\dag_{\overline{\jmath_1}}\wt\beta^\dag_{\overline{\jmath_2}}]_{JM}&
=\wt{[\beta^\dag_{j_1}\beta^\dag_{j_2}]}_{\overline{JM}},\notag\\[-2mm]
\label{inverce_neut}\\
[\beta^\dag_{j_1}\wt\beta^\dag_{\overline{\jmath_2}}]_{JM}&
=-i\sum_i \Bigl(\eta^{J i}_{j_1j_2} Q^\dag_{JMi} + \xi^{J i}_{j_1j_2} Q_{\overline{JM}i}  \notag\\ & +
\wt\eta^{J i}_{j_1j_2}\wt Q^\dag_{\overline{JM}i} +\wt \xi^{J i}_{j_1j_2}\wt Q_{JMi}\Bigr)\,\,,\notag\\
[\wt\beta^\dag_{\overline{\jmath_1}}\beta^\dag_{j_2}]_{JM} &
=-\wt{ [\beta^\dag_{j_1}\wt\beta^\dag_{\overline{\jmath_2}}]}_{\overline{JM}}\,.\notag
\end{align}
These relations give the one-phonon part of a single-particle operator.

The derivation so far follows the standard QRPA. At finite temperature, the diagonal Hamiltonian~\eqref{H_TQRPA_neut} is invariant under a canonical Bogoliubov transformation that mixes tilde and nontilde phonons:
\begin{align}
\label{Q_unitary_trans}
Q^\dag_{JMi}&\to X_i Q^\dag_{JMi} + Y_i\wt Q_{JMi},\notag \\[-2mm] \\[-2mm]\wt Q^\dag_{JMi}&\to X_i \wt Q^\dag_{JMi} + Y_i Q_{JMi},\notag
\end{align}
where $X^2_i-Y^2_i=1$. Diagonalization therefore leaves the phonon amplitudes and the vacuum undetermined up to the mixing in Eq.~\eqref{Q_unitary_trans}. The same freedom arose in defining the thermal quasiparticles.

We fix this remaining freedom by requiring the phonon vacuum $\ket{\psi_0(T)}$ to satisfy the thermal state condition~\eqref{ThSC_MatEl2}. First, we choose the operator $A$ in Eq.~\eqref{ThSC_MatEl2} to be $A=[\alpha^\dag_{j_1}\alpha^\dag_{j_2}]_{JM}$ with $j_{1,2}\in\tau$. We express it in the thermal quasiparticle basis and use the inverse transformation~\eqref{inverce_neut} to obtain its one-phonon terms:
\begin{multline}
  A = \sum_i\Bigl\{ \bigl(x_{j_1}x_{j_2}\psi^{Ji}_{j_1j_2} + y_{j_1}y_{j_2}\wt\phi^{Ji}_{j_1j_2}\bigr) Q^\dag_{JMi} \\
  + \bigl(x_{j_1}x_{j_2}\phi^{Ji}_{j_1j_2} + y_{j_1}y_{j_2}\wt\psi^{Ji}_{j_1j_2}\bigr) Q_{\overline{JM}i}  \\
  +  \bigl(x_{j_1}x_{j_2}\wt\psi^{Ji}_{j_1j_2} + y_{j_1}y_{j_2}\phi^{Ji}_{j_1j_2}\bigr) \wt Q^\dag_{\overline{JM}i} \\
  + \bigl(x_{j_1}x_{j_2}\wt\phi^{Ji}_{j_1j_2} + y_{j_1}y_{j_2}\psi^{Ji}_{j_1j_2}\bigr) \wt Q_{JMi}\Bigl\}.
\end{multline}
Inserting this expression into the thermal state condition~\eqref{ThSC_MatEl2} gives the following relations between the tilde ($\wt\psi,~\wt\phi$) and nontilde ($\psi,~\phi$) amplitudes:
\begin{equation}
\label{Ph_Ampl_rel1}
\binom{\wt\psi}{\wt\phi}^{Ji}_{j_1j_2} =
\frac{x_{j_1}x_{j_2}\mathrm{e}^{-\omega_{Ji}/2T}-y_{j_1}y_{j_2}}{x_{j_1}x_{j_2}-y_{j_1}y_{j_2}\mathrm{e}^{-\omega_{Ji}/2T}}
\binom{\phi}{\psi}^{Ji}_{j_1j_2}.
\end{equation}
The pair annihilation operator $A=[\alpha_{\overline{\jmath_1}}\alpha_{\overline{\jmath_2}}]_{JM}$ gives the same relations. Choosing $A=[\alpha^\dag_{j_1}\alpha_{\overline{\jmath_2}}]_{JM}$ or $A=[\alpha_{\overline{\jmath_1}}\alpha^\dag_{j_2}]_{JM}$ gives the relations between $\eta,~\xi$ and $\wt\eta,~\wt\xi$:
\begin{equation}
\label{Ph_Ampl_rel2}
\binom{\wt\eta}{\wt\xi}^{Ji}_{j_1j_2} =
\frac{x_{j_1}y_{j_2}\mathrm{e}^{-\omega_{Ji}/2T}-y_{j_1}x_{j_2}}{x_{j_1}y_{j_2}-y_{j_1}x_{j_2}\mathrm{e}^{-\omega_{Ji}/2T}}
\binom{\xi}{\eta}^{Ji}_{j_1j_2}.
\end{equation}
These relations fix the thermal mixing so that the phonon vacuum satisfies the thermal state condition in TQRPA.

We express the amplitudes that satisfy these relations in terms of the effective amplitudes $\Psi,~\Phi,~\Eta$, and $\Xi$:
\begin{align}
\binom{\Psi}{\Phi}^{Ji}_{j_1j_2} &
= \big[X_{Ji}x_{j_1}x_{j_2}-Y_{Ji}y_{j_1}y_{j_2}\big]^{-1}\binom{\psi}{\phi}^{Ji}_{j_1j_2}\notag\\
&=\big[Y_{Ji}x_{j_1}x_{j_2}-X_{Ji}y_{j_1}y_{j_2}\big]^{-1}\binom{\wt\phi}{\wt\psi}^{Ji}_{j_1j_2},\notag\\[-0mm]
\label{red_ampl}\\[-2mm]
\binom{\Eta}{\Xi}^{Ji}_{j_1j_2}  &
= \big[X_{Ji}x_{j_1}y_{j_2}-Y_{Ji}y_{j_1}x_{j_2}\big]^{-1}\binom{\eta}{\xi}^{Ji}_{j_1j_2}\notag\\
&=\big[Y_{Ji}x_{j_1}y_{j_2}-X_{Ji}y_{j_1}x_{j_2}\big]^{-1}\binom{\wt\xi}{\wt\eta}^{Ji}_{j_1j_2},\notag
\end{align}
where the temperature-dependent factors $X_{Ji}$ and $Y_{Ji}$ are determined by the Bose–Einstein occupation number for positive phonon energies:
\begin{equation}
 Y_{Ji} =(\ex^{\omega_{Ji}/T}-1)^{-1/2},~~~X_{Ji}=(1+Y^2_{Ji})^{1/2}.
 \end{equation}
Imposing the thermal state condition~\eqref{ThSC_MatEl2} thus yields phonon amplitudes that depend on both Fermi–Dirac and Bose–Einstein occupation factors. Each pair of amplitudes, $\psi$ and $\wt\phi$, $\wt\psi$ and $\phi$, $\eta$ and $\wt\xi$, or $\wt\eta$ and $\xi$, shares one effective amplitude ($\Psi$, $\Phi$, $\Eta$, or $\Xi$, respectively).

Under interchange of $j_1$ and $j_2$, the effective amplitudes satisfy
\begin{align}
\label{red_ampl_symm}
 \binom{\Psi}{\Phi}^{Ji}_{j_2j_1} &= (-1)^{j_1-j_2+J}\binom{\Psi}{\Phi}^{Ji}_{j_1j_2},\notag \\[0mm] \\[-2mm]
 \Eta^{Ji}_{j_2j_1} &= (-1)^{j_1+j_2+J} \Xi^{Ji}_{j_1j_2}.\notag
\end{align}
In terms of these amplitudes, the orthonormality condition~\eqref{ort_1} reads
\begin{multline}
\label{Norm_red_ampl_ChN}
\frac12 \sum_\tau{\sum_{j_1j_2}}^\tau \Bigl\{\bigl(\Psi^{Ji}_{j_1j_2}\Psi^{Ji'}_{j_1j_2}-\Phi^{Ji}_{j_1j_2}\Phi^{Ji'}_{j_1j_2}\bigr)(1-y^2_{j_1}-y^2_{j_2})\\
+\bigr(\Eta^{Ji}_{j_1j_2}\Eta^{Ji'}_{j_1j_2}-\Xi^{Ji}_{j_1j_2} \Xi^{Ji'}_{j_1j_2}\bigr) (y^2_{j_2}-y^2_{j_1})\Bigr\} =\delta_{ii'}.
\end{multline}

This agrees with the phonon amplitude normalization in thermal RPA~\cite{Alasia_PRC42} and in thermal Green’s function methods~\cite{Dussel_PRC46}. In Refs.~\cite{Alasia_PRC42,Dussel_PRC46}, the phonon operators are built from Bogoliubov quasiparticles. Comparing Eq.~\eqref{Norm_red_ampl_ChN} with the normalization in those references identifies $\Psi^{Ji}_{j_1j_2}$ and $\Phi^{Ji}_{j_1j_2}$ as the forward and backward amplitudes, respectively, and $\Eta^{Ji}_{j_1j_2}$ and $\Xi^{Ji}_{j_1j_2}$ as scattering amplitudes that arise from thermal smearing of the nuclear Fermi surface.

To obtain the diagonal form~\eqref{H_TQRPA_neut}, we apply the equation of motion~\eqref{EqMotion_sym} with the pair creation and annihilation operators as $\delta O$ and the TQBCS vacuum $\ket{\varphi_0(T)}$ as the reference state. Evaluating the commutators in the quasiboson approximation~\eqref{QBA} gives a homogeneous linear system for the effective amplitudes~\eqref{red_ampl}. For phonons of normal parity, the TQRPA equations are
\begin{widetext}
\begin{align}
  \varepsilon^{(+)}_{j_1j_2} G^{Ji}_{j_1j_2} &- \hat J^{-2}u^{(+)}_{j_1j_2}\sum_{k=1}^N f^{(J;k)}_{j_1j_2}
\Bigl(\sum_{\rho=\pm1}\chi^{(m;k)}_{\rho} D^{(k)}_{Ji}(\rho\tau)\Bigr) = \omega_{Ji}W^{Ji}_{j_1j_2},\notag\\[-1mm]
  \varepsilon^{(+)}_{j_1j_2} W^{Ji}_{j_1j_2} & - \hat J^{-2}u^{(-)}_{j_1j_2}\sum_{k=1}^N f^{(JJ;k)}_{j_1j_2}
\Bigl(\sum_{\rho=\pm1}\chi^{(s;k)}_{\rho} D^{(k)}_{JJi}(\rho\tau)\Bigr) = \omega_{Ji}G^{Ji}_{j_1j_2},\notag\\[-3mm]
\label{TQRPA_norm}\\[-3mm]
   \varepsilon^{(-)}_{j_1j_2} T^{Ji}_{j_1j_2} &- \hat J^{-2}v^{(-)}_{j_1j_2}\sum_{k=1}^N f^{(J;k)}_{j_1j_2}
\Bigl(\sum_{\rho=\pm1}\chi^{(m;k)}_{\rho} D^{(k)}_{Ji}(\rho\tau)\Bigr) = \omega_{Ji}S^{Ji}_{j_1j_2},\notag\\[-1mm]
  \varepsilon^{(-)}_{j_1j_2} S^{Ji}_{j_1j_2} & -\hat J^{-2}v^{(+)}_{j_1j_2}\sum_{k=1}^N f^{(JJ;k)}_{j_1j_2}
\Bigl(\sum_{\rho=\pm1}\chi^{(s;k)}_{\rho} D^{(k)}_{JJi}(\rho\tau)\Bigr) = \omega_{Ji}T^{Ji}_{j_1j_2}.\notag
\end{align}
For phonons of anomalous parity, the TQRPA equations are~\cite{Dzhioev_PRC94}
\begin{align}
  \varepsilon^{(+)}_{j_1j_2} G^{Ji}_{j_1j_2} &= \omega_{Ji}W^{Ji}_{j_1j_2},\notag\\
  \varepsilon^{(+)}_{j_1j_2} W^{Ji}_{j_1j_2} & - \hat J^{-2}u^{(-)}_{j_1j_2}\sum_{k=1}^N\sum_{L=J\pm1} f^{(LJ;k)}_{j_1j_2}
\Bigl(\sum_{\rho=\pm1}\chi^{(s;k)}_{\rho}D^{(k)}_{LJi}(\rho\tau)\Bigr) = \omega_{Ji}G^{Ji}_{j_1j_2},\notag\\
\varepsilon^{(-)}_{j_1j_2} T^{Ji}_{j_1j_2} &= \omega_{Ji}S^{Ji}_{j_1j_2},\notag\\[-1mm]
\label{TQRPA_anom}\\[-1mm]
  \varepsilon^{(-)}_{j_1j_2} S^{Ji}_{j_1j_2} & - \hat J^{-2}v^{(+)}_{j_1j_2}\sum_{k=1}^N\sum_{L=J\pm1} f^{(LJ;k)}_{j_1j_2}
\Bigl(\sum_{\rho=\pm1}\chi^{(s;k)}_{\rho}D^{(k)}_{LJi}(\rho\tau)\Bigr) = \omega_{Ji}T^{Ji}_{j_1j_2}.\notag
\end{align}
\end{widetext}
These equations use the following weighted sums of the effective amplitudes:
\begin{align}
D^{(k)}_{Ji}(\tau) &= {\sum_{j_1j_2}}^\tau f^{(J;k)}_{j_1j_2}\Bigl\{u^{(+)}_{j_1j_2}(1-y_{j_1}^2 - y_{j_2}^2)G^{Ji}_{j_1j_2} \notag \\ &+ v^{(-)}_{j_1j_2}(y_{j_2}^2 - y_{j_1}^2)T^{Ji}_{j_1j_2}\Bigr\},\notag\\[-2mm]
\label{D_ch.n}\\
D^{(k)}_{LJi}(\tau) &= {\sum_{j_1j_2}}^\tau f^{(LJ;k)}_{j_1j_2}\Bigl\{u^{(-)}_{j_1j_2}(1-y_{j_1}^2 - y_{j_2}^2)W^{Ji}_{j_1j_2}  \notag \\ & + v^{(+)}_{j_1j_2}(y_{j_2}^2 - y_{j_1}^2)S^{Ji}_{j_1j_2}\Bigr\},\notag
 \end{align}
where
\begin{alignat}{2}
 G^{Ji}_{j_1j_2}&=\Psi^{Ji}_{j_1j_2}+\Phi^{Ji}_{j_1j_2}, & \quad W^{Ji}_{j_1j_2} & =\Psi^{Ji}_{j_1j_2}-\Phi^{Ji}_{j_1j_2},\notag\\[-0mm]
\\[-1mm]
 T^{Ji}_{j_1j_2}&=\Eta^{Ji}_{j_1j_2}+\Xi^{Ji}_{j_1j_2},  & \quad S^{Ji}_{j_1j_2} & =\Eta^{Ji}_{j_1j_2}-\Xi^{Ji}_{j_1j_2}.\notag
\end{alignat}

The TQRPA equations define eigenvalue problems with matrices of dimension twice the number of two-thermal-quasiparticle states. As shown in Appendix~\ref{secular_Ch.N},
the separable residual interaction reduces the problem to $4N$ homogeneous linear equations for $D^{(k)}_{Ji}(\tau)$ and $D^{(k)}_{LJi}(\tau)$, with $\tau=n,\,p$ [Eqs.~(\ref{Eq_for_normal}) and~(\ref{Eq_for_anomal})]. Requiring a nontrivial solution yields the secular equation for the temperature-dependent phonon energies $\omega_{Ji}$ [Eqs.~(\ref{secular_normal}) and~(\ref{secular_anomal})]. For each root $\omega_{Ji}$, the functions $D^{(k)}_{Ji}(\tau)$ and $D^{(k)}_{LJi}(\tau)$ are determined up to a common factor. Substituting them into Eqs.~(\ref{TQRPA_norm}) and~(\ref{TQRPA_anom}) gives the effective amplitudes~\eqref{red_ampl}, which are then normalized by Eq.~\eqref{Norm_red_ampl_ChN}.

To obtain transitions from the thermal vacuum to one-phonon states, we use Eqs.~\eqref{T_AB_def} and~\eqref{inverce_neut} to write the pair terms of the single-particle tensor operator $\mathcal{T}_{JM}$ in the phonon basis:
\begin{multline}
\label{T_JM_phonon_n}
\mathcal{T}_{JM}={\hat J}^{-1}\!\sum_i\!X_{Ji} \\\times\Big\{\big[\Gamma^{(+)}_{Ji}(\mathcal{T}_J)+\Gamma^{(-)}_{Ji}(\mathcal{T}_J)\big] \big(Q^\dag_{JMi}+\ex^{-\omega_{Ji}/2T}\wt Q_{JMi}\big)~\\
+\big[\Gamma^{(+)}_{Ji}(\mathcal{T}_J)-\Gamma^{(-)}_{Ji}(\mathcal{T}_J)\big]\big(Q_{\overline{JM}i}+\ex^{-\omega_{Ji}/2T}\wt Q^\dag_{\overline{JM}i}\big)\Big\}\\
+{\hat J}^{-1}\sum_\tau{\sum_{j_1j_2}}^\tau t_{j_1j_2}^{(J)}\Bigl\{B_{JM}(j_1j_2) +B^*_{JM}(j_1j_2)\Bigr\},
\end{multline}
where\,\footnote{\label{M&SM_prop}The exchange symmetries in Eq.~\eqref{red_ampl_symm} imply that $\mathcal{T}^\dag_{JM}=(-1)^{J-M}\mathcal{T}_{J-M}$ (hence $t^{(J)}_{j_2j_1}=(-1)^{j_1-j_2+J}t^{(J)}_{j_1j_2}$) gives $\Gamma^{(-)}_i(\mathcal{T}_J)=0$. The condition $\mathcal{T}^\dag_{JM}=-(-1)^{J-M}\mathcal{T}_{J-M}$ (hence $t^{(J)}_{j_2j_1}=(-1)^{j_1+j_2+J}t^{(J)}_{j_1j_2}$) instead gives $\Gamma^{(+)}_i(\mathcal{T}_J)=0$.}
\begin{align}
  \Gamma^{(+)}_{Ji}(\mathcal{T}_J) =& \frac12 \sum_\tau{\sum_{j_1j_2}}^\tau t^{(J)}_{j_1j_2} \Big\{(1-y_{j_1}^2-y_{j_2}^2)u^{(+)}_{j_1j_2}G^{Ji}_{j_1j_2}\notag \\ &+(y_{j_2}^2-y_{j_1}^2)v^{(-)}_{j_1j_2}T^{Ji}_{j_1j_2}\Big\},\notag\\[-1mm]
\\[-1mm]
 \Gamma^{(-)}_{Ji}(\mathcal{T}_J) =& \frac12 \sum_\tau{\sum_{j_1j_2}}^\tau t^{(J)}_{j_1j_2} \Big\{(1-y_{j_1}^2-y_{j_2}^2)u^{(-)}_{j_1j_2}W^{Ji}_{j_1j_2} \notag\\ &+(y_{j_2}^2-y_{j_1}^2)v^{(+)}_{j_1j_2}S^{Ji}_{j_1j_2}\Big\}.\notag
\end{align}
The temperature-dependent coefficients $\Gamma^{(\pm)}_{Ji}(\mathcal{T}_J)$ determine the reduced amplitudes for transitions from the thermal vacuum to one-phonon states:
\begin{align}
&\rmatrixe{Q_{Ji}}{\mathcal{T}_J}{\psi_0(T)} =  X_{Ji}\big[\Gamma^{(+)}_{Ji}(\mathcal{T}_J)+\Gamma^{(-)}_i(\mathcal{T}_J)\big],\notag\\[-1mm]
\label{Ampl_TQRPA_ch.n}
\\[-1mm]
&\rmatrixe{\wt Q_{Ji}}{\mathcal{T}_J}{\psi_0(T)} = Y_{Ji}\big[\Gamma^{(+)}_{Ji}(\mathcal{T}_J)-\Gamma^{(-)}_i(\mathcal{T}_J)\big].\notag
\end{align}
Squaring these amplitudes gives the reduced transition strengths
\begin{align}
B_{Ji}(\mathcal{T}_J)&=|\rmatrixe{Q_{Ji}}{\mathcal{T}_J}{\psi_0(T)}|^2 \notag \\ & = X^2_{Ji}|\Gamma^{(+)}_{Ji}(\mathcal{T}_J)+\Gamma^{(-)}_{Ji}(\mathcal{T}_J)|^2,\notag\\[-1mm]
\label{B_TQRPA_ch.n}\\[-1mm]
\wt B_{Ji}(\mathcal{T}_J)&=|\rmatrixe{\wt Q_{Ji}}{\mathcal{T}_J}{\psi_0(T)}|^2\notag \\ & =Y^2_{Ji}|\Gamma^{(+)}_{Ji}(\mathcal{T}_J)-\Gamma^{(-)}_{Ji}(\mathcal{T}_J)|^2.\notag
\end{align}
For operators satisfying $\mathcal{T}^\dag_{JM}=\pm(-1)^{J-M}\mathcal{T}_{J-M}$ (see footnote~\ref{M&SM_prop}), the strengths to tilde-conjugate one-phonon states satisfy
\begin{equation}
\label{DB_TQRPA_ch.n}
  \wt B_{Ji}(\mathcal{T}_J) = \ex^{-\omega_{Ji}/T} B_{Ji}(\mathcal{T}_J).
\end{equation}
The corresponding transition energies are
\begin{equation}\label{E_TQRPA_ch.n}
  E_{Ji} = \omega_{Ji},~~\wt  E_{Ji} = -\omega_{Ji},
\end{equation}
so the reduced amplitudes~\eqref{Ampl_TQRPA_ch.n} and strengths~\eqref{B_TQRPA_ch.n} determine the charge-neutral spectral densities~\eqref{S_AB_ChN_TFD} and strength functions~\eqref{S_A_ChN} in TQRPA. The thermal state condition~\eqref{ThSC_MatEl2}, satisfied by the TQRPA vacuum, ensures detailed balance~\eqref{SpF_ch.n_DB} for these quantities.

The thermal phonon operators can also be obtained by a thermal transformation analogous to Eq.~\eqref{Thermal_tr} for the quasiparticles:
\begin{align}\label{Q_to_q}
  Q^\dag_{JMi} &= X_{Ji} q^\dag_{JMi} - Y_{Ji}\wt q_{JMi},\notag \\[-2mm] \\[-2mm] \wt Q^\dag_{JMi} &= X_{Ji}\wt q^\dag_{JMi} - Y_{Ji} q_{JMi},\notag
\end{align}
where the $q$-phonon operators are obtained by setting $X_{Ji}=1,~Y_{Ji}=0$ in the amplitude definitions~\eqref{red_ampl}. The one-phonon part of the thermal Hamiltonian is diagonal in both the $q$-phonon basis and the thermal phonon basis:
\begin{align}
\thH_{\rm TQRPA} =& \sum_{JMi}\omega_{Ji}\big(Q^\dag_{JMi}Q_{JMi} - \wt Q^\dag_{JMi}\wt Q_{JMi}\big)\notag\\
&= \sum_{JMi}\omega_{Ji}\big(q^\dag_{JMi}q_{JMi} - \wt q^\dag_{JMi}\wt q_{JMi}\big).
\end{align}
The relation between the $q$-phonon vacuum $\ket{\psi_0}$ and the thermal vacuum $\ket{\psi_0(T)}$ is analogous to Eq.~\eqref{TBCS_vacuum}~\cite{Ojima_AnPhys137}. The standard construction~\cite{Suhonen} also allows us to express the TQRPA vacuum in terms of the TQBCS vacuum and verify its tilde invariance.

In Refs.~\cite{Vdovin_Izv58_ru,Vdovin_PhAN58_ru,Kosov_MPLA9,Storozhenko_PRC69}, the $q$-phonons were treated as thermal phonons and their vacuum as the thermal vacuum. In this treatment, the bosonic occupation factors are absent, and the transition strength to negative-energy tilde states vanishes:
\begin{align}
b_{Ji}(\mathcal{T}_J)&=|\rmatrixe{q_{Ji}}{\mathcal{T}_J}{\psi_0}|^2 =
|\Gamma^{(+)}_{Ji}(\mathcal{T}_J)+\Gamma^{(-)}_{Ji}(\mathcal{T}_J)|^2,\notag\\[0mm]
\label{B_TQRPA_b}\\[-2mm]
\wt b_{Ji}(\mathcal{T}_J)&=|\rmatrixe{\wt q_{Ji}}{\mathcal{T}_J}{\psi_0}|^2 =0,\notag
\end{align}
which violates detailed balance at finite temperature. Consequently, this approximation omits deexcitation transitions in which the hot nucleus releases energy. Refs.~\cite{Vdovin_Izv58_ru,Vdovin_PhAN58_ru,Kosov_MPLA9,Storozhenko_PRC69} did not address this issue.

In the $q$-phonon description, transitions from the vacuum are excitations, as for a nucleus in its ground state. We therefore call $q$-phonons “cold” and view the thermal transformation~\eqref{Q_to_q} as “heating.” The resulting thermal vacuum contains thermally excited $q$-phonons:
\begin{equation}
\label{q_number}
  \braket{\psi_0(T)|q^\dag_{JMi}q_{JMi}|\psi_0(T)}=Y^2_{Ji}.
\end{equation}
By Eqs.~\eqref{B_TQRPA_ch.n}, the strength for removing a $q$-phonon is proportional to $Y^2_{Ji}$, and that for adding a $q$-phonon is proportional to $X^2_{Ji} = 1+Y^2_{Ji}$ (see footnote~\ref{B_Pauli}).

In Ref.~\cite{Dzhioev_IJMPhE18}, we used the QPM Hamiltonian with a multipole residual interaction to examine how a real or complex thermal transformation~\eqref{Thermal_tr} affects the TQRPA equations. The secular equation for the phonon energies was independent of this choice, but the phonon structure depended on it. Recovering both the two-thermal-quasiparticle excitations and the TQBCS vacuum from their TQRPA counterparts in the limit $H_{\rm res}\to 0$ required the complex transformation.

\section{Fragmentation of charge-neutral phonons in hot nuclei\label{Chapter_Fragment}}

At zero temperature, the random-phase approximation (RPA) describes the energies and excitation strengths of giant resonances and the properties of low-lying collective states. The one-phonon approximation treats phonons as noninteracting and cannot reproduce all excitation properties, including transition probabilities between low-lying vibrational states, giant resonance widths, and photoabsorption cross sections. Microscopic models account for these properties, in part or in full, by adding more complex configurations to the excited-state wave functions. The part of the residual interaction omitted in the RPA couples these configurations to simpler ones. The quasiparticle–phonon nuclear model (QPM) implements this approach by coupling Bogoliubov quasiparticles and RPA phonons~\cite{Vdovin_PEPAN14,Voronov_PEPAN14,Vdovin_PEPAN16,Soloviev1989_ru}. It describes excitation properties governed by configurations with few quasiparticles: one- and two-phonon configurations in even–even nuclei and one-quasiparticle and quasiparticle-plus-phonon configurations in odd nuclei. Coupling these configurations to more complex ones fragments their strength over many states. The large widths of giant resonances and deep hole states are examples of this fragmentation~\cite{Soloviev_NPA288,Gales_PhysRep166}.

The superoperator approach extends BCS and QRPA to hot nuclei while preserving the structure of the physical Hamiltonian in the thermal Hamiltonian. This allows us to go beyond the one-phonon approximation at $T \ne 0$ by including two-phonon components in the excited-state wave functions, as in the conventional QPM. The first study of this extension appeared in 1994~\cite{Kosov_MPLA9}. Its results were subsequently used to calculate the temperature dependence of the giant dipole resonance width~\cite{Vdovin_NPA722,Storozhenko_PRC69}. Those studies followed Refs.~\cite{Vdovin_Izv58_ru,Vdovin_PhAN58_ru} in treating the $q$-phonons and their vacuum as the thermal phonons and thermal vacuum. As shown in the previous section, this vacuum does not satisfy the thermal state condition~\eqref{ThSC_general}, so detailed balance is violated both at the one-phonon level and after phonon coupling is included. To account for the thermal vacuum beyond the one-phonon approximation, the treatment of Ref.~\cite{Kosov_MPLA9} was revisited in Refs.~\cite{Dzhioev_IJMPhE18,Dzhioev_PhPN41,Dzhioev_PepanLett18_ru} using an enlarged trial wave function. As shown below, the additional components are essential for satisfying the thermal state condition.


In the QPM, a separable residual interaction keeps calculations tractable as more complex configurations are included~\cite{Voronov_PEPAN14,Vdovin_PEPAN16,Soloviev1989_ru}. A separable Landau–Migdal interaction allows the same scheme to be used beyond the RPA and offers a route to self-consistent calculations across many nuclei. To simplify the derivation, we use a QPM Hamiltonian with only a multipole residual interaction in the charge-neutral channel. The same scheme extends to more general separable interactions.

With only the multipole interaction and $N=1$, the secular equation~\eqref{secular_normal} for the one-phonon energy $\omega_{Ji}$ in the normal-parity sector follows by setting a determinant of order two to zero:
\begin{multline}
\label{secular_mult_only}
\big[\mathcal{X}^{(J)}_{mm;p}(\omega) + \mathcal{X}^{(J)}_{mm;n}(\omega)\big]\big(\chi^{(J)}_0+\chi^{(J)}_1\big) \\ - 4 \chi^{(J)}_0\chi^{(J)}_1 \mathcal{X}^{(J)}_{mm;p}(\omega) \mathcal{X}^{(J)}_{mm;n}(\omega)=1,
\end{multline}
where the functions $\mathcal{X}^{(J)}_{mm;\tau}(\omega)$ are defined in Eq.~\eqref{MatEl_normal}. Ignatyuk first derived an equation of this form for separable residual interactions using temperature-dependent Green’s functions~\cite{Ignatyuk_YAF21_ru}. Later studies obtained it within thermal RPA (see, e.g., Refs.~\cite{Sommerman_AnnPhys151,Fedotkin_PLB121,Civitarese_AnnPhys156}). Reference~\cite{Vdovin_PhAN58_ru} obtained Eq.~\eqref{secular_mult_only} as a special case of a more general equation that includes both particle–hole and particle–particle multipole interactions. Reference~\cite{Dzhioev_IJMPhE18} first derived Eq.~\eqref{secular_mult_only} using the complex thermal transformation~\eqref{Thermal_tr}. The phonon amplitudes $\psi$, $\varphi$, and the other components given there yield the following effective amplitudes:
\begin{align}
\binom{\Psi}{\Phi}^{Ji}_{j_1j_2} = \frac{1}{\sqrt{\mathcal N^{Ji}_\tau}}\frac{f^{(J)}_{j_1j_2}u^{(+)}_{j_1j_2}}{\varepsilon^{(+)}_{j_1j_2}\mp\omega_{Ji}},
   \notag\\[-2mm] \\[-2mm]
\binom{\Eta}{\Xi}^{Ji}_{j_1j_2}  = \frac{1}{\sqrt{\mathcal N^{Ji}_\tau}}\frac{f^{(J)}_{j_1j_2}v^{(-)}_{j_1j_2}}{\varepsilon^{(-)}_{j_1j_2}\mp\omega_{Ji}}.\notag
\end{align}
The temperature dependence of the effective amplitudes enters through the $T$-dependent quasiparticle and phonon energies and the normalization factors $\mathcal N^{Ji}_\tau$. The analytical form of these factors is given in Ref.~\cite[Eq.~(55)]{Dzhioev_IJMPhE18}. The effective amplitudes agree with those derived using thermal Green’s functions in Ref.~\cite{Dussel_PRC46}.

After diagonalizing the part of the QPM thermal Hamiltonian that is quadratic in the creation and annihilation operators for quasiparticle pairs, we write the Hamiltonian as\,\footnote{The approximate equality in Eq.~\eqref{thH_RPA_qph} reflects the omission of thermal quasiparticle terms of the form $\beta^\dag\beta\beta^\dag\beta$. As at $T=0$, these terms are quartic in the phonon operators. The cubic term $\thH_{\rm qph}\sim Q^\dag Q^\dag Q$ is the leading correction to the Hamiltonian of noninteracting thermal phonons.}
\begin{equation}
\label{thH_RPA_qph}
\thH\approx \sum_{JMi}\omega_{Ji} (Q^\dag_{JMi}Q_{JMi}-\wt Q^\dag_{JMi}\wt Q_{JMi}) + \thH_{\rm qph}.
\end{equation}
The term $\thH_{\rm qph}$ couples thermal quasiparticles to phonons. To obtain it, we write the pair terms of the multipole operator $\mathcal{M}^\dag_{JM}(\tau)$ in the phonon basis:
\begin{multline}
\label{Mult_op_through_phonon}
\mathcal{M}^\dag_{JM}(\tau) =\frac{1}{2}\hat J^{-1}\sum_i D_{Ji}(\tau) \Bigl\{X_{Ji}\bigl(Q^\dag_{JMi}  +
Q_{\overline{JM}i}\bigr) \\ + Y_{Ji}\bigl(\wt Q^\dag_{\overline{JM}i}+ \wt Q_{JMi}\bigr)\Bigr\}
+ \hat J^{-1}{\sum_{j_1j_2}}^\tau f^{(J)}_{j_1 j_2} B^{(+)}_{JM}(j_1j_2).
\end{multline}
Substituting this expression into the thermal Hamiltonian gives
\begin{multline}
\label{qph}
\thH_{\rm qph}
= -\frac12\sum_{JMi}\sum_\tau{\sum_{j_1j_2}}^\tau\frac{f^{(J)}_{j_1j_2}}{\sqrt{\mathcal{N}^{Ji}_\tau}}
\Big[ \big\{X_{Ji}\big(Q^\dag_{\overline{JM}i}+Q_{JMi}) \\ + Y_{Ji}\big(\wt Q^\dag_{JMi}+\wt Q_{\overline{JM}i})\big\}B^{(+)}_{JM}(j_1j_2)+(\mathrm{h.\,c.}) - (\mathrm{t.\,c.})\Big],
\end{multline}
where $(\mathrm{h.\,c.})$ and $(\mathrm{t.\,c.})$ denote the Hermitian and tilde conjugates of the displayed terms, respectively, and $B^{(+)}_{JM}(j_1j_2)$ is defined in Eq.~\eqref{AB_ch_neut}. As in cold nuclei, $\thH_{\rm qph}$ couples states with different phonon numbers and spreads the one-phonon transition strength over many states.


The full thermal Hamiltonian $\thH$ also contains $B^\dag B$ terms that describe the residual quasiparticle interaction omitted in TQRPA. As in the zero-temperature QPM~\cite{Voronov_PEPAN14,Soloviev1989_ru}, we neglect these terms. We also neglect Pauli corrections to the quasiparticle–phonon coupling and treat the thermal phonons as ideal bosons. In addition, we assume that
\begin{equation}
\label{approx}
[B^{(+)}_{JM}(j_1j_2),\wt q^{\,\dag}_{J'M'}]= [B^{(+)}_{JM}(j_1j_2),\wt q_{J'M'}]=0.
\end{equation}
To see the effect of this approximation, we express $\thH_{\rm qph}$ in terms of $q$-phonons:
\begin{multline}
  \thH_{\rm qph} = -\frac12\sum_{JMi}\sum_\tau{\sum_{j_1j_2}}^\tau\frac{f^{(J)}_{j_1j_2}}{\sqrt{\mathcal{N}^{Ji}_\tau}}\\ \times
\Big[ \big(q^\dag_{\overline{JM}i}+q_{JMi})B^{(+)}_{JM}(j_1j_2)+(\mathrm{h.\,c.}) - (\mathrm{t.\,c.})\Big].
\end{multline}
Comparison with Eq.~\eqref{qph} shows that the approximation~\eqref{approx} removes the coupling between the two sets of cold phonon operators, $q^\dag, q$ and $\wt q^\dag, \wt q$. The tilde and nontilde thermal phonons are coupled through the thermal transformation~\eqref{Q_to_q}.

To impose the thermal state condition~\eqref{ThSC_MatEl2} in the presence of one- and two-phonon coupling, we use the following trial eigenstates of the thermal Hamiltonian~\eqref{thH_RPA_qph}:
\begin{multline}
\label{trial_ch_neutr}
\ket{\mathcal{Q}_{JM\nu}}=\mathcal{Q}^\dag_{JM\nu}\ket{\Psi_0(T)}  \\[1mm]
 =\Big[\sum_i \Bigl\{R_i(J\nu)Q^{\dag}_{JMi}+\widetilde R_i(J\nu)\widetilde Q^\dag_{\overline{JM}i} \\
-N_i(J\nu)Q_{\overline{JM}i}-\widetilde N_i(J\nu)\widetilde Q_{JMi}\Bigr \}~\\[1mm]
+\sum_{\stackrel{\lambda_1i_1}{\lambda_2i_2}}\Bigl\{P^{\lambda_1i_1}_{\lambda_2i_2}(J\nu)
\big[Q^\dag_{\lambda_1i_1}Q^\dag_{\lambda_2i_2}\big]_{JM} \\ + \widetilde P^{\lambda_1i_1}_{\lambda_2i_2}(J\nu)
\bigl[\wt Q^\dag_{\overline{\lambda_1}i_1}\wt Q^\dag_{\overline{\lambda_2}i_2}\bigr]_{JM}~  \\[1mm]
+ 2S^{\lambda_1i_1}_{\lambda_2i_2}(J\nu) \bigl[Q^\dag_{\lambda_1i_1}\wt Q^\dag_{\overline{\lambda_2}i_2}\bigr]_{JM} \\-
T^{\lambda_1i_1}_{\lambda_2i_2}(J\nu) \bigl[Q_{\overline{\lambda_1}i_1}Q_{\overline{\lambda_2}i_2}\bigr]_{JM}~  \\[1mm]
\hspace*{-0.5mm}
 -\widetilde T^{\lambda_1i_1}_{\lambda_2i_2}(J\nu) \bigl[\wt Q_{\lambda_1i_1}\wt Q_{\lambda_2i_2}\bigr]_{JM} \\ -
2Z^{\lambda_1i_1}_{\lambda_2i_2}(J\nu) \bigl[Q_{\overline{\lambda_1}i_1}\wt Q_{\lambda_2i_2}\bigr]_{JM}\Bigr\}\Big]\ket{\Psi_0(T)},
\end{multline}
where the square brackets denote angular momentum coupling:
\begin{align*}
\bigl[Q^\dag_{\lambda_1i_1}Q^\dag_{\lambda_2i_2}\bigr]_{JM} & = \sum_{\mu_1\mu_2}
\braket{\lambda_1\mu_1\lambda_2\mu_2|JM}Q^\dag_{\lambda_1\mu_1i_1} Q^\dag_{\lambda_2\mu_2i_2},\\
\bigl[Q^\dag_{\lambda_1i_1}\widetilde Q^\dag_{\overline{\lambda_2}i_2}\bigr]_{JM} & = \sum_{\mu_1\mu_2}
\braket{\lambda_1\mu_1\lambda_2\mu_2|JM}Q^\dag_{\lambda_1\mu_1i_1}\widetilde Q^\dag_{\overline{\lambda_2\mu_2}i_2}
\end{align*}
with analogous definitions for the other products. Normalizing the trial state~\eqref{trial_ch_neutr} imposes the following condition on the one- and two-phonon amplitudes:
\begin{multline}
\label{Norm_ph_frag}
\braket{\mathcal{Q}_{JM\nu}|\mathcal{Q}_{JM\nu}} = \sum_i\Bigl\{[R_i(J\nu)]^2+[\wt{R}_i(J\nu)]^2 \\ - [N_i(J\nu)]^2 -[\wt{N}_i(J\nu)]^2\Bigl\}  \\
+ 2\sum_{\stackrel{\lambda_1i_1}{\lambda_2i_2}} \Big\{ \bigl[P^{\lambda_1i_1}_{\lambda_2i_2}(J\nu)\bigr]^2 +
\bigl[\wt{P}^{\lambda_1i_1}_{\lambda_2i_2}(J\nu)\bigr]^2  \\+ 2\bigl[{S}^{\lambda_1i_1}_{\lambda_2i_2}(J\nu)\bigr]^2
-\bigl[{T}^{\lambda_1i_1}_{\lambda_2i_2}(J\nu)\bigr]^2 \\ - \bigl[\wt{T}^{\lambda_1i_1}_{\lambda_2i_2}(J\nu)\bigr]^2 -
2\bigl[{Z}^{\lambda_1i_1}_{\lambda_2i_2}(J\nu)\bigr]^2 \Big\}=1.
\end{multline}
As before, the nontilde state~\eqref{trial_ch_neutr} has positive energy $E_{J\nu}$. Its tilde conjugate $\ket{\wt{\mathcal{Q}}_{JM\nu}}=\wt{\mathcal{Q}}^\dag_{JM\nu}\ket{\Psi_0(T)}$ has energy $-E_{J\nu}$. The corresponding annihilation operators define the new thermal vacuum through
\begin{equation}
 \mathcal{Q}_{JM\nu}\ket{\Psi_0(T)}= \wt{\mathcal{Q}}_{JM\nu}\ket{\Psi_0(T)}=0.
\end{equation}
The phonon annihilation terms in Eq.~\eqref{trial_ch_neutr} reflect the redefinition of the thermal vacuum when one- and two-phonon configurations are coupled. The standard QPM retains the QRPA vacuum as the ground state even when one-phonon fragmentation is included. References~\cite{Kosov_MPLA9,Storozhenko_PRC69,Dzhioev_IJMPhE18,Dzhioev_PhPN41} likewise retained the TQRPA vacuum in treatments of thermal phonon fragmentation. In contrast to the ansatz of Ref.~\cite{Kosov_MPLA9}, the trial state~\eqref{trial_ch_neutr} contains mixed terms of the form $Q^\dag\wt Q^\dag$. These terms introduce additional poles in the spectral densities and strength functions.\,\footnote{The corresponding mixed components in TQRPA (see Eq.~\eqref{phonon_ch_neutral}) are two-thermal-quasiparticle terms of the form $\beta^\dag\wt\beta^\dag$, which describe scattering of thermally excited Bogoliubov quasiparticles. The $Q^\dag\wt Q^\dag$ terms likewise describe scattering of thermally excited $q$-phonons.}

We constrain $\mathcal{Q}^\dag_{JM\nu}$ by imposing the thermal state condition~\eqref{ThSC_MatEl2} on the new vacuum. As in TQRPA, we choose $A$ from the two-quasiparticle operators $[\alpha^\dag_{j_1}\alpha^\dag_{j_2}]_{JM}$, $[\alpha^\dag_{j_1}\alpha_{\overline\jmath_2}]_{JM}$, and their Hermitian conjugates. Expressing these operators in the thermal phonon basis gives the following relation for the one-phonon amplitudes in Eq.~\eqref{trial_ch_neutr}:
\begin{equation}
\label{Ph_Ampl_rel1_2}
\binom{\wt N}{\wt R}_i(J\nu) =
\frac{X_{Ji}\ex^{-E_{J\nu}/2T}-Y_{Ji}}{X_{Ji}-Y_{Ji}\ex^{-E_{J\nu}/2T}} \binom{R}{N}_i(J\nu),
\end{equation}
where $E_{J\nu}$ is the eigenvalue of the thermal Hamiltonian~\eqref{thH_RPA_qph} for the state~\eqref{trial_ch_neutr}. When imposed on the vacuum of $\mathcal{Q}_{JM\nu}$, the thermal state condition~\eqref{ThSC_MatEl2} generally requires both forward (creation) and backward (annihilation) one-phonon terms in Eq.~\eqref{trial_ch_neutr}. This motivates including backward two-phonon terms as well.

As in TQRPA, we express the amplitudes in Eq.~\eqref{trial_ch_neutr} in terms of effective amplitudes:
\begin{align}
\label{Eff_ampl_fragm}
\binom{\mathbb{R}}{\mathbb{N}}_i(J\nu) &= \big[X_{J\nu}X_{Ji}-Y_{J\nu}Y_{Ji}\big]^{-1}\binom{R}{N}_i(J\nu)\notag\\
 & =\big[Y_{J\nu}X_{Ji}-X_{J\nu}Y_{Ji}\big]^{-1}\binom{\wt N}{\wt R}_i(J\nu),
\end{align}
where $X^2_{J\nu}-Y^2_{J\nu}=1$ and $Y_{J\nu}/X_{J\nu} = \ex^{-E_{J\nu}/2T}$. The identity
\begin{multline}
\label{Norm_ph_frag2}
 [R_i(J\nu)]^2+[\wt{R}_i(J\nu)]^2- [N_i(J\nu)]^2 -[\wt{N}_i(J\nu)]^2 \\
= [\mathbb{R}_i(J\nu)]^2 - [\mathbb{N}_i(J\nu)]^2
\end{multline}
allows us to write the normalization condition~\eqref{Norm_ph_frag} in terms of effective amplitudes.

We determine the eigenstates and energies of the thermal Hamiltonian~\eqref{thH_RPA_qph} using the symmetrized form of the equation of motion~\eqref{EqMotion}:
\begin{align}
& \braket{\psi_0(T)|[\delta O, \thH, \mathcal{Q}^\dag_{JM\nu}]|\psi_0(T)} \notag \\&~~ =E_{J\nu}\braket{\psi_0(T)|[\delta O, \mathcal{Q}^\dag_{JM\nu}]|\psi_0(T)},
\end{align}
Here $\ket{\psi_0(T)}$ is the TQRPA vacuum used to evaluate the commutators, and $\delta O$ runs over the operators on the right-hand side of Eq.~\eqref{trial_ch_neutr}, i.e., $\delta O = Q_{JM},~Q^\dag_{JM},~[Q_{\lambda_1i_1},Q_{\lambda_2i_2}]_{JM}$, etc. The resulting linear system couples the one- and two-phonon amplitudes~\cite{Dzhioev_PepanLett18_ru}. We reduce its dimension by eliminating the two-phonon amplitudes. With the definitions in Eq.~\eqref{Eff_ampl_fragm}, the reduced system is homogeneous in the effective amplitudes $\mathbb{R}_i$ and $\mathbb{N}_i$~\cite{Dzhioev_PepanLett18_ru}:
\begin{equation}
\label{Syst_fragm2}
\left( \begin{array}{cc}
\mathbb{M}^{(1)}(E) & \mathbb{M}^{(2)}(E) \\
\mathbb{M}^{(2)}(-E) & \mathbb{M}^{(1)}(-E) \\
\end{array}\right)
\left(\begin{array}{c}
\mathbb{R} \\
\mathbb{N} \\
\end{array}\right) = 0.
\end{equation}
The matrix elements $\mathbb{M}^{(1,2)}_{ii'}$ are
\begin{widetext}
\begin{multline}
\mathbb{M}^{(1)}_{ii'}(E)=  \delta_{ii'}(\omega_{Ji}-E)
-\frac12 \sum_{\stackrel{\lambda_1i_1}{\lambda_2i_2}}\bigg\{\bigg(
\frac{\mathbb{U}^{\lambda_1i_1}_{\lambda_2i_2}(Ji)\mathbb{U}^{\lambda_1i_1}_{\lambda_2i_2}(Ji')}{\omega_{\lambda_1i_1}+\omega_{\lambda_2i_2}-E} + \frac{\mathbb{V}^{\lambda_1i_1}_{\lambda_2i_2}(Ji)\mathbb{V}^{\lambda_1i_1}_{\lambda_2i_2}(Ji')}{\omega_{\lambda_1i_1}+\omega_{\lambda_2i_2}+E}\bigg) (1+Y^2_{\lambda_1i_1}+Y^2_{\lambda_2i_2}) \\
+\bigg(\frac{\mathbb{W}^{\lambda_1i_1}_{\lambda_2i_2}(Ji)\mathbb{W}^{\lambda_1i_1}_{\lambda_2i_2}(Ji')}{\omega_{\lambda_1i_1}-\omega_{\lambda_2i_2}-E} + \frac{\mathbb{G}^{\lambda_1i_1}_{\lambda_2i_2}(Ji)\mathbb{G}^{\lambda_1i_1}_{\lambda_2i_2}(Ji')}{\omega_{\lambda_1i_1}-\omega_{\lambda_2i_2}+E}\bigg)(Y^2_{\lambda_2i_2}-Y^2_{\lambda_1i_1})\bigg\},
\end{multline}
\begin{multline}
\mathbb{M}^{(2)}_{ii'}(E) = \frac12 \sum_{\stackrel{\lambda_1i_1}{\lambda_2i_2}}\bigg\{\bigg(
\frac{\mathbb{U}^{\lambda_1i_1}_{\lambda_2i_2}(Ji)\mathbb{V}^{\lambda_1i_1}_{\lambda_2i_2}(Ji')}{\omega_{\lambda_1i_1}+\omega_{\lambda_2i_2}-E} + \frac{\mathbb{V}^{\lambda_1i_1}_{\lambda_2i_2}(Ji)\mathbb{U}^{\lambda_1i_1}_{\lambda_2i_2}(Ji')}{\omega_{\lambda_1i_1}+\omega_{\lambda_2i_2}+E}\bigg) (1+Y^2_{\lambda_1i_1}+Y^2_{\lambda_2i_2})~\\[1mm]
+ \bigg(\frac{\mathbb{W}^{\lambda_1i_1}_{\lambda_2i_2}(Ji)\mathbb{G}^{\lambda_1i_1}_{\lambda_2i_2}(Ji')}{\omega_{\lambda_1i_1}-\omega_{\lambda_2i_2}-E} + \frac{\mathbb{G}^{\lambda_1i_1}_{\lambda_2i_2}(Ji) \mathbb{W}^{\lambda_1i_1}_{\lambda_2i_2}(Ji')}{\omega_{\lambda_1i_1}-\omega_{\lambda_2i_2}+E}\bigg) (Y^2_{\lambda_2i_2}-Y^2_{\lambda_1i_1})\bigg\}.
\end{multline}
\end{widetext}
The quantities $\mathbb{U}^{\lambda_1i_1}_{\lambda_2i_2}(Ji)$, $\mathbb{V}^{\lambda_1i_1}_{\lambda_2i_2}(Ji)$, $\mathbb{W}^{\lambda_1i_1}_{\lambda_2i_2}(Ji)$, and $\mathbb{G}^{\lambda_1i_1}_{\lambda_2i_2}(Ji)$ are related to matrix elements of $\thH_{\rm{qph}}$ between one- and two-phonon states. They can be expressed in terms of the effective TQRPA amplitudes~\eqref{red_ampl} and fermionic thermal occupation numbers~\cite{Dzhioev_PepanLett18_ru}. The matrix elements $\mathbb{M}^{(1,2)}_{ii'}$ also contain bosonic thermal occupation factors. Such factors also appear in Ref.~\cite{Bortignon_NPA460}, where they arise from properties of thermal Green’s functions.

A nontrivial solution of Eq.~\eqref{Syst_fragm2} requires $\mathrm{det}\,\|\mathbb{M}\|=0$, which determines the eigenvalues $E_{J\nu}$ of the thermal Hamiltonian~\eqref{thH_RPA_qph}. For each positive root $E_{J\nu}$, Eq.~\eqref{Syst_fragm2} fixes the effective amplitudes $\mathbb{R}_i(J\nu)$ and $\mathbb{N}_i(J\nu)$ up to normalization. We normalize them using Eqs.~(\ref{Norm_ph_frag}) and~(\ref{Norm_ph_frag2}). This determines $\mathcal{Q}^\dag_{JM\nu}$. The operator $\wt{\mathcal{Q}}^\dag_{JM\nu}$ for the eigenvalue $-E_{J\nu}$ follows by tilde conjugation of Eq.~\eqref{trial_ch_neutr}.

With the eigenstates of the Hamiltonian~\eqref{thH_RPA_qph} determined, we obtain the reduced transition strengths for the one-body multipole operator $\mathcal{T}_{JM}$:
\begin{align}
\label{Ampl_TQRPA__frag}
\mathcal{B}_{J\nu}(\mathcal{T}_J) &= |\rmatrixe{\mathcal{Q}_{J\nu}}{\mathcal{T}_J}{\Psi_0(T)}|^2 \notag \\ &= X^2_{J\nu}\Big| \sum_i \Gamma_{Ji}^{(+)}\big[\mathbb{R}_i(J\nu)+\mathbb{N}_i(J\nu)\big]\Big|^2,\notag\\[-1mm] \\[-2mm]
\wt{\mathcal{B}}_{J\nu}(\mathcal{T}_J) &= |\rmatrixe{\wt{\mathcal{Q}}_{J\nu}}{\mathcal{T}_J}{\Psi_0(T)}|^2  \notag \\ & = Y^2_{J\nu}\Big|\sum_i \Gamma_{Ji}^{(+)}\big[\mathbb{R}_i(J\nu)+\mathbb{N}_i(J\nu)\big]\Big|^2.\notag
\end{align}
These strengths, first derived in Ref.~\cite{Dzhioev_PepanLett18_ru}, satisfy detailed balance~\eqref{DetBalance_for_B_neutr} for each pair of tilde-conjugate states. Imposing the thermal state condition at each step in diagonalizing the thermal Hamiltonian thus gives a thermodynamically consistent description of one-phonon fragmentation. In Refs.~\cite{Kosov_MPLA9,Storozhenko_PRC69}, the thermal state condition was satisfied only at the thermal BCS level. Their TQRPA strength functions omitted deexcitation transitions in which the hot nucleus releases energy and thus violated detailed balance. Later calculations~\cite{Dzhioev_IJMPhE18,Dzhioev_PhPN41} restored detailed balance within TQRPA by revising the thermal phonons and their vacuum. These calculations retained the TQRPA vacuum when coupling one- and two-phonon configurations, so detailed balance held only after smoothing the strength function over an energy interval.

In the QPM, a thermodynamically consistent treatment of coupling between one- and two-phonon configurations in a hot nucleus requires redefining the thermal vacuum. The resulting phonon interaction matrix elements depend on both fermionic and bosonic thermal occupation numbers. The formalism can be extended to spin–isospin excitations of hot nuclei, including magnetic dipole and Gamow–Teller excitations relevant to astrophysical applications.

\section{Charge-exchange phonons in hot nuclei}\label{Ch.Ex.Ph}

In TQRPA, we determine the charge-exchange eigenstates by approximately diagonalizing the thermal Hamiltonian
\begin{equation}
\label{thH_ch.ex}
\mathcal{H}= \thH_{\rm BCS} +  \thH_{\rm ch.ex}
\end{equation}
in the charge-exchange phonon basis. Charge-exchange phonons in cold nuclei were studied in Refs.~\cite{Halbleib_NPA98,Gaponov_YAF19_ru,Urin_PEPAN11_ru,Kuzmin_YAF35_ru}. In the independent thermal quasiparticle approximation, the charge-exchange modes of the thermal BCS Hamiltonian $\thH_{\rm BCS}$~\eqref{H_TQBCS_Two_TQP} are proton–neutron pairs of thermal quasiparticles. The charge-exchange term $\thH_{\rm ch.ex}$~\eqref{H_ch.ex} couples these modes. When expressed in thermal quasiparticle operators, the multipole operators $\mathcal{M}^{(k)\dag}_{JM}$ and spin-multipole operators $\mathcal{S}^{(k)\dag}_{LJM}$~\eqref{LanMig_M&SM_def} that define the residual interaction $H_\textrm{ch.ex}$ have the same structure as the one-body transition operators~\eqref{T_AB_def}.\,\footnote{To obtain $\mathcal{M}^{(k)\dag}_{JM}$ and $\mathcal{S}^{(k)\dag}_{LJM}$ from Eq.~\eqref{T_AB_def}, make the substitutions $j_{1,2} \to j_{p,n}$ and $t^{(J)}_{j_1j_2} \to f^{(J;k)}_{j_pj_n},\, f^{(LJ;k)}_{j_pj_n}$, using the appropriate form factor for each operator.}

We construct the charge-exchange thermal phonon creation operator as a linear combination of creation and annihilation operators for proton–neutron pairs of thermal quasiparticles:
\begin{multline}
\label{ch_phonon}
\Omega^\dag_{JMi} = \sum_{j_p j_n} \Bigl(\psi^{J i}_{j_pj_n}[\beta^\dag_{j_p}\beta^\dag_{j_n}]_{JM} +
\widetilde\psi^{J i}_{j_pj_n}[\widetilde\beta^\dag_{\overline{\jmath_p}}\widetilde\beta^\dag_{\overline{\jmath_n}}]_{JM}  \\ +
i\eta^{J i}_{j_p j_n}[\beta^\dag_{j_p}\widetilde\beta^\dag_{\overline{\jmath_n}}]_{JM} +
i\widetilde\eta^{J i}_{j_pj_n}[\widetilde\beta^\dag_{\overline{\jmath_p}} \beta^\dag_{j_n}]_{JM} \\ -
\phi^{J i}_{j_pj_n}[\beta^\dag_{j_p}\beta^\dag_{j_n}]^\dag_{\overline{JM}} -
\widetilde\phi^{J i}_{j_p j_n}[\widetilde\beta^\dag_{\overline{\jmath_p}}\widetilde\beta^\dag_{\overline{\jmath_n}}]^\dag_{\overline{JM}}~ \\[1mm]
+ i\xi^{J i}_{j_p j_n}[\beta^\dag_{j_p}\widetilde\beta^\dag_{\overline{\jmath_n}}]^\dag_{\overline{JM}} +
i\widetilde\xi^{J i}_{j_pj_n}[\widetilde\beta^\dag_{\overline{\jmath_p}} \beta^\dag_{j_n}]^\dag_{\overline{JM}}\Bigr).
\end{multline}
As in the charge-neutral case, Hermitian and tilde conjugation of Eq.~\eqref{ch_phonon} give the operators $\wt\Omega^\dag_{JMi},~\Omega_{JMi}$, and $\wt\Omega_{JMi}$. The multipole and spin-multipole ($L=J$) components of the residual interaction $\thH_{\rm ch.ex}$ contribute to phonons of normal parity ($\pi = (-1)^J$). The spin-multipole components with $L=J\pm1$ contribute to phonons of anomalous parity ($\pi = (-1)^{J+1}$).

In the quasiboson approximation for proton–neutron pair operators, the bosonic commutation relations for charge-exchange thermal phonons give the orthonormality relations~(\ref{ort_1ch})--(\ref{ort_4ch}) for the amplitudes $\psi,~\phi$, and the other components. These relations yield the inverse of the transformation~\eqref{ch_phonon}:
\begin{align}
\label{inverce_ch}
 [\beta^\dag_{j_p}\beta^\dag_{j_n}]_{JM}& = \sum_i \Bigl(\psi^{J i}_{j_pj_n} \Omega^\dag_{JMi} + \phi^{J i}_{j_pj_n} \Omega_{\overline{JM}i}\notag \\& +
\wt\psi^{J i}_{j_pj_n}\wt \Omega^\dag_{\overline{JM}i} +\wt \phi^{J i}_{j_pj_n}\wt \Omega_{JMi}\Bigr),\\[1mm]
 [\wt\beta^\dag_{\overline{\jmath_p}}\wt\beta^\dag_{\overline{\jmath_n}}]_{JM} &=
\wt{[\beta^\dag_{j_p}\beta^\dag_{j_n}]}_{\overline{JM}}\,,\\[1mm]
 [\beta^\dag_{j_p}\wt\beta^\dag_{\overline{\jmath_n}}]_{JM} & =-i\sum_i \Bigl(\eta^{J i}_{j_pj_n} \Omega^\dag_{JMi}+ \xi^{J i}_{j_pj_n} \Omega_{\overline{JM}i} \notag\\ &+
\wt\eta^{J i}_{j_pj_n}\wt \Omega^\dag_{\overline{JM}i} +\wt \xi^{J i}_{j_pj_n}\wt \Omega_{JMi}\Bigr),\\
 [\wt\beta^\dag_{\overline{\jmath_p}}\beta^\dag_{j_n}]_{JM} & =
-\wt{ [\beta^\dag_{j_p}\wt\beta^\dag_{\overline{\jmath_n}}]}_{\overline{JM}}\,.
\end{align}

We require the thermal Hamiltonian~\eqref{thH_ch.ex} to have the diagonal form
\begin{equation}
\label{H_TQRPA_ch}
\mathcal{H}\approx \sum_{JMi} \omega_{Ji} (\Omega^\dag_{JMi} \Omega_{JMi} - \wt \Omega^\dag_{JMi} \wt \Omega_{JMi}),
\end{equation}
with the phonon vacuum serving as the thermal vacuum. The phonon operators must therefore obey the equation of motion~\eqref{EqMotion_sym}, and their vacuum must satisfy the thermal state condition~\eqref{ThSC_MatEl2}. For $A$ in Eq.~\eqref{ThSC_MatEl2}, we use the following proton–neutron two-quasiparticle operators:
\begin{equation}
  [\alpha^\dag_{j_p}\alpha^\dag_{j_n}]_{JM},~~[\alpha_{\overline{\jmath_p}}\alpha_{\overline{\jmath_n}}]_{JM},~~
  [\alpha^\dag_{j_p}\alpha_{\overline{\jmath_n}}]_{JM},~~[\alpha_{\overline{\jmath_p}}\alpha^\dag_{j_n}]_{JM}.
\end{equation}
We first express these operators in the thermal quasiparticle basis and then in the charge-exchange phonon basis. The thermal state condition then gives relations between the nontilde and tilde amplitudes analogous to Eqs.~(\ref{Ph_Ampl_rel1}) and~(\ref{Ph_Ampl_rel2}).

As in the charge-neutral case, we introduce the effective amplitudes

\begin{align}
\binom{\Psi}{\Phi}^{Ji}_{j_pj_n} &
= \big[X_{Ji}x_{j_p}x_{j_n}-Y_{Ji}y_{j_p}y_{j_n}\big]^{-1}\binom{\psi}{\phi}^{Ji}_{j_pj_n}\notag\\
&=\big[Y_{Ji}x_{j_p}x_{j_n}-X_{Ji}y_{j_p}y_{j_n}\big]^{-1}\binom{\wt\phi}{\wt\psi}^{Ji}_{j_pj_n},\notag\\[-0mm]
\label{red_ampl_ch}\\[-2mm]
\binom{\Eta}{\Xi}^{Ji}_{j_pj_n}  &
= \big[X_{Ji}x_{j_p}y_{j_n}-Y_{Ji}y_{j_p}x_{j_n}\big]^{-1}\binom{\eta}{\xi}^{Ji}_{j_pj_n}\notag\\
&=\big[Y_{Ji}x_{j_p}y_{j_n}-X_{Ji}y_{j_p}x_{j_n}\big]^{-1}\binom{\wt\xi}{\wt\eta}^{Ji}_{j_pj_n},\notag
\end{align}
The orthonormality condition for these amplitudes is
\begin{multline}
\label{Norm_red_ampl_ChEx}
\sum_{j_pj_n} \Bigl\{\bigl(\Psi^{Ji}_{j_pj_n}\Psi^{Ji'}_{j_pj_n}-\Phi^{Ji}_{j_pj_n}\Phi^{Ji'}_{j_pj_n}\bigr)
(1-y^2_{j_p}-y^2_{j_n})\, \\
+\bigr(\Eta^{Ji}_{j_pj_n} \Eta^{Ji'}_{j_pj_n}-\Xi^{Ji}_{j_pj_n} \Xi^{Ji'}_{j_pj_n}\bigr) (y^2_{j_n}-y^2_{j_p})\Bigr\}  =\delta_{ii'}.
\end{multline}
As in the charge-neutral case, imposing the thermal state condition on the charge-exchange phonon vacuum makes the phonon amplitudes depend on both fermionic and bosonic thermal occupation numbers.

The equation of motion~\eqref{EqMotion_sym} gives the following homogeneous linear system for the effective amplitudes~\cite{Dzhioev_PhAN79}:
\begin{align}
\varepsilon^{(+)}_{j_pj_n} G^{Ji}_{j_pj_n} - & 2\hat J^{-2}u^{(+)}_{j_pj_n}
\sum_{k=1}^{2N} d^{(J;k)}_{j_pj_n}\chi_1^{(k)} \mathcal{D}^{(+;k)}_{Ji}  = \omega_{Ji}W^{Ji}_{j_pj_n},\notag\\
\varepsilon^{(+)}_{j_pj_n} W^{Ji}_{j_pj_n} - & 2\hat J^{-2}u^{(-)}_{j_pj_n}
\sum_{k=1}^{2N} d^{(J;k)}_{j_pj_n}\chi_1^{(k)} \mathcal{D}^{(-;k)}_{Ji}  = \omega_{Ji}G^{Ji}_{j_pj_n},\notag\\[-2mm]
\label{pnTQRPA}\\[-2mm]
\varepsilon^{(-)}_{j_pj_n} T^{Ji}_{j_pj_n} - &2\hat J^{-2}v^{(-)}_{j_pj_n}
\sum_{k=1}^{2N} d^{(J;k)}_{j_pj_n}\chi_1^{(k)}\mathcal{D}^{(+;k)}_{Ji}  = \omega_{Ji}S^{Ji}_{j_pj_n},\notag\\
\varepsilon^{(-)}_{j_pj_n} S^{Ji}_{j_pj_n} - &2\hat J^{-2}v^{(+)}_{j_pj_n}
\sum_{k=1}^{2N} d^{(J;k)}_{j_pj_n}\chi_1^{(k)} \mathcal{D}^{(-;k)}_{Ji}  = \omega_{Ji}T^{Ji}_{j_pj_n}.\notag
\end{align}
This system applies to charge-exchange phonons of both normal and anomalous parity. For the two cases, we use the notation
\begin{align*}
\chi^{(k)}_1  &= \chi^{(m;k)}_1,~~~d^{(J;k)}_{j_pj_n}  = f^{(J;k)}_{j_pj_n},\\
 & \mathcal{D}^{(\pm;k)}_{Ji}  = D^{(\pm;k)}_{Ji},~~~(1\le k\le N),\\[1mm]
\chi^{(k)}_1  &= \chi^{(s;k-N)}_1,~~~~d^{(J;k)}_{j_pj_n}  = f^{(JJ;k-N)}_{j_pj_n},\\
& \mathcal{D}^{(\pm;k)}_{Ji}  = D^{(\pm;k-N)}_{JJi},~~~~ (N+1\le k\le 2N),
\end{align*}
for phonons of normal parity and
\begin{align*}
\chi^{(k)}_1  &= \chi^{(s;k)}_1,~~~d^{(J;k)}_{j_pj_n}  = f^{(J-1J;k)}_{j_pj_n},\\
& \mathcal{D}^{(\pm;k)}_{Ji} = D^{(\pm;k)}_{J-1Ji},~~~  (1\le k\le N),\\[1mm]
\chi^{(k)}_1  &= \chi^{(s;k-N)}_1,~~~d^{(J;k)}_{j_pj_n}  = f^{(J+1J;k-N)}_{j_pj_n},\\
&\mathcal{D}^{(\pm;k)}_{Ji}  = D^{(\pm;k-N)}_{J+1Ji},~~~~ (N+1\le k\le 2N),
\end{align*}
for phonons of anomalous parity.
The weighted sums of the effective amplitudes are
\begin{align}
D^{(+;k)}_{Ji}  = \sum_{j_pj_n} & f^{(J;k)}_{j_pj_n}\Bigl\{u^{(+)}_{j_pj_n}(1-y_{j_p}^2 - y_{j_n}^2)G^{Ji}_{j_pj_n} \notag \\ &+ v^{(-)}_{j_pj_n}(y_{j_n}^2 - y_{j_p}^2)T^{Ji}_{j_pj_n}\Bigr\},\notag\\[-1mm]
\label{D_ch.ex}\\
D^{(-;k)}_{Ji}  = \sum_{j_pj_n} & f^{(J;k)}_{j_pj_n}\Bigl\{u^{(-)}_{j_pj_n}(1-y_{j_p}^2 - y_{j_n}^2)W^{Ji}_{j_pj_n} \notag \\ &+ v^{(+)}_{j_pj_n}(y_{j_n}^2 - y_{j_p}^2)S^{Ji}_{j_pj_n}\Bigr\},\notag
\end{align}
where
\begin{align}
G^{Ji}_{j_pj_n} & = \Psi^{Ji}_{j_pj_n}+\Phi^{Ji}_{j_pj_n},~~W^{Ji}_{j_pj_n}=\Psi^{Ji}_{j_pj_n}-\Phi^{Ji}_{j_pj_n},\notag\\[-1mm]
\\[-2mm]
T^{Ji}_{j_pj_n} & = \Eta^{Ji}_{j_pj_n}+\Xi^{Ji}_{j_pj_n},~~ S^{Ji}_{j_pj_n}=\Eta^{Ji}_{j_pj_n}-\Xi^{Ji}_{j_pj_n}.\notag
\end{align}
We obtain $D^{(\pm;k)}_{LJi}$ by replacing $f^{(J;k)}_{j_pj_n}$ with $f^{(LJ;k)}_{j_pj_n}$ in these expressions.

The dimension of the TQRPA system~\eqref{pnTQRPA} is twice the number of proton–neutron two-thermal-quasiparticle basis states. The separable residual interaction reduces this system to $4N$ homogeneous linear equations~\eqref{pnTQRPA_equations} for the functions $D^{(\pm;k)}_{Ji}$ and $D^{(\pm;k)}_{LJi}$. The requirement of a nontrivial solution gives the secular equation for the phonon energies $\omega_{Ji}$~\eqref{pnTQRPA_secular}. At each root $\omega_{Ji}$, we obtain $D^{(\pm;k)}_{Ji}$ and $D^{(\pm;k)}_{LJi}$ up to an overall normalization. Substituting them into Eq.~\eqref{pnTQRPA} gives the sums $G^{Ji}_{j_pj_n},\,T^{Ji}_{j_pj_n}$ and differences $W^{Ji}_{j_pj_n},\,S^{Ji}_{j_pj_n}$ of the effective amplitudes. We normalize the amplitudes using Eq.~\eqref{Norm_red_ampl_ChEx}.

We now calculate the reduced amplitudes and strengths for charge-exchange transitions from the thermal vacuum to one-phonon states. To write the $n\to p$ multipole operator $\mathcal{T}^{(-)}_{JM}$ in the phonon basis, we replace the charge-neutral phonon operators in Eq.~\eqref{T_JM_phonon_n} with their charge-exchange counterparts and restrict the sums to proton–neutron configurations. The reduced $n\to p$ transition amplitudes are
\begin{align}
\rmatrixe{\Omega_{Ji}}{\mathcal{T}^{(-)}_J}{0(T)}\! =\! X_{Ji}\big[\Gamma_{Ji}^{(+)}(\mathcal{T}^{(-)}_J)\! + \! \Gamma_{Ji}^{(-)}(\mathcal{T}^{(-)}_J)\big],\notag\\[-1mm]
\label{ampl_ph_n_to_p}\\[-1mm]
\rmatrixe{\wt\Omega_{Ji}}{\mathcal{T}^{(-)}_J}{0(T)}\! = \!  Y_{Ji}\big[\Gamma_{Ji}^{(+)}(\mathcal{T}^{(-)}_J)\! - \! \Gamma_{Ji}^{(-)}(\mathcal{T}^{(-)}_J)\big],\notag
\end{align}
where
\begin{align}
 \Gamma^{(+)}_i(\mathcal{T}^{(-)}_J)   =&\frac12 \sum_{j_pj_n} t^{(J)}_{j_pj_n} \Big\{(1- y_{j_p}^2-y_{j_n}^2)u^{(+)}_{j_pj_n}G^{Ji}_{j_pj_n} \notag \\&+(y_{j_n}^2-y_{j_p}^2)v^{(-)}_{j_pj_n}T^{Ji}_{j_pj_n}\Big\},\notag\\[-1mm]
\label{Gamma_n_to_p}\\[-1mm]
 \Gamma^{(-)}_i(\mathcal{T}^{(-)}_J)  =& \frac12 \sum_{j_pj_n} t^{(J)}_{j_pj_n} \Big\{(1- y_{j_p}^2-y_{j_n}^2)u^{(-)}_{j_pj_n}W^{Ji}_{j_pj_n} \notag \\ &+(y_{j_n}^2-y_{j_p}^2)v^{(+)}_{j_pj_n}S^{Ji}_{j_pj_n}\Big\}.\notag
\end{align}
For the reverse $p\to n$ transition, the operator $\mathcal{T}^{(+)}_{JM}$ can be written as
\begin{align}
\mathcal{T}^{(+)}_{JM} =& -\hat J^{-1}\sum_{j_pj_n}  t^{(J)}_{j_nj_p}[a^\dag_{j_n}a_{\overline{\jmath_p}}]_{JM} \notag \\&= -\hat J^{-1}\sum_{j_pj_n} \bar t^{(J)}_{j_nj_p}[a^\dag_{j_p}a_{\overline{\jmath_n}}]^\dag_{\overline{JM}},
\end{align}
where $\bar t^{(J)}_{j_nj_p}=(-1)^{j_n-j_p+J}t^{(J)}_{j_nj_p}$. The reduced $p\to n$ transition amplitudes are then
\begin{align}
&\rmatrixe{\Omega_{Ji}}{\mathcal{T}^{(+)}_J}{0(T)}= X_{Ji}\big[\bar\Gamma_i^{(+)}(\mathcal{T}^{(+)}_J) -\bar  \Gamma_i^{(-)}(\mathcal{T}^{(+)}_J)\big],\notag\\[0mm]
\label{ampl_ph_p_to_n}\\[0mm]
&\rmatrixe{\wt\Omega_{Ji}}{\mathcal{T}^{(+)}_J}{0(T)}=Y_{Ji}\big[\bar\Gamma_i^{(+)}(\mathcal{T}^{(+)}_J) +  \bar\Gamma_i^{(-)}(\mathcal{T}^{(+)}_J)\big].\notag
\end{align}
We obtain $\bar\Gamma_i^{(\pm)}(\mathcal{T}^{(+)}_J)$ from Eq.~\eqref{Gamma_n_to_p} by replacing $t^{(J)}_{j_pj_n}$ with $\bar t^{(J)}_{j_nj_p}$. The squared moduli of the amplitudes in Eqs.~\eqref{ampl_ph_n_to_p} and~\eqref{ampl_ph_p_to_n} give the reduced transition strengths:
\begin{align}
& B_{Ji}(\mathcal{T}^{(-)}_J)\! =\! X^2_{Ji}\big|\Gamma_i^{(+)}(\mathcal{T}^{(-)}_J)\! +\! \Gamma_i^{(-)}(\mathcal{T}^{(-)}_J)\big|^2,\notag\\[0mm]
\label{B_n_to_p}\\[0mm]
& \wt B_{Ji}(\mathcal{T}^{(-)}_J)\! =\! Y^2_{Ji}\big|\Gamma_i^{(+)}(\mathcal{T}^{(-)}_J)\! -\! \Gamma_i^{(-)}(\mathcal{T}^{(-)}_J)\big|^2\notag
\end{align}
and
\begin{align}
\label{B_p_to_n}
& B_{Ji}(\mathcal{T}^{(+)}_J)\! =\! X^2_{Ji}\big|\bar\Gamma_i^{(+)}(\mathcal{T}^{(+)}_J)\! -\! \bar\Gamma_i^{(-)}(\mathcal{T}^{(+)}_J)\big|^2,\notag\\[0mm]
\\[0mm]
&\wt B_{Ji}(\mathcal{T}^{(+)}_J)\! =\! Y^2_{Ji}\big|\bar\Gamma_i^{(+)}(\mathcal{T}^{(+)}_J)\! +\! \bar\Gamma_i^{(-)}(\mathcal{T}^{(+)}_J)\big|^2.\notag
\end{align}
If $\big(\mathcal{T}^{(+)}_{JM}\big)^\dag=\pm \mathcal{T}^{(-)}_{\overline{JM}}$, detailed balance relates the transition strength to a nontilde state in one charge-exchange direction to the transition strength to its tilde partner in the reverse direction:
\begin{equation}
\label{B_n_to_p_and_p_to_n}
\wt B_{Ji}(\mathcal{T}^{(\pm)}_J) = \ex^{-\omega_{Ji}/T} B_{Ji}(\mathcal{T}^{(\mp)}_J).
\end{equation}
This relation applies, in particular, to Fermi and Gamow–Teller transitions.

The one-phonon transition amplitudes, strengths, and energies determine the charge-exchange spectral densities~\eqref{S_AB_ChEx_TFD} and strength functions~\eqref{S_A_ChEx} in TQRPA. The transition energies are shifted relative to the phonon energies:
\begin{equation}
\label{E_TQRPA_ch.ex}
E^{(\pm)}_{Ji}=\omega_{Ji}\pm\Delta_{np},~~\wt E^{(\pm)}_{Ji}=- E^{(\mp)}_{Ji}.
\end{equation}
Here $E^{(\pm)}_{Ji}$ and $\wt E^{(\pm)}_{Ji}$ are the transition energies to the nontilde and tilde one-phonon states, respectively. The upper sign denotes $p\to n$ transitions and the lower sign $n\to p$ transitions. The thermal state condition~\eqref{ThSC_MatEl2} for the charge-exchange phonon vacuum ensures that the spectral densities and strength functions satisfy the detailed balance relation~\eqref{SpF_ch.ex_DB}.

We now show that the total Fermi and Gamow–Teller strengths in TQRPA satisfy the sum rules in Eq.~\eqref{Ikeda_SR}. For Gamow–Teller transitions ($J^\pi=1^+$),
\begin{multline}
\label{Ikeda_SR_ph}
 S_{-} - S_{+} = \sum_{i} \big[B_i(\mathrm{GT_-}) + \wt B_i(\mathrm{GT_-})\big] \\ -
                \sum_{i} \big[B_i(\mathrm{GT_+}) + \wt B_i(\mathrm{GT_+})\big]\\[-1mm]
 =\sum_{i} \big[B_i(\mathrm{GT_-}) -  B_i(\mathrm{GT_+})\big](1-\ex^{-\omega_{i}/T})\\
 =\sum_{i}\Big[\big|\Gamma_i^{(+)}(\mathrm{GT_-}) +  \Gamma_i^{(-)}(\mathrm{GT_-})\big|^2 \\ -
 \big|\bar\Gamma_i^{(+)}(\mathrm{GT_+}) -  \bar\Gamma_i^{(-)}(\mathrm{GT_+})\big|^2\Big]\\
 =\sum_i\sum_{j_pj_n}t_{j_p j_n}\big[(1-y^2_{j_p}-y^2_{j_n})u^{(-)}_{j_pj_n}W^{i}_{j_pj_n}\\ - (y^2_{j_p}-y^2_{j_n})v^{(+)}_{j_pj_n}S^{i}_{j_pj_n}\big]\\
\times\sum_{j_{p'}j_{n'}}t_{j_{p'} j_{n'}}\big[(1-y^2_{j_{p'}} -y^2_{j_{n'}})u^{(+)}_{j_{p'}j_{n'}}G^{i}_{j_{p'}j_{n'}} \\ -  (y^2_{j_{p'}}-y^2_{j_{n'}})v^{(-)}_{j_{p'}j_{n'}}T^{i}_{j_{p'}j_{n'}}\big] \\
=\sum_{j_pj_n} |t_{j_pj_n}|^2\big[(1-y^2_{j_p}-y^2_{j_n})u^{(+)}_{j_pj_n}u^{(-)}_{j_pj_n}  \\ + (y^2_{j_{n}}-y^2_{j_{p}})v^{(+)}_{j_{p}j_{n}}v^{(-)}_{j_{p}j_{n}}\big].
 \end{multline}
The last equality follows from the completeness relation~\eqref{Eff_ampl_copleet} for the effective amplitudes. The result for $S_{-} - S_{+}$ is the same as in the independent thermal quasiparticle approximation~\eqref{Ikeda_SR_tqp}, so TQRPA satisfies the Ikeda sum rule. The proof for the Fermi operator is analogous.

In Refs.~\cite{Dzhioev_BRAS72_ru,Dzhioev_PhAN72_ru,Dzhioev_PRC81}, we derived the TQRPA equations for charge-exchange one-phonon excitations using the QPM Hamiltonian. Formally similar equations for separable residual interactions were obtained within thermal RPA~\cite{Civitarese_PgScr59,Civitarese_PRC62,Civitarese_PRC63}. Those calculations omitted the deexcitation contributions required by detailed balance.

\section{Cross sections for weak reactions on hot nuclei\label{sect: cross_section}}

We apply the formalism developed above to weak lepton–nucleus reactions in hot stellar matter.
The Donnelly–Walecka formalism~\cite{OConnell_PRC6,Walecka_1975} provides a standard treatment of semileptonic nuclear reactions, based on an analogy with electron scattering by nuclei. Writing the weak interaction Hamiltonian $H_W$ as a current–current interaction gives a common form for the matrix elements $\matrixe{f}{H_W}{i}$ between initial and final nuclear states. The multipole expansion of the weak nuclear current makes the angular momentum and parity selection rules explicit. The formalism is widely used to calculate neutrino–nucleus cross sections (see, e.g.,~\cite{Kolbe_JPhysG29,Paar_PRC77,Djapo_PRC86,Chasioti_PPNP59,Lazauskas_NPA792,Vogel_NPA477}) and muon capture rates~\cite{Zinner_PRC74}. We outline the derivation of the semileptonic cross sections below. For details, see the books in Refs.~\cite{Walecka_1975,Walecka2004} and the articles in Refs.~\cite{OConnell_PRC6,Donnelly_PhR50}.

We consider the reaction
\begin{equation}
\label{SemLept_reaction}
  l + (A,Z) \to (A,Z') + l',
\end{equation}
where $l$ and $l'$ denote the incident and outgoing leptons, and $(A,Z)$ and $(A,Z')$ denote the parent and daughter nuclei, respectively. In charge-neutral inelastic neutrino ($l=l'=\nu$) and antineutrino ($l=l'=\bar\nu$) scattering, the proton and neutron numbers are unchanged: $Z'=Z$, $N'=N$. In electron capture ($l=e^-$, $l'=\nu_e$) and antineutrino absorption ($l=\bar\nu_e$, $l'=e^+$), the daughter has $Z'=Z-1$ and $N'=N+1$. In neutrino absorption ($l=\nu_e$, $l'=e^-$) and positron capture ($l=e^+$, $l'=\bar\nu_e$), the daughter has $Z'=Z+1$ and $N'=N-1$. We initially describe both leptons by plane waves.\,\footnote{Coulomb distortion of charged lepton wave functions is discussed below.} The incident and outgoing lepton energies are $\varepsilon_l$ and $\varepsilon_{l'}$, and their momenta are ${\bf p}_l$ and ${\bf p}_{l'}$, respectively. We define the three-momentum transfer as ${\bf q}= {\bf p}_{l'} - {\bf p}_l$ and denote the scattering angle by $\theta$. The energy transferred to the nucleus is $\omega = \varepsilon_l - \varepsilon_{l'}$.

In the Donnelly–Walecka formalism, the parent state $\ket{J_i\pi_i}$ and daughter state $\ket{J_f\pi_f}$ have definite angular momentum and parity. The multipole expansion of the leptonic weak current matrix elements gives the differential cross section for reaction~\eqref{SemLept_reaction} in the form\,\footnote{Nuclear recoil can be neglected when the incident lepton energy and nuclear excitation energy are small compared with the rest energy of a nucleus of mass $M_A$, as discussed in Ref.~\cite{Akhiezer_1989}. The leading recoil correction to the density of final states is the factor
\begin{equation}\label{recoil_factor}
f_R=\left[1 + \frac{\varepsilon_l p_{l^\prime} - \varepsilon_{l^\prime} p_l\cos\theta}{p_{l^\prime} M_A c^2}\right]^{-1}\approx \left[1 + \frac{2\varepsilon_l \sin^2(\theta/2)}{M_Ac^2}\right]^{-1},
\end{equation}
which multiplies the right-hand side of Eq.~\eqref{sigma_if_general}.}:
\begin{align}
\label{sigma_if_general}
 \frac{d\sigma_{if}(\varepsilon_l)}{d\cos\theta} =& \frac{2(G^\prime_F)^2}{\hbar^4c^4}S_l\left(\frac{\varepsilon_l}{p_l}\right)p_{l'} \varepsilon_{l'} \notag\\&\times\biggl\{\sum_{J\ge 0}\eta_J^{CL}(if) + \sum_{J\ge 1}\eta_J^T(if)\biggr\},
\end{align}
where the angular momentum selection rule $|J_i-J_f|\le J\le J_i+J_f$ restricts the sum over $J$. We define the weak coupling for charged and neutral currents as
\begin{equation}
G^\prime_F=\begin{cases}
G_FV_{\rm ud} & (\text{for charged currents}),\\
G_F         & (\text{for neutral currents}),
\end{cases}
\end{equation}
Here $G_F/(\hbar c)^3\approx 1.166 \cdot 10^{-5}~\text{GeV}^{-2}$~\cite{Beringer_PRD86} is the Fermi constant, and $V_{\rm ud}=0.9740$~\cite{Beringer_PRD86} is the Cabibbo–Kobayashi–Maskawa matrix element for the strangeness-conserving charged nuclear current. The factor $S_l = 1/2$ for $l= e^\pm$ accounts for averaging over the spin states of the incident electron or positron. For $l=\nu,\,\bar\nu$, $S_l=1$.

The multipole functions $\eta_J^{CL,T}$ in Eq.~\eqref{sigma_if_general} are determined by the reduced matrix elements of the nuclear current multipoles:
\begin{subequations}
\label{eta}
\begin{multline}
\label{eta_CL}
\eta_J^{CL}(if) =  \frac{1}{2J_i+1}\notag \\ \times \left\{v_{LL}|\rmatrixe{J_f}{\mathcal{\hat L}_J}{J_i}|^2 +
v_{CC}|\rmatrixe{J_f}{\mathcal{\hat M}_J}{J_i}|^2~ \right.\\
\left. +~ v_{CL} 2\mathrm{Re}\bigl(\rmatrixe{J_f}{\mathcal{\hat L}_J}{J_i}\rmatrixe{J_f}{\mathcal{\hat M}_J}{J_i}^*\bigr)\right\},\tag{\theequation $\text{a}$}
\end{multline}
\begin{multline}
\label{eta_T}
\eta_J^T(if) = \frac{1}{2J_i+1}\notag \\ \times\left\{ v_{TT}
\bigl(|\rmatrixe{J_f}{\mathcal{\hat T}^\mathrm{mag}_J}{J_i}|^2 + |\rmatrixe{J_f}{\mathcal{\hat T}^\mathrm{el}_J}{J_i}|^2 \bigr)\right.\\
\left.+~ v_{TT'}2\mathrm{Re}\bigl(\rmatrixe{J_f}{\mathcal{\hat T}^\mathrm{mag}_J}{J_i}\rmatrixe{J_f}{\mathcal{\hat T}^\mathrm{el}_J}{J_i}^*\bigr)\right\}.\tag{\theequation $\text{b}$}
\end{multline}
\end{subequations}
The charge multipole operator $\mathcal{\hat M}_{JM}$ comes from the time component of the weak nuclear current. The spatial components give the longitudinal ($\mathcal{\hat L}_{JM}$), transverse electric ($\mathcal{\hat T}^\mathrm{el}_{JM}$), and transverse magnetic ($\mathcal{\hat T}^\mathrm{mag}_{JM}$) multipole opeerators (see Eq.~(45.13) in Ref.~\cite{Walecka2004}). The kinematic factors $v_{LL}$, $v_{CC}$, and the other factors result from averaging products of lepton current matrix elements over lepton polarizations. Table~\ref{sum_lept} lists these factors in a form suitable for numerical evaluation. For charge-exchange reactions, we use
\begin{align}
\label{abc_def}
   a \equiv \frac{p_ec}{\varepsilon_e}=\sqrt{1 - \left(\frac{m_e c^2}{\varepsilon_e}\right)^2},\notag\\[-2mm] \\[-2mm]\notag b \equiv \frac{\varepsilon_e\varepsilon_\nu a^2}{(q\hbar c)^2},~~~c \equiv\frac{(m_ec^2)^2}{\varepsilon_e (q\hbar c)},
 \end{align}
where $q$ is the magnitude of the three-momentum transfer:
 \begin{align}
\label{qhc1}
q\hbar c =& \sqrt{E^2_{if} + 2\varepsilon_e\varepsilon_{\nu}(1-a\cos\theta) - (m_ec^2)^2}=\notag \\
=&\sqrt{(\varepsilon_\nu-p_e c)^2 + 4\varepsilon_\nu p_e c\sin^2\left(\theta/2\right)},
 \end{align}
Here $E_{if}=\omega$ is the nuclear transition energy from state $i$ to state $f$. Neglecting the electron mass ($\varepsilon_e\gg m_e c^2$) gives $a=1$ and $c=0$, and the charge-exchange kinematic factors take the same form as the charge-neutral factors. In this limit,
\begin{equation}
\label{qhc2}
q\hbar c = \sqrt{E^2_{if} + 4\varepsilon_\nu\varepsilon_{\nu'}\sin^2\left(\theta/2\right)}.
\end{equation}
The kinematic factor $v_{TT'}$ changes sign between neutrino and antineutrino reactions (see Table~\ref{sum_lept}).

\begin{table*}
  \caption{Kinematic factors in the multipole functions $\eta_J^{CL,T}$~\eqref{eta}. The second column gives the products of lepton current matrix elements in the notation of Ref.~\cite[Table~2]{Walecka_1975} (see also Ref.~\cite[Table~46.2]{Walecka2004}). The quantities $a,b,c$ are defined in Eq.~\eqref{abc_def}. The sign factor is $S=-1$ for neutrino reactions and $+1$ for antineutrino reactions. The squared four-momentum transfer is $q^2_\mu = q^2-\omega^2$.}
  \centering
  \begin{tabular}{|c|c|c|c|}
    \hline
      \multirow{3}{20mm}{\centering Kinematic factor} &
      \multirow{3}{25mm}{\centering Lepton current combinations} &
      \multirow{3}{44mm}{\centering   Charge-exchange reactions} &
      \multirow{3}{44mm}{\centering Charge-neutral  reactions } \rule[0pt]{0pt}{9pt}\\[1mm]
& & & \\
& & & \\
      \hline \rule[-6mm]{0mm}{15mm}
    $v_{TT}$ & $\frac12(\bm{l\cdot l^*}-l_3l^*_3)$ & $1- a\cos\theta + b\sin^2\theta$   & $\dfrac{q^2_\mu}{q^2}\cos^2\Bigl(\dfrac{\theta}{2}\Bigr) + 2\sin^2\Bigl(\dfrac{\theta}{2}\Bigr)$
        \\  \hline \rule[-6mm]{0mm}{15mm}
    $v_{TT'}$ & $-\frac{i}{2}(\bm{l\times l^*})_3$ & $S\Bigl[\dfrac{\varepsilon_l\!+\!\varepsilon_{l^\prime}}{q\hbar c}(1\!-\!a\cos\theta)\!-\!c\Bigr]$  &
    $2S\sin\Bigl(\dfrac{\theta}{2}\Bigr)\Bigl[1-\dfrac{\omega^2}{q^2}\cos^2\Bigl(\dfrac{\theta}{2}\Bigr) \Bigr]^{1/2}$
       \\ \hline  \rule[-6mm]{0mm}{15mm}
    $v_{CC}$ & $l_0l^*_0$                    &  $1 + a\cos\theta$                 & $ 2\cos^2\Bigl(\dfrac{\theta}{2}\Bigr)  $
       \\ \hline  \rule[-6mm]{0mm}{15mm}
    $v_{LL}$ & $l_3l^*_3$                    & $1+ a\cos\theta - 2b\sin^2\theta$  &$\dfrac{\omega^2}{q^2}\cdot 2\cos^2\Bigl(\dfrac{\theta}{2}\Bigr)$
      \\  \hline  \rule[-6mm]{0mm}{15mm}
    $v_{CL}$ & $-l_3l^*_0$                  & $\dfrac{\omega}{q}(1+\cos\theta)+c$ & $\dfrac{\omega}{q}\cdot2\cos^2\Bigl(\dfrac{\theta}{2}\Bigr)$
      \\  \hline
  \end{tabular}\label{sum_lept}
\end{table*}

Each weak nuclear current multipole operator in Eq.~\eqref{eta} has vector and axial-vector components of opposite parity: $\mathcal{\hat M}_{JM}= \hat M_{JM}+ \hat M^5_{JM}$, $\mathcal{\hat L}_{JM} = \hat L_{JM}+ \hat L^5_{JM}$, $\mathcal{\hat T}^{\rm el}_{JM}=\hat T_{JM}^{\rm el}+ \hat T^{\rm el5}_{JM}$, and $\mathcal{\hat T}^{\rm mag}_{JM} =\hat T_{JM}^{\rm mag} + \hat T^{\rm mag5}_{JM}$. The operators $\hat M_{JM}$, $\hat L_{JM}$, $\hat T_{JM}^{\rm el}$, and $\hat T^{\rm mag5}_{JM}$ have parity $\pi=(-1)^J$, whereas $\hat M^5_{JM}$, $\hat L^5_{JM}$, $\hat T_{JM}^{\rm el5}$, and $\hat T^{\rm mag}_{JM}$ have parity $\pi=(-1)^{J+1}$. For a given $J$ and $\pi=\pi_i\pi_f$, only the component of the required parity contributes to each matrix element in Eq.~\eqref{eta}. The axial current permits $0^-$ transitions, which are absent in electromagnetic processes such as photodisintegration and electron scattering.

To obtain the multipole operators $\hat L_{JM}$, $\hat L^5_{JM}$, and the other multipoles for use with nonrelativistic nuclear wave functions, we follow Refs.~\cite{Walecka_1975,Walecka2004,Balashov_1978} and expand the free-nucleon current matrix element in powers of the inverse nucleon mass $M_N^{-1}$. We express the small component of the Dirac wave function in terms of the large component and retain terms through first order. The weak nuclear current multipole operators are then~\cite{OConnell_PRC6,Donnelly_PhR50,Chasioti_NPA829}
\begin{subequations}
\label{Mult_operators}
\begin{align}
&\hat M_{JM} = F_1M_{JM}(q{\bf x}),\tag{\theequation $\text{a}$}\\[2mm]
&\hat M^5_{JM}\! =\! -\frac{iq}{M_N}\Bigl\{F_A\Omega_{JM}(q{\bf x})\!+\! \frac12(F_A\!-\!\omega F_P)
  \Sigma^{\prime\prime}_{JM}(q{\bf x})\Bigr\},\tag{\theequation $\text{b}$}\\[2mm]
&\hat L_{JM} = - \frac{\omega}{q} \hat M_{JM}(q{\bf x}),\tag{\theequation $\text{c}$}\\[2mm]
&\hat L^5_{JM} = i\Bigl\{F_A - \frac{q^2}{2M_N}F_P\Bigr\}\Sigma^{\prime\prime}_{JM}(q{\bf x}),
\tag{\theequation $\text{d}$}\\[2mm]
&\hat T^\mathrm{el}_{JM}  = \frac{q}{M_N}\Bigl\{F_1\Delta^\prime_{JM}(q{\bf x}) + \frac12(F_1+2M_NF_2)\Sigma_{JM}(q{\bf x})\Bigr\},\tag{\theequation $\text{e}$}\\[2mm]
&\hat T^\mathrm{el5}_{JM}  = i F_A \Sigma^\prime_{JM}(q{\bf x}),\tag{\theequation $\text{f}$}\\[2mm]
&\hat T^\mathrm{mag}_{JM}\! =\! -\frac{iq}{M_N}\Bigl\{F_1\Delta_{JM}(q{\bf x})\! -\! \frac12(F_1\!+\!2M_NF_2)\Sigma^\prime_{JM}(q{\bf x})\Bigr\},\tag{\theequation $\text{g}$}\\[2mm]
&\hat T^\mathrm{mag 5}_{JM} = F_A \Sigma_{JM}(q{\bf x}).\tag{\theequation $\text{h}$}
\end{align}
\end{subequations}
The seven basis operators ($M,~\Omega,~\Delta,~\Delta^\prime,~\Sigma,~\Sigma^\prime$, $\Sigma^{\prime\prime}$) are expressed in terms of spherical Bessel functions $j_L(qx)$, scalar spherical harmonics $Y_{lm}(\Omega_x)$, and vector spherical harmonics ${\bf {\mathcal Y}}^M_{Jl1}(\Omega_x)$. Their single-particle matrix elements are tabulated in Refs.~\cite{Donnelly_ADNDT23,Donnelly_ADNDT25,Haxton_CPC179}. Both the kinematic factors and the matrix elements of the nuclear current multipoles depend on the three-momentum transfer~$q$.

The form factors $F_{X}$ ($X=1,\,2,\,A,\,P$) in Eq.~\eqref{Mult_operators} are constrained by the conserved vector current (CVC)~\cite{Gerstein_JETPh29,Feynman_PhRev109} and partially conserved axial current (PCAC)~\cite{GellMann_NuovoCim16,Nambu_PRL4} hypotheses. CVC relates the vector form factors of the charged weak current at zero momentum transfer to the isovector electromagnetic form factors: $F^\mathrm{(ch)}_{1,2}(0)=F^V_{1,2}(0)$, with
\begin{align}
  &F^V_{1}(0)=g_V=1,\\[2mm]
  &F^V_{2}(0) = \dfrac{\mu_p-\mu_n-1}{2M_N},
\end{align}
where $\mu_p=2.79$ and $\mu_n=-1.91$ are the proton and neutron magnetic moments in nuclear magnetons~\cite{Balashov_1978,Commins_1987}. For the neutral weak current, Glashow–Weinberg–Salam electroweak theory gives~\cite{Singh_NPBPrSup112,Commins_1987}
\begin{align}
F^\mathrm{(n)}_{1}(0)=\left\{\!\!\!
\begin{array}{ll}
\dfrac12(1-4\sin^2\theta_W) & (\text{protons}),\\[2mm]
-\dfrac12                  & (\text{neutrons}),
\end{array}\right.
\end{align}
\begin{align}
&F^\mathrm{(n)}_{2}(0)=\frac{1}{2M_N}\notag \\ &\times\left\{\!\!\!
\begin{array}{ll}
\dfrac12(\mu_p-1-\mu_n -4\sin^2\theta_W(\mu_p-1))\!\! & (\text{for protons}),\\[2mm]
-\dfrac12(\mu_p-1-\mu_n -4\sin^2\theta_W\mu_n)\!\!    & (\text{for neutrons}),
\end{array}\right.
\end{align}
where $\theta_W$ is the Weinberg angle ($\sin^2\theta_W=0.2325$). PCAC relates the axial and pseudoscalar form factors to pion properties and the pion–nucleon coupling. The Goldberger–Treiman relation for the charged-current axial form factor is~\cite{Walecka_1975,Commins_1987}
\begin{equation}
\label{GoldTr_rel}
  F^\mathrm{(ch)}_A(0) = - \frac{f_\pi g_{\pi N}}{\sqrt 2M_N},
\end{equation}
where $f_\pi$ is the pion decay constant, determined from the charged pion lifetime, and $g_{\pi N}$ is the pion–nucleon coupling constant. Inserting the measured values of $f_\pi$ and $g_{\pi N}$ gives a value of $F_A(0)$ in good agreement with the average from $\beta$-decay measurements~\cite{Yao_JPhysG33}:
\begin{equation}
\label{F_A}
F^\mathrm{(ch)}_A(0) = g_A = - 1.269\pm 0.003.
\end{equation}
Combining Eq.~\eqref{GoldTr_rel} with the single-pole approximation for $F_P(q^2_\mu)$
gives the relation between the charged-current pseudoscalar and axial form factors~\cite{Walecka_1975,Commins_1987}:
\begin{equation}
F^\mathrm{(ch)}_P(q^2_\mu) = \frac{2M_N F_A(q^2_\mu)}{q^2_\mu + m^2_\pi},
\end{equation}
where $m_\pi=139.57~\text{MeV}$ is the pion mass. The corresponding neutral-current form factors are~\cite{Singh_NPBPrSup112,Commins_1987}
\begin{equation}
F_A^\mathrm{(n)}(0) = \pm \frac12 F_A^\mathrm{(ch)}(0),~~ F_P^\mathrm{(n)}(q^2_\mu) = \pm \frac12 F_P^\mathrm{(ch)}(q^2_\mu),
\end{equation}
where the upper and lower signs correspond to protons and neutrons, respectively. Following Ref.~\cite{OConnell_PRC6}, we account for the $q^2_\mu$ dependence by multiplying the static values $F_{1,2}(0)$ and $F_A(0)$ by the single-nucleon form factor $f_{SN}(q^2_\mu) = [1+q^2_\mu/(855~\text{MeV})^2]^{-2}$. For the astrophysical applications considered here, $f_{SN}(q^2_\mu)\approx 1$ is an excellent approximation.

Equation~\eqref{sigma_if_general} assumes plane-wave lepton states. The nuclear Coulomb field increases the electron wave function amplitude and decreases the positron amplitude near the nucleus. It therefore enhances cross sections involving electrons and suppresses those involving positrons. We account for the distortion by multiplying Eq.~\eqref{sigma_if_general} by the Fermi function $F(\pm Z^*,\varepsilon_e)$. The charge $Z^*$ is the parent charge ($Z$) for an incident charged lepton and the daughter charge ($Z'$) for an outgoing charged lepton. The positive sign ($+$) applies to electrons and the negative sign ($-$) to positrons. Solving the Dirac equation with the Coulomb potential of a nucleus of radius $R$ gives the exact Fermi function for that potential~\cite{Behrens1982}. At low charged lepton momenta ($p_eR/\hbar\ll 1$), we use the approximation~\cite{Behrens1982,Langanke_NPA673,Kolbe_JPhysG29}
 \begin{equation}
\label{Fermi_funct}
F(Z,\varepsilon_e) = 2(1+s)\left(\frac{2p_eR}{\hbar}\right)^{2(s-1)}
\left |\frac{\Gamma(s+i\eta)}{\Gamma(2s+1)}\right |^2 {\rm e}^{\pi\eta},
\end{equation}
where $s=\sqrt{1-(\alpha Z)^2}$, $\eta = \alpha Z \varepsilon_e/(cp_e)$, $\alpha=e^2/(\hbar c)$ is the fine-structure constant, and $\Gamma(z)$ is the gamma function. At high lepton energies, we use the effective momentum approximation~\cite{Engel_PRC57,Kolbe_JPhysG29,Paar_PRC77}, replacing the lepton energy and momentum with
\begin{align}
\label{eff_m_app}
\varepsilon^{\rm eff}_e = \varepsilon_e - V^{\rm eff}_C,~~~
p^{\rm eff}_e c = \sqrt{(\varepsilon^{\rm eff}_e)^2 - (m_ec^2)^2},
\end{align}
where $V^{\rm eff}_C$ is the effective Coulomb potential. Reference~\cite{Aste_EPJA33} found good agreement with exact Dirac solutions for $V^{\rm eff}_C=4V_C(0)/5$, where $V_C(0)=\mp 3 Z e^2/(2R)$ is the Coulomb potential energy at the nuclear center.

Equation~\eqref{sigma_if_general} gives the exclusive differential cross section for a transition from nuclear state~$i$ to state~$f$. For a given initial state, we obtain the inclusive cross section by summing over all final states $f$ with $E_{if}\le \varepsilon_l - m_{l'}c^2$ and integrating over the scattering angle. In hot stellar matter, excited nuclear states are thermally populated. We obtain the cross section for reaction~\eqref{SemLept_reaction} by averaging the inclusive cross section over the thermally populated initial states:
\begin{multline}
\label{sigmaET}
\sigma(\varepsilon_l,T) =\sum_{if} p_i(T) \sigma_{if}(\varepsilon_l) \\ =
\frac{2(G^\prime_F)^2}{\hbar^4c^4}S_l\left(\frac{\varepsilon_l}{p_l}\right)
\int\limits^{\varepsilon_l-m_{l'}c^2}_{-\infty} \!\!\!\!\!dE\,\varepsilon_{l'}p_{l'}\int^{1}_{-1}\!\!d(\cos\theta) \\ \times
\biggl\{\sum_{J\ge 0}\eta_J^{CL}(E,T)\! + \!\!\sum_{J\ge 1}\eta_J^T(E,T)\biggr\},
\end{multline}
where $\varepsilon_{l'}=\varepsilon_l-E$. At fixed kinematics, all temperature dependence enters through the charge–longitudinal and transverse multipole functions
\begin{align}
\label{CLT}
\eta_J^{CL, T}(E,T)=\sum_{if}p_i(T)\eta_J^{CL,T}(if)\delta(E-E_{if}).
\end{align}
Using $\eta_J^{CL,T}(if)$ from Eq.~\eqref{eta}, we write $\eta_J^{CL, T}(E,T)$ in terms of the spectral densities of the charge ($\mathcal{\hat M}_J$), longitudinal ($\mathcal{\hat L}_J$), transverse electric ($\mathcal{\hat T}^\mathrm{el}_J$), and transverse magnetic ($\mathcal{\hat T}^\mathrm{mag}_J$) multipole operators:
\begin{align}
\label{etaCL_T}
\eta^J_{CL}(E,T) =& v_{LL} S_{\mathcal{L}_J\mathcal{L}_J}  + v_{CC} S_{\mathcal{M}_J\mathcal{M}_J} \notag \\&+
v_{CL} 2\,{\rm Re}\,\{S_{\mathcal{M}_J\mathcal{L}_J}\}
\end{align}
and
\begin{align}
\label{etaT_T}
\eta^J_{T}(E,T) =& v_{TT}\bigl[S_{\mathcal{T}^{\rm mag}_J \mathcal{T}^\mathrm{mag}_J} +
S_{\mathcal{T}^{\rm el}_J \mathcal{T}^{\rm el}_J} \bigr] \notag \\& +
v_{TT'} 2\,{\rm Re}\,\{S_{\mathcal{T}^{\rm mag}_J \mathcal{T}^{\rm el}_J} \}.
\end{align}
The kinematic factors are independent of temperature, and the spectral densities $S_{ A_{J} B_{J}}(E,T)$ are defined in Eq.~\eqref{S_AB_spher}. Thus, in the statistical approach, the nuclear structure input to the thermally averaged cross sections consists of the spectral densities of the $q$-dependent multipole operators in Eq.~\eqref{Mult_operators}. The Fermi function~\eqref{Fermi_funct} accounts for Coulomb distortion, and the factor $f_R$~\eqref{recoil_factor} accounts for nuclear recoil.

The $q$ dependence of the multipole operators~\eqref{Mult_operators} simplifies the cross section $\sigma(\varepsilon_l,T)$ at low incident lepton energies. For $\varepsilon_l \lesssim 10~\text{MeV}$ and nuclei with $A=50{-}80$ ($R\approx 5~\text{fm}$), we use the long-wavelength approximation $qR\ll 1$, based on the kinematic estimate $q_{\max}=(2\varepsilon_l-E_{if})/\hbar c$. Using the small-argument form of the spherical Bessel function
\begin{equation}
j_J(qx)\approx \frac{(qx)^J}{(2J+1)!!}~~\mathrm{for}~~qx\ll 1
\end{equation}
and taking the nonrelativistic limit for the nucleons, we find that only allowed Fermi ($J^\pi=0^+$) and Gamow–Teller ($J^\pi=1^+$) transitions contribute as $q\to 0$~\cite{Walecka_1975,Walecka2004}. For charge-exchange reactions, the relevant current multipoles reduce to
\begin{align}
 \hat M_{00} &= \frac{1}{\sqrt{4\pi}} g_V\sum_{j=1}^A t_\pm^{(j)}= \frac{1}{\sqrt{4\pi}} {\rm F}_\pm,
 \end{align}
 \begin{align}
\label{allowed_GT_pm}
 \hat L^5_{1M}&=\frac{1}{\sqrt2}\hat T^\text{el5}_{1M} \notag \\ &=\frac{i}{\sqrt{12\pi}}g_A\sum_{j=1}^A t_\pm^{(j)}{\bm\sigma}_{M}^{(j)} = \frac{i}{\sqrt{12\pi}} {\rm GT}_\pm.
\end{align}
In the charge-neutral channel, $\hat M_{00}$ contributes only to elastic neutrino and antineutrino scattering. Since $F_1(0)\approx 0$ for protons, we obtain
\begin{equation}
\hat M_{00} \approx -\frac{1}{2\sqrt{4\pi}}\hat N,
\end{equation}
where $\hat N$ is the neutron number operator. In the long-wavelength limit, inelastic neutrino and antineutrino scattering therefore proceeds only through $J^\pi=1^+$ multipoles proportional to the neutral-current Gamow–Teller operator:
\begin{align}
\label{allowed_GT_0}
\hat L^5_{1M}&=\frac{1}{\sqrt2}\hat T^\text{el5}_{1M}=\frac{i}{\sqrt{12\pi}}g_A\sum_{j=1}^A t_0^{(j)}{\bm\sigma}_{M}^{(j)}=
\frac{i}{\sqrt{12\pi}} {\rm GT}_0,
\end{align}
where $t_0=\tau_3/2$ is the isospin projection operator.

Inserting these multipoles into Eq.~\eqref{sigmaET} and integrating over the scattering angle gives the following long-wavelength cross sections for hot nuclei:
\begin{itemize}
\item Electron or positron capture:
\begin{align}
\label{allowed_ecT}
&\sigma(\varepsilon_e,T)=\frac{(G_{\rm F}V_{\rm ud})^2}{2\pi(\hbar c)^4}\left(\frac{\varepsilon_e}{p_ec}\right)F(\pm Z,\varepsilon_e)\notag\\
&\times\int_{-\infty}^{\varepsilon_e}(\varepsilon_e-E)^2 \left[S_{{\rm F}_\pm}(E,T) + S_{{\rm GT}_\pm}(E,T)\right]dE;
\end{align}
\item Electron neutrino or electron antineutrino absorption:
\begin{align}
\label{allowed_ncT}
\sigma(\varepsilon_\nu,T)=&\frac{(G_{\rm F}V_{\rm ud})^2}{\pi(\hbar c)^4}\int_{-\infty}^{\varepsilon_\nu-m_ec^2}F(\pm Z\pm 1,\varepsilon_e)(\varepsilon_e p_ec)\notag\\ &\times\left[S_{\text{F}_\pm}(E,T) + S_{\text{GT}_\pm}(E,T)\right]dE,
\end{align}
where $\varepsilon_e = \varepsilon_\nu-E$ and $p_ec=(\varepsilon_e^2-m_e^2c^4)^{1/2}$;
\item Inelastic neutrino or antineutrino scattering:
\begin{equation}
\label{allowed_nscT}
\sigma(\varepsilon_\nu,T)=\frac{G_{\rm F}^2}{\pi(\hbar c)^4}\int\limits_{-\infty}^{\varepsilon_\nu}
 (\varepsilon_\nu-E)^2  S_{{\rm GT}_0}(E,T)dE.
\end{equation}
\end{itemize}
In this limit, the cross sections depend on nuclear structure through the temperature-dependent strength functions~\eqref{Strength_F_def} of the Fermi and Gamow–Teller operators.

The derivation of Eqs.~\eqref{sigmaET} and~(\ref{allowed_ecT}--\ref{allowed_nscT}) for the temperature-dependent cross section $\sigma(\varepsilon_l,T)$ from Eq.~\eqref{sigma_if_general} requires no additional assumptions about the spectral densities or strength functions. In TQRPA, these quantities are expressed in terms of reduced matrix elements of the multipole operators between the thermal vacuum and thermal one-phonon states [Eqs.~(\ref{Ampl_TQRPA_ch.n}),~(\ref{ampl_ph_n_to_p}), and~(\ref{ampl_ph_p_to_n})]. Substituting the TQRPA spectral densities into Eq.~\eqref{sigmaET} and integrating over $E$ gives the multipole expansion of the total cross section $\sigma(\varepsilon_l,T)$ as a sum over individual thermal one-phonon states:
\begin{subequations}
\label{sigmaET_exp}
\begin{align}
&\sigma(\varepsilon_l,T) = \sum_{Jk}\sigma_{Jk}(\varepsilon_l,T)=\frac{2(G^\prime_F)^2}{\hbar^4c^4}S_l\left(\frac{\varepsilon_l}{p_l}\right)\notag \\&\times\sum_{Jk}\,\varepsilon_{l'}p_{l'}\int^{1}_{-1}\!\!d(\cos\theta) \Bigl\{\eta_J^{CL}(k,T) + \eta_J^T(k,T)\Bigr\},
\tag{\theequation $\text{a}$}
\end{align}
where
\begin{multline}
\label{etaT_CL}
\eta_J^{CL}(k,T) = v_{LL}\bigl|\rmatrixe{Jk}{\mathcal{\hat L}_J}{\psi_0(T)}\bigr|^2  \\ +
v_{CC}\bigl|\rmatrixe{Jk}{\mathcal{\hat M}_J}{\psi_0(T)}\bigr|^2  \\
+ v_{CL} 2\mathrm{Re}\bigl(\rmatrixe{Jk}{\mathcal{\hat L}_J}{\psi_0(T)}\rmatrixe{Jk}{\mathcal{\hat M}_J}{\psi_0(T)}^*\bigr)\tag{\theequation $\text{b}$}
\end{multline}
and
\begin{multline}
\label{etaT_T2}
\eta_J^T(k,T) =  v_{TT}
\Bigl(\bigl|\rmatrixe{Jk}{\mathcal{\hat T}^\mathrm{mag}_J}{\psi_0(T)}\bigr|^2 \\ + \bigl|\rmatrixe{Jk}{\mathcal{\hat T}^\mathrm{el}_J}{\psi_0(T)}\bigr|^2 \Bigr)~ \\ + v_{TT'}2\mathrm{Re}\bigl(\rmatrixe{Jk}{\mathcal{\hat T}^\mathrm{mag}_J}{\psi_0(T)}\rmatrixe{Jk}{\mathcal{\hat T}^\mathrm{el}_J}{\psi_0(T)}^*\bigr).
\tag{\theequation $\text{c}$}
\end{multline}
\end{subequations}
The sum includes all nontilde and tilde one-phonon states with transition energies below the kinematic limit $\varepsilon_l-m_{l'}c^2$. At $T\ne0$, transitions to negative-energy one-phonon states give a nonzero $\sigma(\varepsilon_l,T)$ even at arbitrarily low incident lepton energies. At zero temperature, TQRPA reduces to QRPA, and Eq.~\eqref{sigmaET_exp} gives the cross section for semileptonic reactions on the nuclear ground state.

\section{Conclusion}

We developed a thermodynamically consistent method for calculating spectral densities and strength functions of hot nuclei in the grand canonical ensemble. The method combines the superoperator formalism with the equation-of-motion technique. With the revised definition of right fermionic superoperators in Liouville space, the phase factor in the thermal state condition depends only on whether the superoperator is fermion-like or boson-like. We also derived relations that connect the matrix elements and vacuum expectation values of a superoperator to those of its tilde conjugate.

For a nuclear model with a separable residual interaction in the particle–hole channel, we derived the thermal quasiparticle random-phase approximation (TQRPA) equations for charge-neutral and charge-exchange one-phonon states in hot nuclei. We showed that the model-independent Ikeda sum rule holds within this approximation. To go beyond the random-phase approximation, we coupled one- and two-phonon configurations using the quasiparticle–phonon nuclear model Hamiltonian. We showed that preserving detailed balance when one-phonon states fragment requires redefining the thermal phonon vacuum.

We formulated a statistical approach to calculating cross sections for semileptonic weak reactions on hot nuclei by combining the superoperator formalism with the Donnelly–Walecka method for the multipole expansion of the weak nuclear current.

This work was supported by Grant No. 075-10-2020-117 from the Ministry of Science and Higher Education of the Russian Federation.

\appendix

\section{Determination of the functions $\alpha(m,n)$ and $\beta(m,n)$\label{SuperOper_Details}}

For the right superoperators defined in Eq.~\eqref{tilde_gen1}, the relations $[\,\cev a_i,\cev a_j]_\sigma = 0$ and $[\,\cev a^\dag_i,\cev a^\dag_j]_\sigma = 0$ hold for any choice of $\alpha(m,n)$ and $\beta(m,n)$. For $i\ne j$, the condition $[\,\cev a_i,\cev a^\dag_j]_\sigma = 0$, together with the products
\begin{align}
 & \cev a_i\,\cev a^\dag_j \kett{mn} =\alpha(m,n+1)\beta(m,n)\kett{\ket{m}\bra{n}a_ja^\dag_i},\notag\\[-2mm]
\\[-2mm]
 & \cev a^\dag_j\,\cev a_i\kett{mn} = \beta(m,n-1)\alpha(m,n)\kett{\ket{m}\bra{n}a^\dag_i a_j}\notag
\end{align}
gives
\begin{equation}
  \alpha(m,n)\beta(m,n-1)=\alpha(m,n+1)\beta(m,n).
\end{equation}
Using this relation in the diagonal condition $[\,\cev a_j,\cev a^\dag_j]_\sigma = 1$ yields
\begin{equation}
\label{SO_cond1}
  \alpha(m,n)\beta(m,n-1)=1.
\end{equation}
Thus, $\cev a^\dag_j\, \cev a_j$ is the occupation-number superoperator for mode $j$, as in Eq.~\eqref{right_PN_oper}.

Next, we consider products of left and right superoperators:
\begin{align}
 & \cev a_j\vecd{a}{i} \kett{mn} = \alpha(m+1,n)\kett{a^\dag_i\ket{m}\bra{n}a^\dag_j},\notag\\[-2mm]
\\[-2mm]
 & \vecd{a}{i}\,\cev a_j\kett{mn} = \alpha(m,n)\kett{a^\dag_i\ket{m}\bra{n}a^\dag_j},\notag
\end{align}
The condition $[\,\cev a_j,\vecd{a}{i}]_\sigma=0$ gives the recurrence
\begin{equation}
  \alpha(m+1,n) = -\sigma \alpha(m,n),
\end{equation}
which yields
\begin{equation}
\label{SO_cond2}
 \alpha(m,n) = (-\sigma)^m \alpha(0,n).
\end{equation}
The condition $[\,\cev a_j,\vecc{a}_i]_\sigma=0$ gives the same result. Similarly, the conditions $[\,\cev a^\dag_j,\vecd{a}{i}]_\sigma=0$ and $[\,\cev a^\dag_j,\vecc a_i]_\sigma=0$ give
\begin{equation}
  \beta(m+1,n) = -\sigma \beta(m,n)
\end{equation}
and hence
\begin{equation}
\label{SO_cond3}
 \beta(m,n) = (-\sigma)^m \beta(0,n).
\end{equation}

To impose Hermitian conjugation, we compare the following matrix elements:
\begin{align}
&\braakett{m_1n_1|\,\cev a^\dag_i|m_2n_2}=\beta(m_2,n_2) \delta_{m_1m_2}\braket{n_2|a_i|n_1}\notag\\
& = \beta(m_2,n_2) \delta_{m_1m_2}\delta_{n_1,n_2+1}\braket{n_2|a_i|n_1}
\end{align}
and
\begin{multline}
\braakett{m_2n_2|\,\cev a_i|m_1n_1}=\alpha(m_1,n_1) \delta_{m_1m_2}\braket{n_1|a^\dag_i|n_2}\\
= \alpha(m_1,n_1) \delta_{m_1m_2}\delta_{n_1,n_2+1}\braket{n_1|a^\dag_i|n_2}\\
= \alpha(m_2,n_2+1) \delta_{m_1m_2}\delta_{n_1,n_2+1}\braket{n_1|a^\dag_i|n_2}.
\end{multline}
The  condition $\braakett{m_1n_1|\,\cev a^\dag_i|m_2n_2}= \braakett{m_2n_2|\,\cev a_i|m_1n_1}^*$ therefore requires
\begin{equation}
\label{SO_cond4}
  \beta(m,n) = \alpha^*(m,n+1).
\end{equation}

The final condition on p.~\pageref{ca_condition} fixes the coefficient on the diagonal $m=n$. Since
\begin{equation}
\braakett{mn|\,\cev a^\dag_j|I} = \beta(m,m) \braket{m|a_j|n}
\end{equation}
and $\braakett{mn|a_j} = \braket{m|a_j|n}$, the condition $\cev a^\dag_j\kett{I}  = c\kett{a_j}$ gives
\begin{equation}
\label{SO_cond5}
\beta(m,m)=c.
\end{equation}

Combining Eqs.~\eqref{SO_cond5} and~\eqref{SO_cond3}, we obtain
\begin{equation}
\beta(m,n) = c(-\sigma)^{m+n}.
\end{equation}
The adjoint relation~\eqref{SO_cond4} then gives
\begin{equation}
\alpha(m,n) = c^*(-\sigma)^{m+n+1},
\end{equation}
and substituting these expressions into Eq.~\eqref{SO_cond1} gives $cc^*=1$. Thus, $c$ is a phase factor.

\section{Secular equation for charge-neutral thermal phonons\label{secular_Ch.N}}

The commutation relations for charge-neutral thermal phonons give three conditions in addition to Eq.~\eqref{ort_1}:
\begin{itemize}
\item The condition $[Q_{JMi},Q_{JMi'}]=0$ gives
\begin{multline}
\label{ort_2}
\sum_{j_1 j_2}\Bigl\{\bigl( \psi^{J i}_{j_1j_2}\phi^{J i'}_{j_1j_2} - \phi^{J i}_{j_1j_2}\psi^{J i'}_{j_1j_2}\bigr)\\[1mm]
+\bigl( \widetilde\psi^{J i}_{j_1j_2}\widetilde\phi^{J i'}_{j_1j_2} - \widetilde\phi^{J i}_{j_1j_2}\widetilde\psi^{J i'}_{j_1j_2}\bigr)
+\bigl( \eta^{J i}_{j_1j_2}\xi^{J i'}_{j_1j_2} - \xi^{J i}_{j_1j_2} \eta^{J i'}_{j_1j_2}\bigr)\\[1mm]
+\bigl( \widetilde\eta^{J i}_{j_1j_2}\widetilde\xi^{J i'}_{j_1j_2}  - \widetilde\xi^{J i}_{j_1j_2}\widetilde\eta^{J i'}_{j_1j_2} \bigr)\Bigr\}=0;
\end{multline}
\item The condition $[Q_{JMi},\wt Q^\dag_{JMi'}]=0$ gives
\begin{multline}
\label{ort_3}
\sum_{j_1 j_2}\Bigl\{\bigl( \psi^{J i}_{j_1j_2}\wt\psi^{J i'}_{j_1j_2} - \phi^{J i}_{j_1j_2}\wt\phi^{J i'}_{j_1j_2}\bigr)\\[1mm]
+\bigl( \widetilde\psi^{J i}_{j_1j_2}\psi^{J i'}_{j_1j_2} - \widetilde\phi^{J i}_{j_1j_2}\phi^{J i'}_{j_1j_2}\bigr)
+\bigl( \eta^{J i}_{j_1j_2}\wt\eta^{J i'}_{j_1j_2} - \xi^{J i}_{j_1j_2}\wt \xi^{J i'}_{j_1j_2}\bigr)\\[1mm]
+\bigl( \widetilde\eta^{J i}_{j_1j_2}\eta^{J i'}_{j_1j_2} - \widetilde\xi^{J i}_{j_1j_2}\xi^{J i'}_{j_1j_2}\bigr)\Bigr\}= 0;
\end{multline}

\item The condition $[Q_{JMi},\wt Q_{JMi'}]=0$ gives
\begin{multline}
\label{ort_4}
\sum_{j_1 j_2}\Bigl\{\bigl( \psi^{J i}_{j_1j_2}\wt\phi^{J i'}_{j_1j_2} - \phi^{J i}_{j_1j_2}\wt\psi^{J i'}_{j_1j_2}\bigr)\\[1mm]
+\bigl( \widetilde\psi^{J i}_{j_1j_2}\phi^{J i'}_{j_1j_2} - \widetilde\phi^{J i}_{j_1j_2}\psi^{J i'}_{j_1j_2}\bigr)
+\bigl( \eta^{J i}_{j_1j_2}\wt\xi^{J i'}_{j_1j_2} - \xi^{J i}_{j_1j_2}\wt \eta^{J i'}_{j_1j_2}\bigr)\\[1mm]
+\bigl( \widetilde\eta^{J i}_{j_1j_2}\xi^{J i'}_{j_1j_2} - \widetilde\xi^{J i}_{j_1j_2}\eta^{J i'}_{j_1j_2}\bigr)\Bigr\}= 0.
\end{multline}
\end{itemize}
In terms of the effective amplitudes~\eqref{red_ampl}, the four orthonormality conditions~(\ref{ort_1}, \ref{ort_2}--\ref{ort_4}) reduce to Eq.~\eqref{Norm_red_ampl_ChN} and
\begin{multline}
\sum_\tau{\sum_{j_1j_2}}^\tau \Bigl\{\bigl(\Psi^{Ji}_{j_1j_2}\Phi^{Ji'}_{j_1j_2}-\Phi^{Ji}_{j_1j_2}\Psi^{Ji'}_{j_1j_2}\bigr)(1-y^2_{j_1}-y^2_{j_2})\\[-1mm]
  +\bigr(\Eta^{Ji}_{j_1j_2} \Xi^{Ji'}_{j_1j_2}-\Xi^{Ji}_{j_1j_2} \Eta^{Ji'}_{j_1j_2}\bigr) (y^2_{j_2}-y^2_{j_1})\Bigr\} = 0.
\end{multline}

When both interaction channels are retained, the separable residual interaction reduces the TQRPA systems in Eqs.~(\ref{TQRPA_norm}) and~(\ref{TQRPA_anom}) to $4N$ homogeneous linear equations. For charge-neutral phonons of normal parity, the formal solution of Eq.~\eqref{TQRPA_norm} gives the following amplitude combinations:
\begin{widetext}
\begin{align}
G^{Ji}_{j_1j_2}(\tau)& = \frac{\hat J^{-2}}{(\varepsilon^{(+)}_{j_1j_2})^2-\omega^2_{Ji}}
\bigg\{\varepsilon^{(+)}_{j_1j_2}u^{(+)}_{j_1j_2} \sum\limits_k f^{(J;k)}_{j_1j_2}\Bigl(\sum\limits_{\rho=\pm1}\chi^{(m;k)}_{\rho}D^{(k)}_{Ji}(\rho\tau)\Bigr) +\omega_{Ji}u^{(-)}_{j_1j_2} \sum\limits_k f^{(JJ;k)}_{j_1j_2}\Bigl(\sum\limits_{\rho=\pm1}\chi^{(s;k)}_{\rho}D^{(k)}_{JJi}(\rho\tau)\Bigr)\bigg\},\notag\\
W^{Ji}_{j_1j_2}(\tau) &= \frac{\hat J^{-2}}{(\varepsilon^{(+)}_{j_1j_2})^2-\omega^2_{Ji}}\bigg\{\omega_{Ji}u^{(+)}_{j_1j_2}
\sum\limits_k f^{(J;k)}_{j_1j_2}\Bigl(\sum\limits_{\rho=\pm1}\chi^{(m;k)}_{\rho}D^{(k)}_{Ji}(\rho\tau)\Bigr)+\varepsilon^{(+)}_{j_1j_2}u^{(-)}_{j_1j_2}\sum\limits_k f^{(JJ;k)}_{j_1j_2}\Bigl(\sum\limits_{\rho=\pm1}\chi^{(s;k)}_{\rho}D^{(k)}_{JJi}(\rho\tau)\Bigr)\bigg\},\notag\\[-2mm] \\[-2mm]
T^{Ji}_{j_1j_2}(\tau) &= \frac{\hat J^{-2}}{(\varepsilon^{(-)}_{j_1j_2})^2-\omega^2_{Ji}}
\bigg\{\varepsilon^{(-)}_{j_1j_2}v^{(-)}_{j_1j_2} \sum\limits_k f^{(J;k)}_{j_1j_2}\Bigl(\sum\limits_{\rho=\pm1}\chi^{(m;k)}_{\rho}D^{(k)}_{Ji}(\rho\tau)\Bigr)
+\omega_{Ji}v^{(+)}_{j_1j_2}\sum\limits_k f^{(JJ;k)}_{j_1j_2}\Bigl(\sum\limits_{\rho=\pm1}\chi^{(s;k)}_{\rho}D^{(k)}_{JJi}(\rho\tau)\Bigr)\bigg\},\notag\\
S^{Ji}_{j_1j_2}(\tau) &= \frac{\hat J^{-2}}{(\varepsilon^{(-)}_{j_1j_2})^2-\omega^2_{Ji}}
\bigg\{\omega_{Ji}v^{(-)}_{j_1j_2}\sum\limits_k f^{(J;k)}_{j_1j_2}\Bigl(\sum\limits_{\rho=\pm1}\chi^{(m;k)}_{\rho}D^{(k)}_{Ji}(\rho\tau)\Bigr)+\varepsilon^{(-)}_{j_1j_2}v^{(+)}_{j_1j_2}\sum\limits_k f^{(JJ;k)}_{j_1j_2}\Bigl(\sum\limits_{\rho=\pm1}\chi^{(s;k)}_{\rho}D^{(k)}_{JJi}(\rho\tau)\Bigr)\bigg\}.\notag
\end{align}
\end{widetext}
Substituting these expressions into Eq.~\eqref{D_ch.n} gives $4N$ homogeneous equations for $D^{(k)}_{Ji}(\tau)$ and $D^{(k)}_{JJi}(\tau)$ ($1\le k\le N$, $\tau =p,\,n$). In matrix form, the system reads
\begin{equation}
\label{Eq_for_normal}
\left(
\begin{array}{ll}
\mathbb{M}_{mm}-1 & \mathbb{M}_{ms} \\
\mathbb{M}_{sm}   & \mathbb{M}_{ss}-1 \\
\end{array}\right)
\left(
\begin{array}{c}
\mathbb{D}_J \\
\mathbb{D}_{JJ}\\
\end{array}\right)=0.
\end{equation}
The $2N$-dimensional vectors $\mathbb{D}_J$ and $\mathbb{D}_{JJ}$ are assembled from the proton–neutron blocks
\begin{align*}
\mathbb{D}^{(k)}_{J}\!=\!\left(\begin{array}
{c}D^{(k)}_{J}(p)\\[2mm]
D^{(k)}_{J}(n)\\\end{array} \right)\!,~
\mathbb{D}^{(k)}_{JJ}\!=\!\left(\begin{array}
{c}D^{(k)}_{JJ}(p)\\[2mm]
D^{(k)}_{JJ}(n)\\ \end{array} \right)\!,~ (1\le k \le N),\\[-2mm]
\end{align*}
while each $\mathbb{M}_{\alpha\beta}$ ($\alpha,\beta = m,s$) is a $2N\times2N$ matrix built from $2\times2$ blocks:
\begin{align*}
\mathbb{M}^{kk'}_{\alpha\beta} =
\left(
\begin{array}{cc}
\chi_{+1}^{(\beta;k')}\mathcal{X}^{(J;kk')}_{\alpha\beta;p}(\omega)& \chi_{-1}^{(\beta;k')}\mathcal{X}^{(J;kk')}_{\alpha\beta;p}(\omega) \\[2mm]
\chi_{-1}^{(\beta;k')}\mathcal{X}^{(J;kk')}_{\alpha\beta;n}(\omega)& \chi_{+1}^{(\beta;k')}\mathcal{X}^{(J;kk')}_{\alpha\beta;n}(\omega) \\
\end{array}\right), \\[0mm] \\ (1\le k,k'\le N).
\end{align*}
The functions of $\omega$ entering these blocks are
\begin{widetext}
\begin{align}
&\mathcal{X}^{(J;kk')}_{mm;\tau}(\omega) = \hat J^{-2}{\sum_{j_1j_2}}^\tau f^{(J;k)}_{j_1j_2}f^{(J;k')}_{j_1j_2}
\Biggl\{\frac{\varepsilon^{(+)}_{j_1j_2}(u^{(+)}_{j_1j_2})^2} {(\varepsilon^{(+)}_{j_1j_2})^2-\omega^2}
(1-y^2_{j_1}-y^2_{j_2})+ \frac{\varepsilon^{(-)}_{j_1j_2}(v^{(-)}_{j_1j_2})^2}{(\varepsilon^{(-)}_{j_1j_2})^2-\omega^2}
(y^2_{j_2}-y^2_{j_1})\Biggr\},\notag\\[1mm]
&\mathcal{X}^{(J;kk')}_{ss;\tau}(\omega)  = \hat J^{-2}{\sum_{j_1j_2}}^\tau f^{(JJ;k)}_{j_1j_2}f^{(JJ;k')}_{j_1j_2}
\Biggl\{\frac{\varepsilon^{(+)}_{j_1j_2}(u^{(-)}_{j_1j_2})^2}{ (\varepsilon^{(+)}_{j_1j_2})^2 -\omega^2}
(1-y^2_{j_1}-y^2_{j_2})+ \frac{\varepsilon^{(-)}_{j_1j_2}(v^{(+)}_{j_1j_2})^2}{ (\varepsilon^{(-)}_{j_1j_2})^2-\omega^2}
(y^2_{j_2}-y^2_{j_1})\Biggr\},
\label{MatEl_normal}\\[1mm]
&\mathcal{X}^{(J;kk')}_{ms;\tau}(\omega) = \hat J^{-2}\omega{\sum_{j_1j_2}}^\tau f^{(J;k)}_{j_1j_2}f^{(JJ;k')}_{j_1j_2}
\Biggl\{\frac{u^{(+)}_{j_1j_2}u^{(-)}_{j_1j_2}}{ (\varepsilon^{(+)}_{j_1j_2})^2-\omega^2}(1-y^2_{j_1}-y^2_{j_2})+
\frac{v^{(+)}_{j_1j_2}v^{(-)}_{j_1j_2}}{ (\varepsilon^{(-)}_{j_1j_2})^2-\omega^2}(y^2_{j_2}-y^2_{j_1})\Biggr\}\notag
\end{align}
\end{widetext}
The remaining function is $\mathcal{X}^{(J;kk')}_{sm;\tau}(\omega)=\mathcal{X}^{(J;k'k)}_{ms;\tau}(\omega)$. Requiring a nontrivial solution of Eq.~\eqref{Eq_for_normal} gives the secular equation for the phonon energy $\omega_{Ji}$:
\begin{equation}
\label{secular_normal}
{\rm det}\,
\left(\begin{array}{ll}
\mathbb{M}_{mm}-1 & \mathbb{M}_{ms} \\
 \mathbb{M}_{sm}   & \mathbb{M}_{ss}-1 \\\end{array}\right)=0.
\end{equation}

For thermal phonons of anomalous parity, the formal solution of Eq.~\eqref{TQRPA_anom} yields the combinations that enter the secular equation:
\begin{widetext}
\begin{align}
W^{Ji}_{j_1j_2}(\tau) =& \frac{\hat J^{-2}}{(\varepsilon^{(+)}_{j_1j_2})^2-\omega^2_{Ji}}\varepsilon^{(+)}_{j_1j_2}u^{(-)}_{j_1j_2}\sum\limits_k\sum_{L=J\pm1} f^{(LJ;k)}_{j_1j_2}\Bigl(\sum\limits_{\rho=\pm1}\chi^{(s;k)}_{\rho}D^{(k)}_{LJi}(\rho\tau)\Bigr),\notag\\[-1mm]
\\[-2mm]
S^{Ji}_{j_1j_2}(\tau) =& \frac{\hat J^{-2}}{(\varepsilon^{(-)}_{j_1j_2})^2-\omega^2_{Ji}}
\varepsilon^{(-)}_{j_1j_2}v^{(+)}_{j_1j_2} \sum\limits_k\sum_{L=J\pm1} f^{(LJ;k)}_{j_1j_2}\Bigl(\sum\limits_{\rho=\pm1}\chi^{(s;k)}_{\rho}D^{(k)}_{LJi}(\rho\tau)\Bigr).\notag
\end{align}
\end{widetext}
With both spin-multipole channels included, substituting these expressions into Eq.~\eqref{D_ch.n} gives $4N$ homogeneous equations for $D^{(k)}_{J\pm1J}(\tau)$ ($1\le k\le N$, $\tau =p,\,n$):
\begin{equation}
\label{Eq_for_anomal}
\left(\begin{array}{ll}
\mathbb{M}_{J-1J-1}-1 & \mathbb{M}_{J-1J+1} \\
\mathbb{M}_{J+1J-1}   & \mathbb{M}_{J+1J+1}-1 \\
\end{array}\right)
\left(\begin{array}{c}
\mathbb{D}_{J-1J} \\
\mathbb{D}_{J+1J}\\
\end{array}\right)=0.
\end{equation}
Here each $\mathbb{M}_{LL'}$ is a $2N\times2N$ matrix built from $2\times2$ blocks
\begin{align*}
\mathbb{M}^{(kk')}_{LL'} =
\left(\begin{array}{cc}
\chi^{(s;k')}_{+1}\mathcal{X}^{(J;kk')}_{LL';p}(\omega)& \chi^{(s;k')}_{-1}\mathcal{X}^{(J;kk')}_{LL';p}(\omega) \\[2mm]
\chi^{(s;k')}_{-1}\mathcal{X}^{(J;kk')}_{LL';n}(\omega)& \chi^{(s;k')}_{+1}\mathcal{X}^{(J;kk')}_{LL';n}(\omega) \\
\end{array}\right)
\\[0mm]\\ (1\le k,k'\le N),
\end{align*}
where the functions entering these blocks are
\begin{align*}
\label{MatEl_anomal}
\mathcal{X}^{(J;kk')}_{LL';\tau}(\omega)  = \hat J^{-2}{\sum_{j_1j_2}}^\tau f^{(LJ;k)}_{j_1j_2}f^{(L'J;k')}_{j_1j_2}
\Biggl\{\frac{\varepsilon^{(+)}_{j_1j_2}(u^{(-)}_{j_1j_2})^2}{ (\varepsilon^{(+)}_{j_1j_2})^2-\omega^2}  \\\times (1-y^2_{j_1}-y^2_{j_2})+   \frac{\varepsilon^{(-)}_{j_1j_2}(v^{(+)}_{j_1j_2})^2}{ (\varepsilon^{(-)}_{j_1j_2})^2-\omega^2}(y^2_{j_2}-y^2_{j_1})\Biggr\},
\end{align*}
and the $2N$-dimensional vector $\mathbb{D}_{LJ}$ is assembled from the blocks
\begin{equation*}
\mathbb{D}^{(k)}_{LJ}=\left(
\begin{array}{c}
D^{(k)}_{LJ}(p) \\[2mm]
D^{(k)}_{LJ}(n) \\
\end{array}\right), ~~~(1\le k \le N).
\end{equation*}
The phonon energies follow from the condition that Eq.~\eqref{Eq_for_anomal} have a nontrivial solution, which gives the secular equation
\begin{equation}
\label{secular_anomal}
 \mathrm{det}
  \left(
    \begin{array}{cc}
      \mathbb{M}_{J-1,J-1}-1 & \mathbb{M}_{J-1,J+1} \\[2mm]
      \mathbb{M}_{J+1,J-1}   & \mathbb{M}_{J+1,J+1}-1 \\
    \end{array}
    \right)=0.
\end{equation}

\section{Secular equation for charge-exchange thermal phonons\label{secular_Ch.Ex}}

Within the quasiboson approximation, the bosonic commutation relations for charge-exchange thermal phonons yield four orthonormality conditions for the phonon amplitudes:
\begin{itemize}
\item The relation $[\Omega_{JMi},\Omega^\dag_{J'M'i'}]=\delta_{JJ'}\delta_{MM'}\delta_{ii'}$ gives
\begin{multline}
\label{ort_1ch}
 \sum_{j_p j_n}\Bigl\{
\bigl(\psi^{J i}_{j_pj_n}\psi^{J i'}_{j_pj_n}-\phi^{J i}_{j_pj_n}\phi^{J i'}_{j_pj_n} \bigr)\\[1mm]
+ \bigl(\widetilde\psi^{J i}_{j_pj_n}\widetilde\psi^{J i'}_{j_pj_n} - \widetilde\phi^{J i}_{j_pj_n}\widetilde\phi^{J i'}_{j_pj_n}\bigr)
+\bigl(\eta^{J i}_{j_pj_n}\eta^{J i'}_{j_pj_n} - \xi^{J i}_{j_pj_n} \xi^{J i'}_{j_pj_n}\bigr)\\[1mm]
+\bigl(\widetilde\eta^{J i}_{j_pj_n}\widetilde\eta^{J i'}_{j_pj_n} - \widetilde\xi^{J i}_{j_pj_n}\widetilde\xi^{J i'}_{j_pj_n}\bigr)\Bigr\}= \delta_{ii'};
\end{multline}
\item The relation $[\Omega_{JMi},\Omega_{J'M'i'}]=0$ gives
\begin{multline}
\label{ort_2ch}
\sum_{j_p j_n}\Bigl\{\bigl( \psi^{J i}_{j_pj_n}\phi^{J i'}_{j_pj_n} - \phi^{J i}_{j_pj_n}\psi^{J i'}_{j_pj_n}\bigr)\\[1mm]
+ \bigl( \widetilde\psi^{J i}_{j_pj_n}\widetilde\phi^{J i'}_{j_pj_n} - \widetilde\phi^{J i}_{j_pj_n}\widetilde\psi^{J i'}_{j_pj_n}\bigr)
+\bigl( \eta^{J i}_{j_pj_n}\xi^{J i'}_{j_pj_n} - \xi^{J i}_{j_pj_n} \eta^{J i'}_{j_pj_n} \bigr)\\[1mm]
+\bigl( \widetilde\eta^{J i}_{j_pj_n}\widetilde\xi^{J i'}_{j_pj_n} - \widetilde\xi^{J i}_{j_pj_n}\widetilde\eta^{J i'}_{j_pj_n}\bigr)\Bigr\}=0;
\end{multline}
\item The relation $[\Omega_{JMi},\wt \Omega^\dag_{J'M'i'}]=0$ gives
\begin{multline}
\label{ort_3ch}
\sum_{j_p j_n}\Bigl\{\bigl( \psi^{J i}_{j_pj_n}\wt\psi^{J i'}_{j_pj_n}  - \phi^{J i}_{j_pj_n}\wt\phi^{J i'}_{j_pj_n}\bigr)\\[1mm]
+\bigl( \widetilde\psi^{J i}_{j_pj_n}\psi^{J i'}_{j_pj_n} - \widetilde\phi^{J i}_{j_pj_n}\phi^{J i'}_{j_pj_n}\bigr)
+\bigl( \eta^{J i}_{j_pj_n}\wt\eta^{J i'}_{j_pj_n} - \xi^{J i}_{j_pj_n}\wt \xi^{J i'}_{j_pj_n}\bigr)\\[1mm]
+\bigl( \widetilde\eta^{J i}_{j_pj_n}\eta^{J i'}_{j_pj_n}  - \widetilde\xi^{J i}_{j_pj_n}\xi^{J i'}_{j_pj_n}\bigr)\Bigr\}= 0;
\end{multline}
\item The relation $[\Omega_{JMi},\wt \Omega_{J'M'i'}]=0$ gives
\begin{multline}
\label{ort_4ch}
\sum_{j_p j_n}\Bigl\{\bigl( \psi^{J i}_{j_pj_n}\wt\phi^{J i'}_{j_pj_n} - \phi^{J i}_{j_pj_n}\wt\psi^{J i'}_{j_pj_n}\bigr)\\[1mm]
 +\bigl( \widetilde\psi^{J i}_{j_pj_n}\phi^{J i'}_{j_pj_n} - \widetilde\phi^{J i}_{j_pj_n}\psi^{J i'}_{j_pj_n} \bigr)
+\bigl( \eta^{J i}_{j_pj_n}\wt\xi^{J i'}_{j_pj_n} - \xi^{J i}_{j_pj_n}\wt \eta^{J i'}_{j_pj_n}\bigr)\\[1mm]
+\bigl( \widetilde\eta^{J i}_{j_pj_n}\xi^{J i'}_{j_pj_n} - \widetilde\xi^{J i}_{j_pj_n}\eta^{J i'}_{j_pj_n}\bigr)\Bigr\}= 0.
\end{multline}
\end{itemize}
In terms of the effective amplitudes~\eqref{red_ampl_ch}, these conditions reduce to Eq.~\eqref{Norm_red_ampl_ChEx} and
\begin{multline}
\sum_{j_pj_n} \Bigl\{\bigl(\Psi^{Ji}_{j_pj_n}\Phi^{Ji'}_{j_pj_n}-\Phi^{Ji}_{j_pj_n}\Psi^{Ji'}_{j_pj_n}\bigr)(1-y^2_{j_p}-y^2_{j_n})\\
+\bigl(\Eta^{Ji}_{j_pj_n} \Xi^{Ji'}_{j_pj_n}-\Xi^{Ji}_{j_pj_n} \Eta^{Ji'}_{j_pj_n}\bigr) (y^2_{j_n}-y^2_{j_p})\Bigr\}  =0.
\end{multline}
The derivation of the Ikeda sum rule within TQRPA, Eq.~\eqref{Ikeda_SR_ph}, uses the following completeness relations for the effective amplitudes:
\begin{align}
\label{Eff_ampl_copleet}
\sum_i G^{Ji}_{j_pj_n}W^{Ji}_{j_{p'}j_{n'}}&=\frac{\delta_{j_pj_{p'}}\delta_{j_nj_{n'}}}{1-y^2_{j_p}-y^2_{j_n}},\notag\\
\sum_i T^{Ji}_{j_pj_n}S^{Ji}_{j_{p'}j_{n'}}&=\frac{\delta_{j_pj_{p'}}\delta_{j_nj_{n'}}}{y^2_{j_n}-y^2_{j_p}},\\
\sum_i G^{Ji}_{j_pj_n}S^{Ji}_{j_{p'}j_{n'}}&=  \sum_iT^{Ji}_{j_pj_n}W^{Ji}_{j_{p'}j_{n'}}=0.\notag
\end{align}
These relations follow by expressing the original phonon amplitudes in terms of the effective amplitudes in the corresponding completeness relations.

As in the charge-neutral case, the separable residual interaction reduces the TQRPA system~\eqref{pnTQRPA} to $4N$ homogeneous linear equations when both interaction channels are retained:
\begin{equation}
\label{pnTQRPA_equations}
\left(\begin{array}{cc}
\mathbb{M}_+ - 1 & \mathbb{M}_{+-} \\
\mathbb{M}_{+-}  & \mathbb{M}_- - 1
\end{array}\right)\left(
\begin{array}{c}
\mathbb{D}_+ \\  \mathbb{D}_-
\end{array}\right)=0.
\end{equation}
Each $\mathbb{M}_{\sigma}$ ($\sigma=+,\,-,\,+-$) is a $2N\times2N$ matrix assembled from $2\times2$ blocks:
\begin{align*}
\mathbb{M}^{kk'}_{\sigma} =
\left(\!\!
\begin{array}{cc}
\chi_1^{(a;k')}\mathcal{X}^{(aa;kk')}_{\sigma}(\omega)&  \chi_1^{(b;k')}\mathcal{X}^{(ab;kk')}_{\sigma}(\omega) \\[2mm]
\chi_1^{(a;k')}\mathcal{X}^{(ba;kk')}_{\sigma}(\omega)&  \chi_1^{(b;k')}\mathcal{X}^{(bb;kk')}_{\sigma}(\omega) \\
\end{array}\!\!\right)\\[-2mm] \\ (1\le k,k'\le N).
\end{align*}
For phonons of normal parity, the channel indices are $a=J$ and $b=JJ$; for phonons of anomalous parity, they are $a=(J-1)J$ and $b=(J+1)J$. The corresponding interaction strengths are $\chi_1^{(J;k)}=\chi_1^{(m;k)}$ and $\chi_1^{(LJ;k)}=\chi_1^{(s;k)}$. The functions $\mathcal{X}^{(cd;kk')}_{\sigma}(\omega)$ ($c=a,b$ and $d=a,b$) are given by
\begin{align}\label{MatEl_ChEx}
\mathcal{X}_{\pm}^{(cd;kk')}(\omega) = 2\hat J^{-2}\sum_{j_pj_n} f^{(c;k)}_{j_pj_n}f^{(d;k')}_{j_pj_n}\Biggl\{\frac{\varepsilon^{(+)}_{j_pj_n}(u^{(\pm)}_{j_pj_n})^2} {(\varepsilon^{(+)}_{j_pj_n})^2-\omega^2} \notag\\ \times
(1-y^2_{j_p}-y^2_{j_n}) +\frac{\varepsilon^{(-)}_{j_pj_n}(v^{(\mp)}_{j_pj_n})^2}{(\varepsilon^{(-)}_{j_pj_n})^2-\omega^2}
(y^2_{j_n}-y^2_{j_p})\Biggr\},\notag\\[-1mm] \\[-1mm]
\mathcal{X}_{+-}^{(cd;kk')}(\omega)  = 2\omega\hat J^{-2}\sum_{j_pj_n} f^{(c;k)}_{j_pj_n}f^{(d;k')}_{j_pj_n}\Biggl\{\!\frac{u^{(+)}_{j_pj_n}u^{(-)}_{j_pj_n}   }{ (\varepsilon^{(+)}_{j_pj_n})^2-\omega^2}\notag\\ \times(1-y^2_{j_p}-y^2_{j_n})
+\frac{v^{(+)}_{j_pj_n}v^{(-)}_{j_pj_n}}{ (\varepsilon^{(-)}_{j_pj_n})^2-\omega^2}(y^2_{j_n}-y^2_{j_p})\!\Biggr\}.\notag
\end{align}
The $2N$-dimensional vectors $\mathbb{D}_\pm$ are assembled from blocks containing the components $D^{(\pm;k)}_{J}$ and $D^{(\pm;k)}_{LJ}$ defined in Eq.~\eqref{D_ch.ex}:
\begin{equation*}
\mathbb{D}^{(\pm)}_{k}=\left(\!\!\begin{array}{c}
D^{(\pm;k)}_{a} \\[0.3mm]
D^{(\pm;k)}_{b} \\
\end{array}\!\!\right), ~~~(1\le k \le N).
\end{equation*}
Requiring a nontrivial solution of Eq.~\eqref{pnTQRPA_equations} gives the secular equation for the charge-exchange thermal phonon energies:
\begin{equation}
\label{pnTQRPA_secular}
{\rm det}\,\left(\!\!\begin{array}{cc}
\mathbb{M}_+ - 1 & \mathbb{M}_{+-} \\
\mathbb{M}_{+-}  & \mathbb{M}_- - 1
\end{array}\!\!\right)=0.
\end{equation}
For the QPM Hamiltonian, the secular equation for charge-exchange phonon energies in hot nuclei is given in Ref.~\cite{Dzhioev_PRC81}.

\end{document}